\documentclass[12pt,a4paper]{article}
\usepackage[UKenglish]{babel}
\usepackage{amsmath,amssymb,mathtools}
\usepackage{graphicx}
\usepackage[colorlinks=true,linkcolor=blue,citecolor=blue,urlcolor=blue]{hyperref}
\usepackage[left=2.5cm,right=2.5cm,top=2.5cm,bottom=3cm]{geometry}
\usepackage{float}
\usepackage{enumitem}
\usepackage{xcolor}
\colorlet{added}{green!60!black}
\usepackage{microtype}
\usepackage{setspace}
\usepackage{comment}
\numberwithin{equation}{section}
\usepackage{makecell}
\usepackage[numbers,sort&compress]{natbib}
\allowdisplaybreaks

\newcommand{\RR}{\mathbb{R}}
\newcommand{\Tr}{\mathrm{Tr}}
\newcommand{\VSS}{V_{\rm SS}}
\newcommand{\cVSS}{\check{V}_{\rm SS}}

\newcommand{\ass}{\mathcal A_{\rm SS}}
\newcommand{\ls}{\ell_s}
\usepackage{booktabs}
\usepackage{empheq}

\newcommand{\dd}{\mathrm{d}}
\newcommand{\ii}{\mathrm{i}}
\newcommand{\ee}{\mathrm{e}}

\newcommand{\F}{\mathcal F}
\newcommand{\Fi}{\mathcal F_{i\epsilon}}

\newcommand{\that}{\hat T}
\newcommand{\bhat}{\hat \beta}
\newcommand{\fhat}{\hat f}
\newcommand{\shat}{\hat s}
\newcommand{\cVhat}{\hat c_V}
\newcommand{\HH}{\mathcal H}
\newcommand{\Zred}{\mathcal Z_{\rm red}}

\newcommand{\cs}{\check s}
\newcommand{\ccV}{\check c_V}
\newcommand{\Vol}{\mathcal V_d}

\newcommand{\topic}[1]{\par\medskip\noindent\textbf{#1.}\quad}

\newcommand{\imag}{\operatorname{Im}}
\newcommand{\real}{\operatorname{Re}}
\newcommand{\includeorplaceholder}[2]{%
  \IfFileExists{#2}{\includegraphics[width=#1\textwidth]{#2}}{%
    \fbox{\parbox[c][0.32\textheight][c]{0.82\textwidth}{%
      \centering\textbf{Figure placeholder}\\[4pt]%
      Image file not present.\\[2pt]%
      {\small Expected file: \texttt{\detokenize{#2}}}}}}}
      
\begin{document}
\begin{titlepage}
\begin{center}
\rightline{\small }
\vskip 8 mm
{\large \bf
Unitarity/thermodynamic bounds on\\ Scherk--Schwarz potentials II
}
\vskip 11 mm
{\large
Alek Bedroya,$^{a}$
Nicolas Patino,$^{b}$
and Paul J.~Steinhardt$^{b}$
}
\vskip 8 mm
{\small\it
$^{a}$Leinweber Forum for Theoretical Physics, Princeton University, Princeton, NJ 08544, USA\\
\vspace{2mm}
$^{b}$Department of Physics, Princeton University, Princeton, NJ 08544, USA
}
\end{center}

\vskip 10mm
\begin{abstract}
In Part~I, we showed that the scalar potential of a Scherk--Schwarz compactification with $d$ noncompact dimensions on a circle of circumference $\beta$ equals $\beta$ times the free-energy density of its $(d+1)$-dimensional parent theory at temperature $T = 1/\beta$. Wherever this potential is real, positivity of the entropy, specific heat, and charge susceptibility bounds its slope and curvature along the radion direction, forces its Wilson-line axions to be non-tachyonic at trivial holonomy, and rules out perturbatively stable vacua. Here we extend these results to the complex potentials that arise when tachyonic infrared divergences are regulated. A Scherk–Schwarz compactification can develop a tachyon in five ways, each signaling a form of instability that has a thermodynamic interpretation: (i) a winding tachyon, an instability of the canonical ensemble driven by the exponential growth of the density of states; (ii) a tachyon of the parent theory, an instability of the parent vacuum; (iii) a massless scalar of the parent that becomes tachyonic, a positive-temperature thermodynamic instability;  (iv) a tachyonic radion, a gravitational instability under variations of the local temperature; and (v) tachyonic Wilson-line axions, an instability of the charge fluctuations. When the only tachyons are the massless scalars of the parent and the radion, the potential becomes complex at higher loops, but its real part continues to satisfy all the bounds. We verify the inequalities for the one-loop potentials of the heterotic, type IIA, and type IIB strings and follow them through the Hagedorn transition, obtaining the imaginary parts of the potential, entropy, and specific heat in closed form and finding the predicted sequence of sign changes. Finally, we generalize our results to compactifications with nontrivial twists and explain why they do not extend to other spin structures or to generic internal manifolds.

\end{abstract}

\end{titlepage}

\tableofcontents
\newpage
\section{Introduction and summary}
\label{sec:intro}

Scherk--Schwarz compactification is one of the simplest ways to produce a perturbatively controlled non-supersymmetric theory from a supersymmetric parent theory. One compactifies on a circle and imposes antiperiodic boundary conditions for fermions, so bosons and fermions no longer obey the same periodicity around the circle \cite{Scherk:1979zr,Rohm:1983aq,Ferrara:1987es,Kounnas:1989dk,Antoniadis:1990ew}. As we showed in Part I \cite{PartI}, this additional microscopic structure constrains the form of the lower-dimensional scalar potential. In this companion paper, we extend these constraints from real Scherk--Schwarz potentials to complex potentials arising from tachyonic instabilities.

In Part I, we established the Scherk--Schwarz/thermodynamic correspondence to derive bounds on real Scherk--Schwarz potentials. This correspondence arises from a simple observation: for $d\geq 3$ noncompact dimensions, the Euclidean geometry used to compute the lower-dimensional potential associated with a spatial Scherk--Schwarz circle of circumference $\beta$ is the same as that used to define a thermal partition function at temperature $T=\beta^{-1}$: $S^1_\beta\times\RR^d$ with antiperiodic fermions around the circle. Since both the one-particle-irreducible (1PI) effective Scherk--Schwarz potential $\VSS$ of the $d$-dimensional theory and the thermal free-energy density $f$ of the $(d{+}1)$-dimensional theory at temperature $T$ are given by the same Euclidean path integral, we found that
\begin{equation}
\VSS(\rho,\phi)=\beta f(T,\phi), \qquad \rho=\sqrt{\frac{d-1}{d-2}}\log\left(\beta M_{d+1}\right),
\label{eq:intro-Vbetaf}
\end{equation}
where $\rho$ is the canonically normalized radion, chosen so that increasing $\rho$ increases the circle size and decreases the temperature; $\phi^i$ denote the remaining moduli; and $M_{d+1}$ is the reduced Planck mass in $d+1$ dimensions. Away from the large-radius regime, the circumference $\beta$, and with it the temperature, is defined through the canonically normalized radion by the relation in \eqref{eq:intro-Vbetaf}, as explained in Part I. Similarly, real Wilson-line axions $a^I$ arising from the higher-dimensional gauge fields around the circle correspond to imaginary chemical potentials $\mu^I$, 
\begin{equation}
    \VSS(\rho,\phi,a)=\beta\,f(T,\phi,\mu) , \qquad \mu^I = \frac{ia^I}{\beta}.
\end{equation}
These identities are the Scherk--Schwarz/thermodynamic correspondence.

We further showed that unitarity of the parent theory, or alternatively the positivity of the entropy, specific heat, and charge susceptibility of its canonical ensemble, implies three inequalities wherever the potential is real and Wilson-line axions are set to zero: slope and curvature bounds on the potential along the radion direction
\begin{equation}
\partial_{\rho}\VSS>- c_d\,\VSS ,
\qquad
\partial_{\rho}^2\VSS+\frac{d+2}{2}c_d\,\partial_\rho\VSS+\frac d2c_d^2\,\VSS<0 ,
\label{eq:intro-bounds}
\end{equation}
in $d$-dimensional Planck units with
\begin{equation}
    c_d = \frac{2}{\sqrt{(d-1)(d-2)}} = \frac{2\alpha_d}{d-2}, \qquad \alpha_d = \sqrt{\frac{d-2}{d-1}},
\end{equation}
and the positivity of the mass matrix of the Wilson-line axions at trivial holonomy
\begin{equation}
\left.\frac{\partial^2\VSS}{\partial a^I\partial a^J}\right|_{a=0}\succ0 .
\end{equation}
Together, these bounds imply that every critical point of a real Scherk--Schwarz potential has positive energy and a tachyonic radion. Combined with the observation that an imaginary part of the potential signals a tachyon, they imply that, in any theory whose potential is defined around a Minkowski background, every Scherk--Schwarz vacuum is perturbatively unstable.

The restriction to real potentials is both natural and, at first sight, self-limiting. The thermodynamic arguments of Part I use the existence of a stable thermal ensemble, which naturally exists in regions where the potential is real. However, the conclusion of Part I is that the radion is tachyonic at critical points, which introduces an instability into higher-order perturbative calculations. The one-loop potential can be real even where its curvature makes the radion tachyonic, since the propagators in the one-loop calculation carry tree-level masses. If we resum the one-loop radion self-energy and use the resulting propagator in a loop, analytic continuation of the corresponding determinant gives an imaginary part. This contribution sums vacuum diagrams of arbitrarily high loop order. Where the perturbative expansion is under control, the bounds of Part I thus apply to the real one-loop potential. An imaginary part itself signals an instability, so the conclusion about critical points survives. It remains to determine whether the bounds and their other consequences extend to the real part of the resummed potential, even when its imaginary part is parametrically small. The purpose of the present paper is to remove this restriction where it can be removed, to understand precisely what happens where it cannot, and to test both statements in string theory.

The key to our analysis is a classification of the tachyons that can arise in a Scherk--Schwarz compactification and their corresponding thermodynamic interpretations. There are five possibilities:
\begin{enumerate}
    \item[] \textbf{Type 1: winding tachyons (Sec.~\ref{subsec:type2}).} A winding mode around the circle can become tachyonic at small radius, signaling the Hagedorn transition \cite{Hagedorn:1965st}. The appearance of a winding tachyon for $\beta<\beta_{\rm H}$ is equivalent to the divergence of the canonical partition function for $T>T_{\rm H}$, a consequence of the exponential growth of the density of states $\omega(E)\sim\ee^{\beta_{\rm H}E}$ in string theory. Through explicit computations in the heterotic, type IIA, and type IIB string theories, we show that the real parts of the specific heat and entropy become negative in this region.
    
    \item[] \textbf{Type 2: parent tachyons (Sec.~\ref{subsec:type1}).} A field can be tachyonic already in the higher-dimensional theory. Although the thermal mass can stabilize such a field at intermediate temperatures, the potential becomes complex at sufficiently low temperatures, or equivalently at large radii. We show that the real parts of the entropy and specific heat then oscillate in sign at arbitrarily low temperatures, so there is no region connected to decompactification in which the potential is real.
    
    \item[] \textbf{Type 3: massless scalars of the parent (Sec.~\ref{subsec:type5}).} A scalar field that is massless in the higher-dimensional theory can become tachyonic in the Scherk--Schwarz compactification because the loop corrections, i.e., the free energy of the thermal gas, give it a negative thermal mass squared. A massive parent scalar is generally not made tachyonic by these corrections, but for masslesss scalars, which are particularly common in supersymmetric parent theories, these tachyons are typical. For example, for Scherk--Schwarz compactifications of supersymmetric string theories, the one-loop potential is negative and exponential in the dilaton in the weak-coupling limit and at large radius, and therefore the dilaton is tachyonic at one loop. Such a tachyon is a positive-temperature thermodynamic instability of the thermal state, usually at the scale of the Hubble radius produced by the thermal energy density.
    
    \item[] \textbf{Type 4: radion tachyons (Sec.~\ref{subsec:type3}).} Like a massless scalar of the parent, the radion is massless at tree level and can be made tachyonic by the loop corrections, but unlike it, the radion is not a field of the higher-dimensional theory. A spatial variation of the metric component along the thermal circle is a variation of the local Tolman temperature, and the radion is tachyonic precisely when such a fluctuation lowers the free energy, which we argue corresponds to a gravitational instability of the thermal state. As for type 3, this is a long-wavelength instability, at the scale of the Hubble radius produced by the thermal energy density, and should not invalidate the thermodynamics of the gas on shorter scales.
    
    \item[] \textbf{Type 5: Wilson-line axion tachyons (Sec.~\ref{subsec:type4}).} The Wilson-line axions can become tachyonic, corresponding to a charge instability of the grand-canonical ensemble. We show that this does not happen at trivial holonomy.
\end{enumerate}

This classification leads to the main result of the paper. Consider a Scherk--Schwarz potential over a range of radii in which no tachyons of the first two types are present. At one loop, the potential is then real, and the bounds of Part I apply to it, but tachyons of types 3 or 4 may make it complex at higher loops. The bounds come down to the positivity of the entropy, specific heat, and charge susceptibility, and we make the following assumption, which we call small-scale thermodynamics: if the parent theory has no tachyon at zero temperature, then at every temperature below the Hagedorn instability, the thermal state of the parent theory is described, on scales much longer than the thermal wavelength but much shorter than the Hubble scale, by a microscopic thermal ensemble. The assumption immediately entails the positivity of the entropy, specific heat, and charge susceptibility of the gas on these scales, and if the potential is complex, these quantities are the real parts of the thermodynamic functions computed from the potential, since the imaginary part of the potential is parametrically small and generated only by long-wavelength radion and moduli modes. Given small-scale thermodynamics, we show that the real parts of the entropy and specific heat are positive, even when the potential becomes complex through radion or moduli fluctuations, and that when the Wilson-line axions are set to zero, they cannot be tachyonic. Thus, the bounds of Part I hold for the real part of the potential wherever the only tachyons are the massless scalars of the parent and the radion. The consequences derived for real potentials in Part I (the upper bound for the radion distance to a local maximum in the radion direction, the slope bound relevant to dark energy, the exclusion of inflation, and the refined de Sitter conjecture) therefore extend to the real part as well.

We motivate the assumption in two ways. The main motivation is that it should hold unless we have a reason to believe that there is no canonical ensemble, and there are two such reasons: one has to do with the ultraviolet spectrum of states, whose exponential growth produces the Hagedorn instability, and the other with the infrared spectrum of states, a local tachyonic instability of the parent vacuum. These are the tachyons of types 1 and 2. Both apply to the higher-dimensional theory, which is why the radion tachyon is allowed: the radion is a purely lower-dimensional field, the component of the metric along the thermal circle, and not a state in the spectrum over which the thermal trace is taken. The massless scalars of the parent are massless at zero temperature, and their tachyonic masses are generally of order the Hubble rate that the thermal energy
density would produce, so they act on the same long scales as the radion. The secondary justification follows the formal expressions for the entropy and specific heat as functions of the temperature. Both are positive at low temperature in the absence of other tachyons. Since $\partial_T\real s=\real c_V/T$, the entropy cannot vanish while the specific heat remains positive, so the specific heat is the first to turn negative. The sound speed squared of the fluid at zero charge density is the ratio $c_s^2=\real s/ \real c_V$, so just after the specific heat turns negative, the sound speed would be imaginary, producing a Jeans instability at all wavelengths, including the small scales on which gravity is negligible. We call this instability, which happens when the specific heat is negative while the entropy is positive, the gravo-thermal instability. The name is used in a similar fashion in astrophysics, but here, as opposed to there, it is much more problematic because it is not about a gravitational bound state but about a microscopic fluid. It must be separated from the instabilities associated with the radion or other fields becoming tachyonic, which are long-wavelength instabilities and are allowed. These two arguments motivate small-scale thermodynamics, but they do not prove it, and it remains an assumption.

We then test our bounds in weakly-coupled string theory. We derive the one-loop Scherk--Schwarz potential of a closed string theory from the modular-invariant torus amplitude, including the modular completion of the Scherk--Schwarz sign, and show that below the Hagedorn temperature it is the canonical free energy of a gas of strings, with manifestly positive entropy and specific heat. The inequalities are verified directly at one loop. We then follow the potentials of the heterotic, type IIA, and type IIB strings through the Hagedorn transition, defining the modular integral inside the tachyonic region by the string $\ii\epsilon$ prescription \cite{Witten:2013pra,Baccianti:2025gll,Manschot:2024wtn}. The type IIA and type IIB potentials coincide at one loop, since the two theories differ only in the chirality of the right-moving Ramond sector, whose characters are identical. We obtain the imaginary parts of the potential, entropy, and specific heat in closed form. Just above the Hagedorn temperature, they scale as $(T-T_{\rm H})^{9/2}$, $(T-T_{\rm H})^{7/2}$, and $(T-T_{\rm H})^{5/2}$, respectively, while the real parts are analytic. Numerically, we find that $\real c_V$ becomes negative before $\real s$, consistent with the ordering required by thermodynamics, and in the interval between the two sign changes, the gas has a gravo-thermal instability. In the heterotic string, the potential becomes real again beyond the second Hagedorn radius, in a thermal-dual region where the formal entropy defined with respect to $T> T_{\rm H}$ is negative. We also review the masses of Wilson-line axions at trivial holonomy, which correspond to Debye masses of the string gas, and discuss known string constructions with unstable Wilson lines, all of which occur at nontrivial holonomy or outside the conditions under which our bounds apply. 

Finally, we study which of the ingredients of the Scherk--Schwarz circle can be changed. Changing the spin structure to the periodic one destroys positivity, and the inequalities are then violated by known examples, not merely unproven. For a supersymmetric higher-dimensional theory, the partition function becomes the Witten index, and the potential vanishes; for a parent with more massless fermions than bosons, the periodic Casimir term is a positive, steep exponential in the radion, which violates the slope and curvature bounds. For compactifications in which the circle is twisted by an additional symmetry of the parent theory, we derive inequalities that relate the potentials of different twists: the untwisted Scherk--Schwarz circle has the lowest potential among all such twisted circles of the same circumference, which in particular shows that the Scherk--Schwarz potential of a supersymmetric parent is nonpositive wherever it is real. Any compactification whose twist is a projection onto invariant states obeys all the bounds of Part I, and at one loop, the projection can be done at the level of the potential itself. Replacing the circle by a generic internal manifold, on the other hand, removes the additive modulus on which the arguments rely, so no general bound on the volume modulus follows. A circle fibration provides such a modulus only when the circle action is free, and when the internal space is Ricci flat, as for the Calabi--Yau parents in which the circle is most often embedded, the fibration is forced to be trivial up to discrete twists.

The remainder of the paper is organized as follows. Section~\ref{sec:review} reviews the Scherk--Schwarz/thermodynamic correspondence and gives the string-field-theoretic argument that it holds to all orders in the genus expansion. Section~\ref{sec:tachyons} classifies the five ways in which a Scherk--Schwarz compactification can develop a tachyon and explains their thermodynamic meaning. Section~\ref{sec:complex} states the small-scale thermodynamics assumption, shows that it implies that the real part of the potential still satisfies all the bounds when the only tachyons are the massless scalars of the parent and the radion, and then motivates it, separating the allowed long-wavelength instabilities from the gravo-thermal instability. Section~\ref{sec:evidence} tests our inequalities on the one-loop potentials of the heterotic, type IIA, and type IIB string theories, including their behavior across the Hagedorn transition. Section~\ref{sec:twists} explores generalizations of the results to other compactifications, and Section~\ref{sec:conclusions} concludes. Appendix~\ref{app:complex} collects the properties of complex potentials used throughout the paper, and Appendix~\ref{app:hagedorn} contains the string theory computations.

\section{The Scherk--Schwarz/thermodynamic correspondence and its all-orders extension}
\label{sec:review}

\subsection{The Euclidean identity and the potential bounds}
\label{subsec:review-identities}

The central observation of Part I~\cite{PartI} is that the scalar potential $\VSS$ obtained by compactifying a $(d{+}1)$-dimensional parent theory on a Scherk--Schwarz circle with periodic bosons and antiperiodic fermions is related to the thermal free-energy density $f$ of the parent theory by
\begin{equation}
\VSS(\rho,\phi)=\beta f(T,\phi), \qquad \rho=\sqrt{\frac{d-1}{d-2}}\log\left(\beta M_{d+1}\right),
\label{eq:review-Vbetaf}
\end{equation}
where $\rho$ is the canonically normalized radion; $\phi$ collectively denotes the remaining moduli; $\beta$ is the circumference of the Scherk--Schwarz circle; $T=\beta^{-1}$ is the temperature of the canonical ensemble; and $M_{d+1}$ is the reduced Planck mass in $d+1$ dimensions. This relation follows because the two quantities are computed from the same Euclidean theory on $\RR^d\times S^1_\beta$ with the same spin structure:
\begin{equation}
    -\Vol\VSS=\log Z=-\beta\Vol f.
\end{equation}
In the compactification language, $Z$ is the Euclidean path integral defining $\VSS$, with $\Vol$ the noncompact spacetime volume, and in the thermal language, $Z$ is the thermal partition function with $\Vol$ the noncompact spatial volume. 

If the parent theory has a gauge symmetry with Cartan generators $Q_I$, a Wilson line $a^I=\oint A^I_y\,\dd y$ around the circle corresponds, in the same way, to an imaginary chemical potential of the grand-canonical ensemble,
\begin{equation}
\VSS(\rho,\phi,a)=-\frac1\Vol\log\Tr\Bigl[\ee^{\ii a^IQ_I}\,\ee^{-\beta H(\phi)}\Bigr]=\beta\,f(T,\phi,\mu) , \qquad \mu^I = \frac{ia^I}{\beta}.
\label{eq:review-holonomy}
\end{equation}
Both identities are tautologies once the Euclidean path integral has been written down; the content lies in the two Lorentzian interpretations of the same Euclidean object, one in which the circle is a spatial direction and one in which it is Euclidean time. We refer to these identities as the Scherk--Schwarz/thermodynamic correspondence.

\topic{Einstein-frame variables}
Let $M_{d+1}$ and $M_d$ be the reduced Planck masses of the parent and compactified theories, respectively, related by $M_d^{d-2}=M_{d+1}^{d-1}\beta$. Dimensionless variables in the two sets of units are
\begin{equation}
\begin{aligned}
&\that=\frac{T}{M_{d+1}}=\bhat^{-1},\qquad \fhat=\frac{f}{M_{d+1}^{d+1}},\qquad \shat=\frac{s}{M_{d+1}^{d}},\qquad \cVhat=\frac{c_V}{M_{d+1}^{d}};\\
&\cVSS=\frac{\VSS}{M_d^d},\qquad \cs=\frac{s}{M_d^d},\qquad \ccV=\frac{c_V}{M_d^d}.
\end{aligned}
\label{eq:review-variables}
\end{equation}
Here $s=-\partial_Tf$ and $c_V=T\,\partial_Ts$ are the entropy and specific-heat densities at fixed moduli. The two sets of variables are related by the Weyl factors
\begin{equation}
\cVSS=\fhat\,\that^{2/(d-2)},\qquad \cs=\shat\,\that^{d/(d-2)},\qquad \ccV=\cVhat\,\that^{d/(d-2)} .
\label{eq:review-dictionary}
\end{equation}
The canonically normalized radion $\rho$ of the $d$-dimensional Einstein frame is defined by the metric ansatz
\begin{equation}
\dd s^2_{d+1}=\ee^{-c_d\rho}\,\tilde g_{\mu\nu}\dd x^\mu\dd x^\nu+\ee^{2\alpha_d\rho}\dd y^2,\qquad y\sim y+M_{d+1}^{-1},
\label{eq:review-ansatz}
\end{equation}
with
\begin{equation}
    c_d = \frac{2}{\sqrt{(d-1)(d-2)}} = \frac{2\alpha_d}{d-2}, \qquad \alpha_d = \sqrt{\frac{d-2}{d-1}},
\end{equation}
for which the reduced action is $\frac{M_d^{d-2}}{2}\int\sqrt{-\tilde g}\,[\tilde R-(\partial\rho)^2]$. The metric ansatz gives $\bhat=\ee^{\alpha_d\rho}$, so $\rho\to+\infty$ corresponds to the decompactification limit. Consequently,
\begin{equation}
\partial_\rho=\alpha_d\,\bhat\partial_{\bhat}=-\alpha_d\,\that\partial_{\that},\qquad
\that^{2/(d-2)}=\ee^{-c_d\rho},\qquad \that^{d/(d-2)}=\ee^{-\frac d2c_d\rho}.
\label{eq:review-rho}
\end{equation}

\topic{The radion and axion identities}
Differentiating \eqref{eq:review-dictionary} using \eqref{eq:review-rho} gives the two exact identities derived in Part I. The slope of the potential is fixed by the entropy
\begin{equation}\boxed{\partial_{\rho}\cVSS+c_d\cVSS=\alpha_d\cs}\,,\label{eq:first-derivative-identity}\end{equation}
while its curvature is fixed by the specific heat
\begin{equation}\boxed{\partial_{\rho}^2\cVSS+\frac{d+2}{2}c_d\,\partial_{\rho}\cVSS+\frac d2c_d^2\,\cVSS=-\alpha_d^2\,\ccV} \, ,\label{eq:second-deriv-identity-boxed}\end{equation}
or equivalently, $\partial_\rho^2\cVSS+c_d\partial_\rho\cVSS=-\frac{d-2}{d-1}\ccV-\frac{d}{d-1}\cs$. The first identity follows from
\begin{equation}
\partial_\rho\cVSS=-\alpha_d\that\partial_{\that}\bigl(\fhat\that^{2/(d-2)}\bigr)=-\alpha_d\left[-\shat\that^{d/(d-2)}+\frac{2}{d-2}\fhat\that^{2/(d-2)}\right]=\alpha_d\cs-c_d\cVSS ,
\end{equation}
and the second from differentiating once more using $\partial_\rho\cs=-\alpha_d\left(\ccV+\frac{d}{d-2}\cs\right)$ and $\frac{d}{(d-1)\alpha_d}=\frac d2c_d$. Expanding \eqref{eq:review-holonomy} to second order around trivial holonomy $a=0$ gives the third identity
\begin{equation}\boxed{\left.\frac{\partial^2\VSS}{\partial a^I\partial a^J}\right|_{a=0}=\frac{\chi_{IJ}}{\beta}}\, ,\label{eq:axion-identity}\end{equation}
where 
\begin{equation}
    \chi_{IJ}=-\left.\frac{\partial^2f}{\partial\mu^I\partial\mu^J}\right|_{\mu=0}=\frac{\beta}{\Vol}\left(\langle Q_IQ_J\rangle-\langle Q_I\rangle\langle Q_J\rangle\right)
\end{equation}
is the charge-susceptibility matrix of the parent ensemble. With the axion kinetic matrix $K_{IJ}=\beta^{-1}(1/g^2)_{IJ}$ of the reduced gauge kinetic term, the axion mass matrix at trivial holonomy is $M_a^2=g^2\chi$, corresponding to the Debye mass of the parent plasma.

\topic{The slope, curvature, and axion bounds}
Wherever the potential is real and Wilson-line axions are set to zero, $f$ is the free energy of a real and stable thermodynamic ensemble. Then, assuming the ensemble contains states of different energies and charges, the entropy density, the specific heat, and the susceptibility are positive,
\begin{equation}\cs>0,\qquad \ccV>0,\qquad\chi\succ 0 ,\label{eq:thermodynamic-positivity-review}\end{equation}
and \eqref{eq:first-derivative-identity}--\eqref{eq:axion-identity} therefore imply the slope, curvature, and axion bounds
\begin{equation}
\boxed{\partial_{\rho}\cVSS>-c_d\,\cVSS,\qquad \partial_{\rho}^2\cVSS+\frac{d+2}{2}c_d\,\partial_{\rho}\cVSS+\frac d2c_d^2\,\cVSS<0 ,\qquad \partial_a^2\VSS\big|_{a=0}\succ 0}\, .\label{eq:review-bounds}\end{equation}
At a radion critical point, the first two give
\begin{equation}
    \cVSS=\frac{d-2}{2}\cs>0, \qquad \partial_\rho^2\cVSS=-\frac{d-2}{d-1}\ccV-\frac{d}{d-1}\cs<0,
\end{equation}
so the critical point is radion-unstable. 

Part I showed that \eqref{eq:review-bounds} follows from unitarity of the parent theory alone. The Euclidean path integral on a cylinder of length $s_i$ prepares a state whose inner products with the others are $Z(s_i+s_j)$, and reflection positivity makes this Gram matrix positive semidefinite. This gives the log-convexity of $Z$ and the positivity of its charge-sector decomposition, even when the algebra of observables is of type II or III. The slope bound additionally requires a trace that counts every state with weight one, which exists at finite volume. When such a trace exists, the three inequalities read
\begin{equation}
    Z(n\beta)< Z(\beta)^n,\qquad  \partial_\beta^2\log Z>0,\qquad |Z(\beta,a)|\leq Z(\beta,0),
\end{equation}
where $n\geq 2$ and the first two inequalities hold only at trivial holonomy, and they are obeyed by any partition function of the form $\Tr[\ee^{\ii aQ}\ee^{-\beta H}]$ with $H$ Hermitian. The antiperiodic spin structure is what makes the Scherk--Schwarz path integral such a trace. The bounds apply to every potential that is given by a real trace of this kind at $a=0$, including the perturbative potential, which is the potential of the thermal ensemble over the perturbative Hilbert space. In this paper, we study how these bounds extend to regions where the potential is complex. 

\subsection{All orders in string perturbation theory}
\label{sec:allorders}

The one-loop potential generated by the Scherk--Schwarz boundary conditions is generally neither zero nor constant with respect to the radion. Therefore, the original flat background with constant radius does not solve the loop-corrected equations of motion. The one-loop potential should be regarded as a term in the quantum effective action evaluated around the tree-level background, rather than as the potential of an already backreacted static solution; this is the off-shell background-field potential discussed in Appendix~A of Part I. 

If we define the potential on the backreacted solution, our argument for the Scherk--Schwarz/thermodynamic correspondence could run into an obstruction. In particular, the backreacted cosmology can have a scale factor with a non-trivial time-dependence $a(t)$, which upon Wick rotation produces a complex metric 
\begin{equation}\dd s_L^2=-\dd t^2+a^2(t)\dd\mathbf x^2\qquad\longrightarrow\qquad \dd s_E^2=\dd t_E^2+a^2(-\ii t_E)\dd\mathbf x^2.\label{eq:FRW-wick-rotation}\end{equation}
Such complex metrics are subject to additional consistency conditions~\cite{Kontsevich:2021dmb,Witten:2021nzp}. Furthermore, an arbitrary FRW solution does not admit a double Wick rotation that turns it into a static zero-temperature Scherk--Schwarz compactification. 

The correspondence between the Scherk--Schwarz potential and the free energy rests on the two Lorentzian interpretations of one Euclidean geometry, $S^1_\beta\times\RR^d$, and a rolling solution has no such Euclidean counterpart. The off-shell potential around the flat background is therefore the object to which the correspondence applies, and the question is whether it is well defined beyond one loop. At first sight, this creates an obstruction. A nonvanishing one-loop potential produces tadpoles for the massless scalar and gravitational fields, and string perturbation theory around a background with tadpoles is infrared divergent. In this subsection, we use string field theory to show why the correspondence nevertheless extends to all loop orders, providing a precise perturbative definition of the off-shell potential around the Minkowski background assumed in Part I.

\topic{The tadpole problem}
Denoting the tree-level background by $\bar\Phi$, the one-loop tadpole for a massless field $\Phi^A$ is
\begin{equation}\mathcal T_A^{(1)}=\left.\frac{\delta\Gamma_{\rm 1PI}^{(1)}}{\delta\Phi^A}\right|_{\Phi=\bar\Phi}\,,\label{eq:one-loop-tadpole}\end{equation}
where $\Gamma^{(n)}_{\rm 1PI}$ is the $n$-loop contribution to the one-particle-irreducible effective action. For the Scherk--Schwarz background, the radion and dilaton generally acquire tadpoles because the one-loop potential depends on both fields. At genus two, the separating degeneration in which the surface splits into two genus-one components joined by a long tube produces schematically
\begin{equation}\left.\Gamma_{\rm vac}^{(2)}\right|_{\rm sep}\sim\frac{1}{2}\mathcal T_A^{(1)}\Delta^{AB}(0)\mathcal T_B^{(1)},\label{eq:genus-two-separating-tadpole}\end{equation}
where $\Delta^{AB}(0)$ is the zero-momentum propagator of the intermediate string state.  For a massless state,
\begin{equation}\Delta_{\rm massless}(0)\sim\int_0^\infty\dd s ,\end{equation}
where $s$ is the length of the plumbing cylinder in the conformal gauge, and the long-tube region $s\rightarrow \infty$ diverges. This is the familiar infrared divergence that arises when string perturbation theory is expanded around a background that does not solve the quantum-corrected equations of motion \cite{Fischler:1986ci,Fischler:1986tb,Pius:2014iaa}. Massive intermediate states give $\int\dd s\,\ee^{-sm^2}$, which converges.

Importantly, the same divergence occurs in both the Scherk--Schwarz and the thermodynamic descriptions. Before assigning a Lorentzian interpretation to the circle, the two calculations use the same Euclidean background $S^1_\beta\times\RR^d$, the same spin structure, and the same worldsheet integrand. The separating degeneration therefore appears identically whether the circle is subsequently interpreted as Euclidean time or as a spatial Scherk--Schwarz circle. The problem is not a failure of the correspondence, but the more general problem of defining an off-shell effective action in the presence of tadpoles.

\topic{The 1PI effective action of string field theory}
String field theory provides the required definition. The starting point is a worldsheet conformal field theory describing a tree-level solution, together with its BRST complex. Criticality ensures that
\begin{equation}c_{\rm matter}+c_{\rm ghost}=0,\qquad Q_B^2=0,\label{eq:critical-cft-brst}\end{equation}
so gluing-compatible off-shell string vertices can be constructed. The string field theory formalism then defines a gauge-invariant 1PI action directly from integration cycles in the moduli spaces of punctured Riemann surfaces \cite{Sen:2014dwa,Sen:2014pia}. For a closed-string theory, its genus expansion may be written schematically as
\begin{equation}\Gamma_{\rm 1PI}[\Psi;\beta]=\sum_{g=0}^\infty g_s^{2g-2}\,\Gamma_{\rm 1PI}^{(g)}[\Psi;\beta],\label{eq:1PI-genus-expansion}\end{equation}
where $\Psi$ is the string field built from the Hilbert space of the original tree-level worldsheet CFT, and the dependence on $\beta$ enters through the zero modes of the compact direction.

The integration region defining $\Gamma_{\rm 1PI}^{(g)}$ excludes separating degenerations obtained by plumbing together lower-order 1PI vertices. The moduli space is instead decomposed as
\begin{equation}\mathcal M_{g,n}=\mathcal R_{g,n}^{\rm 1PI}\cup\mathcal R_{g,n}^{\rm 1PR},\label{eq:moduli-space-1PI-decomposition}\end{equation}
where $\mathcal R_{g,n}^{\rm 1PR}$ is generated by gluing lower-genus vertices with string propagators, i.e., by the plumbing fixture $z w=\ee^{-s+\ii\theta}$ with $s\ge s_0$ for some fixed $s_0$, and $\mathcal R_{g,n}^{\rm 1PI}$ is the complement. The divergent term in \eqref{eq:genus-two-separating-tadpole} therefore does not belong to the genus-two 1PI vertex. It is a one-particle-reducible diagram constructed from two one-loop tadpoles connected by a massless propagator. This separation gives a finite, gluing-compatible definition of the 1PI interaction vertices and eliminates the need to regulate massless tadpoles by imposing an arbitrary infrared cutoff \cite{Sen:2014pia}. The 1PI vertices depend on the choice of $s_0$ and the local coordinates at the punctures, but this dependence is a field redefinition of $\Psi$ and drops out of physical quantities \cite{Sen:2017szq}.

Once the 1PI action has been constructed, the corrected background is determined by solving
\begin{equation}\frac{\delta\Gamma_{\rm 1PI}}{\delta\Psi}=0 .\label{eq:string-field-quantum-eom}\end{equation}
If these equations admit a nearby static solution, \eqref{eq:string-field-quantum-eom} determines the required vacuum shift, and the vacuum energy of the shifted vacuum is obtained by evaluating $\Gamma_{\rm 1PI}$ on the solution, which reproduces the resummation of tadpole insertions order by order \cite{Pius:2014iaa}. If they instead describe a rolling radion or a curved cosmology, the same 1PI action determines that evolution. The existence of the off-shell action therefore does not require the loop-corrected background to be known in advance \cite{Pius:2014iaa,Sen:2014pia,Sen:2016gqt}.\footnote{See~\cite{UCB} for a two-loop calculation of the scalar potential around the Minkowski background of the $SO(16)\times SO(16)$ heterotic string.}

\topic{The all-orders correspondence}
The all-orders correspondence now follows directly. The 1PI effective action evaluated on constant string-field configurations corresponding to the radion $\rho$ and the remaining moduli $\phi$ defines a Euclidean effective potential. In the Scherk--Schwarz interpretation, the circle is spatial, and this functional defines the lower-dimensional scalar potential at fixed expectation values of the light fields,
\begin{equation}\Gamma_{E,{\rm 1PI}}[\phi;\beta]=\Vol\VSS(\rho,\phi), \qquad \rho=\sqrt{\frac{d-1}{d-2}}\log\left(\beta M_{d+1}\right) .\label{eq:ss-1PI-functional}\end{equation}
This is exactly the background-field potential of Part I, in which the asymptotic values of the moduli and of the circle size are boundary conditions rather than integration variables. In the thermal interpretation, the circle is Euclidean time, and the same functional defines the free-energy density,
\begin{equation}\Gamma_{E,{\rm 1PI}}[\phi;\beta]=\beta\Vol f(T,\phi),\qquad T=\beta^{-1} .\label{eq:thermal-1PI-functional}\end{equation}
Here $f(T,\phi)$ should be understood as the constrained or 1PI free-energy density at fixed expectation values $\phi$; at a thermodynamic saddle, it reduces to the ordinary equilibrium free energy. 

Comparing \eqref{eq:thermal-1PI-functional} and \eqref{eq:ss-1PI-functional} gives
\begin{equation}\VSS(\rho,\phi)=\beta f(T,\phi), \qquad \rho=\sqrt{\frac{d-1}{d-2}}\log\left(\beta M_{d+1}\right).\label{eq:all-orders-master-correspondence}\end{equation}
This equality holds separately at every genus. Writing
\begin{equation}\VSS(\rho,\phi)\sim\sum_{g=1}^\infty g_s^{2g-2}\VSS^{(g)}(\rho,\phi),\qquad f(T,\phi)\sim\sum_{g=1}^\infty g_s^{2g-2}f^{(g)}(T,\phi),\label{eq:ss-thermal-genus-series}\end{equation}
the common 1PI integration cycle implies
\begin{equation}\boxed{\VSS^{(g)}(\rho,\phi)=\beta f^{(g)}(T,\phi)}\label{eq:genus-by-genus-correspondence}\end{equation}
for every $g$. (The genus-zero closed-string term vanishes due to the worldsheet conformal symmetry and is in any case $\beta$-independent per unit $(d{+}1)$-volume.) Thus \eqref{eq:all-orders-master-correspondence} is exact in $\alpha'$ and valid to all orders in the genus expansion. 

The perturbative potential is the logarithm of the thermal trace over the perturbative Hilbert space, whose asymptotic expansion is this series. As shown in Part I, the positivity properties of the entropy and specific heat are properties of the full perturbative potential, rather than of individual terms of the series, and the bounds apply to the truncated potential $\sum_{g\le n}g_s^{2g-2}\VSS^{(g)}$ as long as it is a good approximation of the perturbative potential, which describes a unitary time evolution. Assuming a nonperturbative Euclidean functional $Z_E[S^1_\beta\times\RR^d]$ exists, then
\begin{equation}
\Vol\VSS=\Gamma_E=-\log Z_E=\beta\Vol f\label{eq:nonperturbative-euclidean-functional}\end{equation}
would make the correspondence exact nonperturbatively, since the two sides would remain different Lorentzian interpretations of the same Euclidean quantity. The string field theory formalism proves the coefficientwise all-orders perturbative statement; the extension to a complete nonperturbative definition is natural but requires additional input.

\topic{Which theories are covered}
The argument requires a worldsheet conformal field theory describing a static tree-level background with flat noncompact directions, $\RR^{1,d}\times M$, around which string field theory constructs the off-shell 1PI effective action. Furthermore, there must exist a Euclidean circle in the flat directions that can consistently be interpreted both as thermal time and as a spatial Scherk--Schwarz circle. This delimits the string theories to which our results, and those of Part I, apply. Calabi--Yau compactifications are examples of such worldsheet theories where string field theory provides the off-shell definition of the potential around a Minkowski background. The off-shell definition remains valid in the presence of background fluxes, which string field theory can at present treat perturbatively as deformations of the flux-free background~\cite{Sen:2024nfd}. Backgrounds whose internal manifold is curved, such as the Freund--Rubin backgrounds~\cite{Freund:1980xh} $AdS_5\times S^5$ of the type IIB string~\cite{Maldacena:1997re}, are different: there is no worldsheet conformal field theory describing $\RR^{1,4}\times S^5$, with or without flux, because the sphere is not Ricci-flat, and consequently there is no off-shell potential defined around a Minkowski background from which the anti-de Sitter vacuum could be read off as a critical point. Our arguments therefore do not apply to them. 

The distinction is physically significant: it separates anti-de Sitter vacua such as those of the KKLT proposal~\cite{Kachru:2003aw}, which arise as critical points of a scalar potential defined around Minkowski space, from anti-de Sitter vacua of the Freund--Rubin type, which are not critical points of any potential defined around Minkowski space. In particular, when we state that no Scherk--Schwarz compactification admits a perturbatively stable vacuum, the statement is to be understood within the KKLT type. We also do not apply the argument to intrinsically time-dependent tree-level backgrounds, such as the timelike linear-dilaton backgrounds of supercritical strings, which do not admit a real Euclidean continuation~\cite{Hellerman:2006nx,Aharony:2006ra}. 

There is one more consequence of the genus-by-genus identity that will be important below. Note that each $\VSS^{(g)}$ is computed with the propagators of the tree-level background, whose masses depend on $\rho$ and $\phi$.\footnote{We reserve $\VSS^{(g)}$ for the strict genus-$g$ coefficient. A resummation of 1PI two-point insertions requires a choice of string vertices, and different choices are related by field redefinitions~\cite{Sen:2014pia}.} A tree-level tachyon can therefore give an imaginary part already at genus one. For fields that are massless at tree level, such as the radion and the massless scalars of the parent, a loop-induced mass enters the strict genus expansion as a two-point insertion. Resumming arbitrary chains of such insertions, with the 1PI two-point function computed through genus $g$, gives a dressed propagator. If it is tachyonic, the analytically continued loop built from it gives an imaginary part that involves infinitely many genera (Appendix~\ref{app:tachyon-to-complex}).

\section{Five kinds of tachyons and their thermodynamic meaning}
\label{sec:tachyons}

The bounds of Part I were derived for real potentials, which are the potentials computed around backgrounds at which none of the fields propagating in their loops is tachyonic. Absence of tachyons is sufficient for reality, and as recalled below, a potential can be real even where its own curvature makes a field tachyonic. In this section, we classify the scalars of a Scherk--Schwarz compactification according to how they can become tachyonic, and we use the correspondence to identify what each type of tachyon means for the thermal ensemble of the parent theory.

The classification is exhaustive for a compactification on a circle, whether or not the parent is supersymmetric: a scalar field of the lower-dimensional theory is either a Kaluza--Klein or a winding state of an extended object in the parent theory, or one of the two fields that the circle itself produces, the radion and the Wilson-line axions. A winding mode can become tachyonic at small radius, which is the Hagedorn transition (type 1); a parent field can be tachyonic already in the parent (type 2); the Kaluza--Klein zero mode of a scalar field that is massless in the parent can become tachyonic where the curvature of the Scherk--Schwarz potential along it is negative (type 3); the radion can become tachyonic where the curvature of its own potential is negative (type 4); and the axions can in principle become tachyonic at any holonomy (type 5). The thermodynamic meanings are, respectively, the divergence of the canonical partition function due to the exponential density of states, an instability of the vacuum, a positive-temperature thermodynamic instability, a gravitational instability of the thermal state, and a charge instability of the grand-canonical ensemble.

The first two types are instabilities of the spectrum of the parent theory itself, in the ultraviolet and infrared, respectively, and they act on scales of order the thermal wavelength. Types 3 and 4 are similar in that, in both cases, the field is massless at tree level and the loop corrections, i.e., the free energy of the thermal gas, make it tachyonic, with a tachyonic mass of order the Hubble rate that the thermal energy density would produce, far below the temperature. They are different in that a type-3 field is a scalar of the higher-dimensional theory, whose thermal mass is negative, while the radion is not a field of the higher-dimensional theory at all: in the thermal channel, it is the component of the metric along the Euclidean time circle, i.e., the local temperature. Type 5 is a charge instability, which we show does not arise at trivial holonomy.

A tachyon has a second effect besides signaling an instability. As reviewed in Appendix~\ref{app:complex}, a potential computed through $n$ loops can be real even where its Hessian has a negative eigenvalue. The corresponding loop-induced mass enters fixed-order diagrams as a two-point insertion. When the propagator obtained by resumming these insertions runs in a loop, the Euclidean Gaussian integral over the unstable modes diverges and analytic continuation gives an imaginary part. The real part of the continued potential remains the function that governs the classical dynamics of the homogeneous fields, and the real and imaginary parts are the real and imaginary parts of a single analytic function: they are not two different potentials. When the tachyonic mass is small compared to the other scales, the imaginary part is parametrically small, being a power of the tachyonic mass squared, while the real part is dominated by the lower order. Section~\ref{sec:complex} studies this regime, in which the resummed potential has a small imaginary part.

\subsection{Type 1: winding modes, the Hagedorn instability}
\label{subsec:type2}

In string theory, the density of single-string states grows exponentially with the mass, $\omega(E)\sim E^{-\gamma}\ee^{\beta_{\rm H}E}$, and the canonical partition function at temperature $T=\beta^{-1}$
\begin{equation}
Z(\beta)=\int\dd E\,\omega(E)\,\ee^{-\beta E}
\label{eq:hagedorn-Z}
\end{equation}
diverges for $\beta<\beta_{\rm H}$~\cite{Hagedorn:1965st}. The correspondence turns this statement about the density of states into a statement about the spectrum of the Scherk--Schwarz compactification. The Euclidean path integral on $\RR^d\times S^1_\beta$, viewed in the channel where the circle is spatial, includes closed strings winding around the circle. With the Scherk--Schwarz boundary conditions, the GSO projection is reversed in the odd-winding sectors, as we derive in Section~\ref{subsec:ss-lattice}, so the would-be tachyonic NS ground state survives there and gives rise to a scalar of mass
\begin{equation}
m_{\rm w}^2(\beta)=\frac{\beta^2-\beta_{\rm H}^2}{4\pi^2\alpha'^2}\qquad\text{(type II)},\qquad m_{\rm T}^2(\beta)=\frac{\pi^2}{\beta^2}+\frac{\beta^2}{4\pi^2\alpha'^2}-\frac{3}{\alpha'}\qquad\text{(heterotic)}.
\label{eq:winding-masses}
\end{equation}
Here $\beta_{\rm H}=2\sqrt2\pi\sqrt{\alpha'}$ for the type II strings, while the heterotic string has two zeros at $\beta_{\rm H}^\pm=\pi(2\pm\sqrt2)\sqrt{\alpha'}$~\cite{Sathiapalan:1986db,Kogan:1987jd,Atick:1988si}.

The exponential growth of $\omega(E)$ and the existence of the winding tachyon are the same fact seen in the two channels: the divergence of \eqref{eq:hagedorn-Z} at $\beta=\beta_{\rm H}$ is the divergence of the modular integral at the cusp when the winding scalar becomes massless, and the two coincide precisely because both are the same Euclidean path integral,
\begin{equation}
\omega(E)\sim\ee^{\beta_{\rm H}E}\qquad\Longleftrightarrow\qquad m_{\rm w}^2<0\ \ \text{for}\ \ T>\beta_{\rm H}^{-1} .
\label{eq:hagedorn-equivalence}
\end{equation}
The winding tachyon is a type-1 tachyon: it is absent at low temperature, where the winding mode is heavy, and it appears when the circle shrinks below the Hagedorn radius. The thermodynamic meaning is the usual one: above the Hagedorn temperature, the canonical ensemble does not exist because the entropy of the string gas grows at least linearly with the energy, $S(E)\simeq\beta_{\rm H}E$, so the system can absorb an arbitrary amount of energy without raising its temperature above $T_{\rm H}$. It is an instability of the ultraviolet spectrum of the parent theory, and it acts on the thermal scale, which near $T_{\rm H}$ is the string scale.

Appendix~\ref{app:hagedorn} follows the Scherk--Schwarz potentials of the heterotic, type IIA, and type IIB strings through the Hagedorn transition. Inside the tachyonic region, we define the modular integral by the string $\ii\epsilon$ prescription and compute the real and imaginary parts of the potential, entropy, and specific heat. The results, reviewed in Section~\ref{subsec:evidence-hagedorn}, are as follows. Below the Hagedorn temperature, the potential is real, and the entropy and specific heat are manifestly positive sums over the physical string spectrum, so the bounds of Part I hold. Above the Hagedorn temperature, the potential is complex, with an imaginary part that switches on as $(-m_{\rm w}^2)^{d/2}$. The real parts of the specific heat and entropy become negative in that order,
\begin{equation}
\real c_V<0\quad\text{first},\qquad\real s<0\quad\text{afterwards},
\label{eq:hagedorn-signs}
\end{equation}
with both negative in the middle of the tachyonic region. This order follows from $c_V=T\partial_Ts$: since $\real s(T)=\real s(T_{\rm H})+\int_{T_{\rm H}}^T\dd T'\,\real c_V(T')/T'$, an entropy that is positive at the Hagedorn temperature can only become negative after decreasing, which requires a negative specific heat first. The type-1 tachyon thus provides a controlled example of how the bounds can fail where the potential is complex. The bounds are unaffected where the potential is real since winding modes are massive for $T<T_{\rm H}$.

\subsection{Type 2: parent tachyons, an instability of the vacuum}
\label{subsec:type1}

Suppose that the parent theory contains a field $\varphi$ with negative mass squared, $m^2=-\mu^2<0$, around the background under consideration, so the parent vacuum is itself unstable. This is an instability of the infrared spectrum of the parent theory, present already at zero temperature. The thermal state of the parent at temperature $T$ inherits this instability at low temperature, but not necessarily at high temperature, because interactions generate a thermal mass. For a scalar with potential $-\frac12\mu^2\varphi^2+\frac{\lambda}{4!}\varphi^4$, the one-loop thermal contribution to the effective mass at $T\gg\mu$ is
\begin{equation}
m^2_{\rm eff}(T)=-\mu^2+\frac{\lambda}{24}T^2+\ldots ,
\label{eq:thermal-mass}
\end{equation}
so the symmetric point $\varphi=0$ is stable for $T>T_c=\sqrt{24/\lambda}\,\mu$, and similar formulas hold for gauge and Yukawa couplings. This is the familiar restoration of symmetry at high temperature~\cite{Kirzhnits:1972ut,Dolan:1973qd,Weinberg:1974hy}.

As long as the parent tachyon is light compared to the species scale $\Lambda_s$ of the parent theory~\cite{Dvali:2007hz,vandeHeisteeg:2022btw}, the scale at which the gravitational effective description of the parent breaks down, there is a window
\begin{equation}
T_c\lesssim T\lesssim\Lambda_s
\label{eq:type1-window}
\end{equation}
in which the thermal state built around the symmetric point is perturbatively stable. In the presence of a Hagedorn transition, the species scale must be identified with the Hagedorn temperature, as explained in~\cite{Bedroya:2024ubj}. For a string parent, the window is therefore bounded above by $T_{\rm H}$, beyond which the type-1 instability of Section~\ref{subsec:type2} takes over. In this window, the ring-resummed free energy is real; the ensemble is an ordinary trace with a positive spectrum of excitations, and every statement of Part I applies.

In the Scherk--Schwarz language, a parent tachyon results in a tachyonic Kaluza--Klein zero mode. If the mass gap is sufficiently large, as is often the case, the higher modes are non-tachyonic, and we restrict our attention to this regime. At sufficiently small radii, the Casimir correction can stabilize the tachyon, producing an intermediate range of radii where the potential is real and the bounds hold. A parent tachyon is therefore not necessarily a total obstruction to the bounds. Unless the tachyon is at the species scale, as in the bosonic or type~0 strings, it only removes the large-radius region from their domain of validity. The low-temperature, or equivalently large-radius, region is where the type-2 tachyon leaves its mark. For $T<T_c$, the field is tachyonic; the thermal free energy is complex, and the real parts of its derivatives are not those of a stable ensemble. It is instructive to see explicitly how they fail because the mechanism is different from that of the other types. 

Consider the free contribution of the tachyonic field to the thermal part of the free-energy density,
\begin{equation}
\delta f_{\rm th}(T)=T\int\frac{\dd^dp}{(2\pi)^d}\,\log\Bigl(1-\ee^{-\beta E_p}\Bigr),\qquad E_p=\sqrt{p^2-\mu^2} ,
\label{eq:tachyon-thermal-f}
\end{equation}
which is obtained from the usual Matsubara sum. For $p>\mu$, the energy is real, and the modes contribute as ordinary particles. Near the threshold $p\simeq\mu$, the modes have arbitrarily small real energy, and since $p^{d-1}\dd p=p^{d-2}E\,\dd E$, they behave like a two-dimensional massless gas, with a contribution on the order $-\mu^{d-2}T^3$ with positive entropy and specific heat. For $p<\mu$, the energy is imaginary, $E_p=\ii\omega_p$ with $\omega_p=\sqrt{\mu^2-p^2}$. The branch is fixed by the Feynman prescription $\mu^2\to\mu^2+\ii\epsilon$, and the Boltzmann factor is a phase, $\ee^{-\beta E_p}=\ee^{-\ii\beta\omega_p}$. Its logarithm has a real part that is a periodic function of $\beta$,
\begin{equation}
\real\log\bigl(1-\ee^{-\ii\beta\omega_p}\bigr)=\log\Bigl|2\sin\frac{\beta\omega_p}{2}\Bigr|=-\sum_{k=1}^\infty\frac{\cos(k\beta\omega_p)}{k} ,
\label{eq:log-sin-fourier}
\end{equation}
with logarithmic singularities at $\beta\omega_p=2\pi k$: these are the temperatures at which the $k$-th Matsubara frequency coincides with the frequency of the unstable mode, so the Euclidean fluctuation operator $\omega_k^2+p^2-\mu^2$ has a zero mode. The real part of the tachyonic contribution to the thermal free energy is therefore
\begin{equation}
\begin{aligned}
\real\delta f_{\rm th}&\supset-T\sum_{k=1}^\infty\frac1k\int_{p<\mu}\frac{\dd^dp}{(2\pi)^d}\cos\bigl(k\beta\omega_p\bigr)\\
&=-T\sum_{k=1}^\infty\frac{\Omega_{d-1}}{k(2\pi)^d}\int_0^\mu\dd\omega\,\omega\,(\mu^2-\omega^2)^{\frac{d-2}{2}}\cos(k\beta\omega),
\end{aligned}
\label{eq:tachyon-osc-f}
\end{equation}
where we changed variables from $p$ to $\omega$ using $p=\sqrt{\mu^2-\omega^2}$.

At low temperature, $k\beta\mu\gg1$, the integral is dominated by its endpoints. The endpoint $\omega=0$, where the integrand vanishes linearly, gives a non-oscillating contribution of order $\mu^{d-2}T^3$, which combines with the threshold contribution above. At $\omega=\mu$, the integrand vanishes as $\mu(2\mu)^{(d-2)/2}(\mu-\omega)^{(d-2)/2}$, giving, by the standard asymptotics $\int_0^\mu(\mu-\omega)^\nu\ee^{\ii\lambda\omega}\dd\omega\simeq\ee^{\ii\lambda\mu}\Gamma(\nu+1)\lambda^{-\nu-1}\ee^{-\ii\pi(\nu+1)/2}$ with $\nu+1=d/2$, an oscillating contribution. Using $\Omega_{d-1}\Gamma(d/2)=2\pi^{d/2}$, the oscillating part is
\begin{equation}
\real\delta f_{\rm osc}(T)\simeq-\left(\frac{\mu}{2\pi}\right)^{d/2}T^{\frac{d+2}{2}}\sum_{k=1}^\infty k^{-1-d/2}\cos\left(\frac{k\mu}{T}-\frac{\pi d}{4}\right) .
\label{eq:tachyon-osc-f-asymptotic}
\end{equation}
Each derivative with respect to $T$ acting on the rapidly oscillating cosine brings down a factor $\mu/T^2$, so the derivatives are dominated by the oscillating terms:
\begin{align}
\real s_{\rm osc}(T)&\simeq\left(\frac{\mu}{2\pi}\right)^{d/2}\mu\,T^{\frac{d-2}{2}}\sum_{k=1}^\infty k^{-d/2}\sin\left(\frac{k\mu}{T}-\frac{\pi d}{4}\right),
\label{eq:tachyon-osc-s}\\
\real c_{V,{\rm osc}}(T)&\simeq-\left(\frac{\mu}{2\pi}\right)^{d/2}\mu^2\,T^{\frac{d-4}{2}}\sum_{k=1}^\infty k^{1-d/2}\cos\left(\frac{k\mu}{T}-\frac{\pi d}{4}\right).
\label{eq:tachyon-osc-cv}
\end{align}

We have checked \eqref{eq:tachyon-osc-s} against a direct numerical evaluation of \eqref{eq:tachyon-thermal-f} for $d=3$: the sign pattern and the magnitude of the oscillations are reproduced, with the expected corrections of relative order $T/\mu$. The oscillations do not decay relative to the ordinary thermal contributions. The massless fields of the parent contribute $s\propto T^d$ and $c_V\propto T^d$, and the threshold modes of the tachyon itself contribute $s,c_V\propto\mu^{d-2}T^2$, so the ratios of the oscillating to the regular contributions behave as $(\mu/T)^{(6-d)/2}$ for the entropy and $(\mu/T)^{(8-d)/2}$ for the specific heat. In the dimensions of most interest, $d\leq5$, both ratios grow without bound as $T\to0$, and the real parts of the entropy and of the specific heat change sign in intervals that accumulate at zero temperature; for $d\leq4$, the sum in \eqref{eq:tachyon-osc-cv} converges conditionally but diverges at every Matsubara resonance $T_k=\mu/2\pi k$. In higher dimensions, the oscillations are subleading at very low temperature but still violate positivity in intervals of temperature of order $\mu$.

In the Scherk--Schwarz language, a type-2 tachyon thus produces a complex potential at large radius, whose imaginary part tends to the constant decay rate of the parent vacuum as $\rho\to\infty$ and whose real part has an oscillating dependence on the radius, with a radion mass squared that changes sign infinitely many times on the way to decompactification. There is no region connected to the decompactification limit in which the potential is real, and the low-temperature analysis of Part I does not apply, but in the intermediate-radius window \eqref{eq:type1-window}, when it exists, the potential is real and on the same footing as any other real potential.

\subsection{Type 3: massless scalars of the parent, a positive-temperature thermodynamic instability}
\label{subsec:type5}

The third class of scalars consists of the Kaluza--Klein zero modes of scalar fields that are massless in the higher-dimensional theory, i.e., the moduli $\phi$ of the parent. They are flat directions of the parent, and their potential in the compactification is generated by the Scherk--Schwarz boundary conditions, i.e., by the loop corrections. Such a field becomes tachyonic in the Scherk--Schwarz compactification wherever the curvature of the potential along it is negative, $\partial_\phi^2\cVSS<0$. At fixed $\rho$, the dictionary \eqref{eq:review-dictionary} turns this into the statement that the free-energy density of the parent at fixed temperature is a concave function of the modulus, $\partial_\phi^2f<0$.

In the thermal channel, a type-3 tachyon is the opposite of a type-2 tachyon. A type-2 field is tachyonic at zero temperature, and its thermal mass stabilizes it at high temperature, as in \eqref{eq:thermal-mass}. A type-3 field is massless at zero temperature, and its thermal mass is negative. With $\phi$ normalized in Planck units such that its kinetic term is $\frac12M_{d+1}^{d-1}(\partial\phi)^2$ in the parent and $\frac12M_d^{d-2}(\partial\phi)^2$ in the compactification, the free-energy density of the thermal gas acts as its potential, and its thermal mass squared is
\begin{equation}
m_\phi^2(T)=M_{d+1}^{1-d}\,\partial_\phi^2f(T,\phi)=M_d^2\,\partial_\phi^2\cVSS ,
\label{eq:moduli-thermal-mass}
\end{equation}
where the second equality follows from $\VSS=\beta f$, $M_d^{d-2}=M_{d+1}^{d-1}\beta$, and identifies the thermal mass of the parent field with the mass of its zero mode in the compactification. 

Massive parent scalars or higher Kaluza--Klein modes are generally not made tachyonic by these thermal corrections, and if they were, they would still be classified as type 3. Thus, we restrict our attention to massless scalars of the parent that become tachyonic at positive temperature. Even then, we do not expect to have these tachyons unless the higher-dimensional theory is supersymmetric. Otherwise, exactly massless fields are unusual: a scalar of a non-supersymmetric parent that is massless at tree level is generically lifted by the quantum corrections of the parent itself, already at zero temperature. Then, the scalar is either massive, and its Kaluza--Klein modes are not tachyonic, or it is tachyonic already in the parent, which is type 2. 

When the higher-dimensional theory is supersymmetric, on the other hand, these tachyons are typical. Its moduli are then exactly massless; the Scherk--Schwarz potential is nonpositive wherever it is real, as we show in Section~\ref{subsec:spin-twist}, and it generically depends on the moduli through the masses and couplings of the states that propagate in the loops. For example, for Scherk--Schwarz compactifications of supersymmetric string theories, the one-loop potential is negative and exponential in the dilaton in the weak-coupling limit and at large radius, and therefore the dilaton is tachyonic at one loop. Indeed, the one-loop potential in the lower-dimensional string frame does not depend on the string coupling, and the Weyl rescaling to the lower-dimensional Einstein frame multiplies it by a positive power of the lower-dimensional string coupling. Where the potential is negative, its second derivative along the dilaton is therefore negative.\footnote{Here the dilaton is varied at fixed radius in string units. At large radius, the potential is the Casimir term $-a\ee^{-\lambda_{\rm C}\rho}$ of Part I, discussed in Section~\ref{subsec:type3}, which depends on the moduli only through $\rho$, defined in the parent Planck units of \eqref{eq:review-ansatz}, so this direction overlaps with the radion. The dilaton of the parent at fixed $\rho$ is lifted by the massive string states: a state of mass $M\gg T$ contributes $-T(MT/2\pi)^{d/2}\ee^{-M/T}$ per degree of freedom to $f$; its mass in parent Planck units grows as a positive power of the string coupling, and its contribution is therefore a concave function of the dilaton, so the dilaton of the parent is tachyonic at fixed $\rho$ as well, with a mass squared suppressed by the Boltzmann factor. In general, the radion and the moduli are mixed by the mass matrix, and the tachyons are the negative eigenvalues of the Hessian of $\cVSS$ with respect to $\rho$ and $\phi$.} In fact, the string theory tests of Section~\ref{sec:evidence}, which study the Scherk--Schwarz circles of the supersymmetric heterotic, type IIA, and type IIB strings, are all examples of such cases. A type-3 tachyon is a thermodynamic instability that only appears at non-zero temperatures and makes otherwise stable locally flat moduli unstable.

As with the other tachyons, a type-3 tachyon makes the potential complex at higher loop order with an imaginary part proportional to $|m_\phi^2|^{d/2}$, as shown in Appendix~\ref{app:complex}. In string theory, massless moduli generally acquire an exponential potential, so their tachyonic masses are naturally of order $|m_\phi^2|= |\partial_\phi^2\cVSS M_d^2|\sim |\cVSS M_d^2|$. Since $\cVSS M_d^2=\VSS \beta^{-1}M_{d+1}^{1-d}=\hat fM_{d+1}^2$, the tachyonic mass is of order the Hubble rate that the free energy density would produce, $H^2\sim |\hat{f}|M_{d+1}^2$. Thus, the imaginary part of the potential signals a long-wavelength instability, generally at the gravitational scale $|m_\phi|^{-1}\sim \ell_{\rm grav}$, where $\ell_{\rm grav}$ is the shortest scale on which the gravitational field produced by the thermal energy density becomes important. As we discuss later, even when such tachyons are present, we still expect the gas to be described by a microscopic thermal ensemble on small scales.

\subsection{Type 4: the radion, a gravitational instability}
\label{subsec:type3}

The radion is the field whose potential the bounds constrain, and Part I showed that it is necessarily tachyonic at every critical point of a real Scherk--Schwarz potential. For example, when the parent theory is supersymmetric, the radion is massless at tree level, but the loop corrections, i.e., the free energy of the thermal gas, make it tachyonic. At large radius for a supersymmetric parent, where the potential is the Casimir term $-a\ee^{-\lambda_{\rm C}\rho}$ of Part I, the radion mass squared is $-a\lambda_{\rm C}^2\ee^{-\lambda_{\rm C}\rho}M_d^2<0$ everywhere: the radion is tachyonic at every radius, with a tachyonic mass of order the Hubble rate that the thermal energy density would produce. This is the statement, familiar from the thermal side, that hot flat space is gravitationally unstable at sufficiently long wavelengths at any temperature, seen from the lower-dimensional side. As we will show, a tachyonic radion is an instability of the thermal state of the parent theory under variations of the metric, i.e., a gravitational instability.

In the thermal reading of the Euclidean geometry, the radion is the component $g_{\tau\tau}$ of the metric along the thermal circle. A spatially varying radion, $\rho(x)$, is therefore a spatially varying redshift factor, and by the Tolman relation~\cite{Tolman1930}, it is a spatially varying local temperature,
\begin{equation}
T_{\rm loc}(x)=\frac{1}{\beta\sqrt{g_{\tau\tau}(x)}}=T\,\ee^{-\alpha_d[\rho(x)-\rho_0]},\qquad \frac{\delta T_{\rm loc}}{T}=-\alpha_d\,\delta\rho ,
\label{eq:tolman}
\end{equation}
while the asymptotic temperature $T$, set by the circumference of the circle at infinity, is held fixed. A configuration with a nonconstant radion is thus a thermal state in which the local temperature varies from place to place in equilibrium with a gravitational potential, exactly as the temperature of a gas in a static gravitational field is higher at the bottom of the potential well.

A negative radion mass squared,
\begin{equation}
m_\rho^2=M_d^2\,\partial_\rho^2\cVSS<0 ,
\label{eq:radion-mass}
\end{equation}
means that a long-wavelength variation of the local temperature, of wavelength longer than $|m_\rho|^{-1}$, lowers the total free energy and grows exponentially in time. This is a gravitational instability of the thermal state: in the absence of gravity, the free energy of a system with positive specific heat is minimized by a uniform temperature, and a variation of the local temperature at fixed asymptotic temperature costs free energy. With gravity, the variation of $g_{\tau\tau}$ is accompanied by a variation of the Newtonian potential, whose energy is negative, and the balance is decided by the curvature of the Einstein-frame potential. Unlike the thermal mass \eqref{eq:moduli-thermal-mass} of a type-3 field, $m_\rho^2$ is not the curvature of the free energy along a field of the parent at fixed temperature. By \eqref{eq:first-derivative-identity} and \eqref{eq:second-deriv-identity-boxed}, it is
\begin{equation}
m_\rho^2=-M_d^2\Bigl[c_d\,\partial_\rho\cVSS+\frac{d-2}{d-1}\,\ccV+\frac{d}{d-1}\,\cs\Bigr] ,
\end{equation}
in which the terms proportional to $\partial_\rho\cVSS$ and $\cs$ come from the Weyl factor, i.e., from the gravitational response to the change of the local temperature. At a critical point, the balance is always lost: there $\partial_\rho\cVSS=0$, and $m_\rho^2<0$, so the very positivity of the entropy and specific heat that makes the uniform state locally stable against non-gravitational perturbations is what makes it gravitationally unstable.

The instability is related to, but distinct from, the classic Jeans instability of hot flat space~\cite{Gross:1982cv}. The Jeans instability is the growth of density perturbations of the gas under its own gravity at wavelengths longer than the Jeans length $\lambda_J\sim c_s/\sqrt{G_{d+1}\varepsilon}$, where $c_s$ is the sound speed, and $G_{d+1}$ and $\varepsilon$ are Newton's constant and energy density of the $(d{+}1)$-dimensional theory, respectively; it involves the perturbations of the spatial metric and the pressure of the gas. The radion instability involves the perturbation of $g_{\tau\tau}$, i.e., of the local temperature, and it is controlled by the curvature of the potential, which in turn is fixed by the specific heat and the entropy through \eqref{eq:second-deriv-identity-boxed}. The two instabilities occur at the same parametric scale. At a critical point, $\cVSS=\frac{d-2}2\cs$, so $|m_\rho^2|\sim\cVSS M_d^2\sim G_d\,\varepsilon_d\sim c_s^2/\lambda_J$, where we used $\varepsilon_d=\beta\varepsilon$ and $G_d=G_{d+1}/\beta$. Like the Jeans instability of a gas with $c_s^2>0$, and unlike the gravo-thermal instability associated with $c_s^2<0$ that we discuss in Section~\ref{subsec:motivation}, the radion instability affects only long wavelengths. 

Two properties of the instability will be essential in the next section. First, as discussed above, it is a long-wavelength instability, generally occurring at the gravitational scale $\ell_{\rm grav}$. At weak gravitational coupling, $\ell_{\rm grav}$ is parametrically longer than the thermal wavelength, so the instability should not affect the thermodynamics of the gas on scales between $1/T$ and $\ell_{\rm grav}$. Second, the one-loop potential gives the radion the negative mass squared \eqref{eq:radion-mass}. Resumming this mass in the radion propagator and evaluating the resulting fluctuation determinant gives the contribution $\Delta V_{\rho,\mathrm{res}}$ discussed in Appendix~\ref{app:complex}. Writing $\Delta\check V_{\rho,\mathrm{res}}=\Delta V_{\rho,\mathrm{res}}/M_d^d$, we find
\begin{equation}
\imag\Delta V_{\rho,\mathrm{res}}\simeq-\frac{\pi}{2}\,\frac{|m_\rho^2|^{d/2}}{(4\pi)^{d/2}\,\Gamma(\frac d2+1)}\quad\Longrightarrow\quad\frac{|\imag\Delta\check V_{\rho,\mathrm{res}}|}{|\cVSS^{(1)}|}\sim\frac{\bigl|\partial_\rho^2\cVSS^{(1)}\bigr|^{d/2}}{|\cVSS^{(1)}|}\sim\bigl|\cVSS^{(1)}\bigr|^{\frac{d-2}{2}}\ll1 ,
\label{eq:radion-imaginary}
\end{equation}
where the first expression is the standard one-loop imaginary part of a real scalar of negative mass squared in $d$ dimensions, derived in Appendix~\ref{app:complex}, and the estimate uses $|m_\rho^2|\sim\cVSS M_d^2$ in Planck units. The ratio is suppressed by $d-2$ powers of the Hubble rate in Planck units. The imaginary part is the decay rate of the uniform thermal state into a gravitationally clumped one, and it is tiny: the instability is slow, on the time scale $\ell_{\rm grav}$, and it is a large-scale phenomenon.

\subsection{Type 5: Wilson-line axions, a charge instability}
\label{subsec:type4}

The fifth class of scalars consists of the Wilson-line axions $a^I$ of the circle, which correspond to imaginary chemical potentials of the parent grand-canonical ensemble by \eqref{eq:review-holonomy}. Their mass matrix at trivial holonomy is $M_a^2=g^2\chi$, where $\chi$ is the charge-susceptibility matrix, as shown in \eqref{eq:axion-identity}. A tachyonic axion, or equivalently a negative eigenvalue of the Hessian in the axion directions, would therefore correspond to a negative charge susceptibility, which is a charge instability of the thermal ensemble: a fluctuation of the charge would lower the free energy and grow. At trivial holonomy, this cannot happen for real potentials for the same reason that a variance cannot be negative,
\begin{equation}
u^I\chi_{IJ}u^J=\frac\beta\Vol\Bigl\langle\bigl(u^IQ_I-\langle u^IQ_I\rangle\bigr)^2\Bigr\rangle\geq0 ,
\label{eq:chi-covariance}
\end{equation}
which holds for any real vector $u$ as long as the canonical ensemble at $a=0$ is an ordinary trace with a positive Gibbs measure.

In string theory, the trace is over the physical string states, and the susceptibility is the sum over charged states
\begin{equation}
\chi_{IJ}=\beta\sum_{s}q^s_Iq^s_J\int\frac{\dd^dp}{(2\pi)^d}\frac{\ee^{\beta E_s}}{(\ee^{\beta E_s}\mp1)^2} ,
\label{eq:chi-string}
\end{equation}
which is manifestly positive wherever the potential is real. The masses of the Wilson-line axions at trivial holonomy are the Debye masses of the string gas. Wherever the potential is real, a type-5 tachyon therefore never arises at $a=0$. Where the potential is complex because of type-3 or type-4 tachyons, the same conclusion holds under the assumption of Section~\ref{sec:complex}: on scales much shorter than $\ell_{\rm grav}$, the thermal gas is described by an ordinary thermal ensemble, to which \eqref{eq:chi-covariance} applies. The difference from the radion is that the axion mass at $a=0$ has no gravitational contribution: it is fixed by the charge fluctuations of the gas alone, so a tachyonic axion at $a=0$ would be an instability of the gas itself rather than a long-wavelength gravitational instability. The grand-canonical ensemble at vanishing chemical potential exists whenever the canonical one does. Moreover, trivial holonomy is the global minimum of the potential in the axion directions at fixed radius and moduli, since $|Z(\beta,a)|\leq Z(\beta,0)$ by the positivity of the charge-sector decomposition, as shown in Part I. This is the reason why, in the next section, we can work at trivial holonomy.

At nontrivial holonomy, the situation changes, as the following simple example illustrates. The Hessian at generic $a$ is the second derivative of $-\Vol^{-1}\log\Tr[\ee^{\ii aQ}\ee^{-\beta H}]$, where the twisted trace is not necessarily be positive. The axion mass matrix is therefore $-\beta^{-1}\partial^2_\mu f$ evaluated at an imaginary chemical potential, which need not be a covariance. For a single free bosonic mode of energy $E$ and charge $q$, the contribution to $\log Z(\beta,a)$ is $-\log(1-z)-\log(1-\bar z)$ with $z=\ee^{-\beta E+\ii aq}$, and
\begin{equation}
\partial_a^2\Bigl[-\log(1-z)-\log(1-\bar z)\Bigr]=-2q^2\,\real\frac{z}{(1-z)^2}=-2q^2\sum_{n=1}^\infty n\,\ee^{-n\beta E}\cos(naq) .
\label{eq:free-boson-axion-hessian}
\end{equation}
At $a=0$, every term contributes positively to $\partial_a^2\VSS=-\Vol^{-1}\partial_a^2\log Z$, as it must. At $aq=\pi$, the sum gives $-\partial^2_a\log Z=-2q^2\ee^{-\beta E}/(1+\ee^{-\beta E})^2$, and the mode contributes negatively to the axion Hessian. The holonomy has turned the thermal boundary condition of the charged boson into an antiperiodic one, and a periodic-to-antiperiodic exchange flips the sign of its contribution. For a fermionic mode, the signs are reversed. Whether the axions are tachyonic at a given nontrivial holonomy is thus a question about the spectrum, not a consequence of positivity. We therefore only expect our results to hold for $a=0$, which corresponds to a grand-canonical ensemble at vanishing chemical potential, where we show that Wilson-line axions must be non-tachyonic and are strictly massive when every charge direction is carried by perturbative states, as discussed in Part I. The same is not true for every value of $a$, and there are indeed string theory examples with tachyonic Wilson-line axions, as reviewed in Section~\ref{subsec:evidence-axions}.

\subsection{Summary}
\label{subsec:tachyon-summary}

The five types of tachyons and their thermodynamic meanings are collected in Table~\ref{tab:tachyons}. Two of them, the Hagedorn tachyon and the parent tachyon, are instabilities of the thermal ensemble itself, due to the ultraviolet and infrared spectrum of the parent theory, on scales of order the thermal wavelength. Where they are present, the real parts of the entropy and of the specific heat can fail to be positive, and the bounds of Part I are not merely unproven but false. In the next section, we explore whether the bounds of Part I continue to apply in the presence of the other three types of tachyons.  We show that at trivial holonomy, type-5 tachyons do not exist. Moreover, we argue that the thermodynamic proofs of the slope and curvature bounds remain valid for the real part of the scalar potential even when type-3 or type-4 tachyons exist. In particular, we show that if the bounds are violated, a pathological gravo-thermal instability appears in microscopic fluid on all scales. 

\begin{table}[tbp]
\centering
\small
\begin{tabular}{llp{4.8cm}l}
\toprule
type & tachyonic field & thermodynamic meaning & ${\mathrm{Sgn}}(\real s)$, ${\mathrm{Sgn}}(\real c_V)$\\
\midrule
1 & winding mode & $\omega(E)\sim\ee^{\beta_{\rm H}E}$: no canonical ensemble for $T>T_{\rm H}$ & negative at sufficiently high $T$\\
2 & parent & unstable parent vacuum, regulated by the thermal mass at intermediate $T$ & necessarily oscillate at low $T$\\
3 & massless parent scalar & positive-temperature thermodynamic instability from a negative thermal mass & positive$^\dagger$\\
4 & radion & gravitational instability of the thermal state under variations of the Tolman temperature & positive$^\dagger$\\
5 & Wilson-line axion & charge instability & this tachyon does not exist$^\dagger$\\
\bottomrule
\end{tabular}
\caption{The five types of tachyons of a Scherk--Schwarz compactification at trivial holonomy $(a=0)$ and their meaning for the thermal ensemble of the parent theory. Entries with $^\dagger$ assume small-scale thermodynamics, which we explain in Sec.~\ref{sec:complex}.}
\label{tab:tachyons}
\end{table}

\section{Bounds for loop-corrected complex potentials}
\label{sec:complex}

This section contains the main generalization of Part I. The bounds of Part I were proved for real potentials, and the argument used the reality in an essential way: when the potential is real, the Euclidean kernel is a positive operator, or equivalently, the corresponding free energy is that of a stable ensemble. Yet Part I showed that the radion is tachyonic at every critical point of a real potential. Where loop corrections make the radion mass squared negative, the loop of the resummed radion propagator gives the potential an imaginary part upon analytic continuation. The same happens when a massless scalar of the parent is tachyonic, which, as we saw in Section~\ref{subsec:type5}, is typical when the parent is supersymmetric. Taken literally, the bounds of Part I therefore apply to the real one-loop potential but do not directly constrain the real part of the resummed potential, even when its imaginary part is parametrically small.

Here, we show that this is not the case under an assumption, which we state in Section~\ref{subsec:assumption} and motivate in Section~\ref{subsec:motivation}: if the parent theory has no tachyon at zero temperature, then below the Hagedorn temperature, its thermal states are described by a microscopic thermal ensemble on scales much shorter than the Hubble scale, which entails the positivity of the entropy, specific heat, and charge susceptibility. As long as the only sources of complexity are the radion and the massless scalars of the parent, the bounds then hold for the real part of the potential.

\subsection{The assumption}
\label{subsec:assumption}

Consider a Scherk--Schwarz compactification whose parent theory has no tachyon at zero temperature, i.e., no tachyon of type 2, in the range of temperatures
\begin{equation}
T<T_{\rm H} ,
\label{eq:no-type12}
\end{equation}
where $T_{\rm H}$ is the temperature at which the Hagedorn instability sets in, if there is one. For the ten-dimensional strings, $T_{\rm H}$ is the Hagedorn temperature of Appendix~\ref{app:hagedorn}. This excludes tachyons of types 1 and 2. Tachyons of types 3 and 4 are allowed, and as we explain below, a tachyon of type 5 does not arise at trivial holonomy.

At one loop, the potential is real in this range since the tree-level spectrum is non-tachyonic, and the results of Part I hold. The potential can become complex once the loop-induced masses are resummed in the propagators running in a loop. For example, in the large-radius regime, the scalar potential of Scherk--Schwarz compactifications of supersymmetric theories is dominated by the leading negative exponential in $\rho$, for which $\partial_\rho^2\cVSS^{(1)}<0$. The same negative potential typically makes the massless scalars of the parent, such as the dilaton of the supersymmetric strings, tachyonic as well, as discussed in Section~\ref{subsec:type5}. In such cases, the resummed potential has a small but nonzero imaginary part. Therefore, it is very important to determine whether the real part of the resummed potential still satisfies the bounds.

The bounds come down to the positivity of the entropy, specific heat, and charge susceptibility, which are positive in any thermal ensemble. When there are type-3 or type-4 tachyons, the question is therefore whether the thermal state of the parent theory is described by such an ensemble on small scales, even though it is unstable on large scales. The relevant scales are those on which the thermal gas does not feel its own gravity,
\begin{equation}
\frac1T\ll\ell\ll\ell_{\rm grav} ,
\label{eq:small-scale-window}
\end{equation}
where $\ell_{\rm grav}$ is the gravitational scale, the shortest scale on which the gravitational field produced by the thermal energy density matters, and the expected scale of the type-3 and radion tachyons. In the perturbative regime, this range is enormous: $\ell_{\rm grav}^{-1}$ is of order the Hubble rate that the thermal energy density would produce, $H^2\sim G_{d+1}\varepsilon\sim T^{d+1}/M_{d+1}^{d-1}$, so $\ell_{\rm grav}T\sim(M_{d+1}/T)^{(d-1)/2}$, which in string units reads $g_s^{-1}(M_s/T)^{(d-1)/2}$ and is parametrically large at weak coupling and away from the string scale. It grows without bound as the temperature is lowered, so the range \eqref{eq:small-scale-window} exists at every temperature in \eqref{eq:no-type12} at weak coupling. When there is a type-5 tachyon at trivial holonomy, the real part of the charge susceptibility has a negative eigenvalue, which implies a charge instability at all scales. If we expect the thermal state to be described by a stable canonical ensemble at sufficiently small scales, type-5 tachyons must be absent when Wilson-line axions are set to zero.

Thus, the assumption we make is the following:
\begin{quote}
\textit{Small-scale thermodynamics.} If the parent theory has no tachyon at zero temperature, then at every temperature below the Hagedorn instability, $T<T_{\rm H}$, the thermal state of the parent theory on the scales \eqref{eq:small-scale-window}, much shorter than the Hubble scale, is described by a microscopic thermal ensemble in equilibrium at the local Tolman temperature.
\end{quote}
This assumption immediately entails the positivity of the densities of entropy, specific heat, and charge susceptibility. In a box of volume $v$ and size $\ell$ in the range \eqref{eq:small-scale-window}, the ensemble is an ordinary trace with the positive Gibbs probabilities $p_r=\ee^{-\beta E_r}/Z$. The three densities are an entropy, a variance, and a covariance,
\begin{equation}
\begin{gathered}
v\,s=-\sum_rp_r\log p_r>0,\qquad v\,T^2c_V=\langle E^2\rangle-\langle E\rangle^2>0,\\
v\,\chi_{IJ}=\beta\bigl(\langle Q_IQ_J\rangle-\langle Q_I\rangle\langle Q_J\rangle\bigr)\succ0 ,
\end{gathered}
\label{eq:box-positivity}
\end{equation}
where $\langle\cdot\rangle$ is the Gibbs average at vanishing chemical potential, as in \eqref{eq:chi-covariance}. Since we assume the gas contains a nontrivial spectrum of excitations, with states carrying charges in every independent charge direction, the densities must be strictly positive.

Up to boundary effects suppressed by $1/(\ell T)$, the densities of a box in this range are the real parts of the thermodynamic functions that describe the infinite system,
\begin{equation}
\real s=-\partial_T\real f,\qquad \real c_V=T\partial_T\real s, \qquad \real \chi = -\frac{\partial^2 \real f}{\partial\mu^I\partial\mu^J}.
\label{eq:real-thermo}
\end{equation}
This holds because the imaginary part of the free energy is generated only at long wavelengths. The real entropy, specific heat, and susceptibility densities in the finite box differ from the real parts of the same quantities, formally calculated in the infinite-volume limit, only by terms suppressed by $1/(\ell T)$. We therefore make the mild assumption that the positivity conditions apply to the real parts of the densities calculated in the infinite-volume limit. This condition is independent of the box size and the infrared cutoff. The resummed radion determinant gives the imaginary part in \eqref{eq:radion-imaginary}. A type-3 tachyon of the same mass scale gives a contribution of the same size. Relative to the one-loop potential, the suppression is $|\cVSS^{(1)}|^{(d-2)/2}$, or $d-2$ powers of $H/M_d$. The imaginary part comes from momenta $k^2<|m_\rho^2|\sim\ell_{\rm grav}^{-2}$, for which the resummed inverse propagator is negative and the $\ii\epsilon$ prescription fixes the branch of the logarithm (Appendix~\ref{app:complex}). Radion and moduli modes with $k\gg\ell_{\rm grav}^{-1}$ contribute only to the real part of the determinant. The imaginary part is therefore a large-scale effect, which does not belong to the local state.

For small-scale thermodynamics to apply, the parent theory must have no tachyon at zero temperature, not only at the temperature under consideration. The reason is that the entropy density, which vanishes at zero temperature, is the integral of the specific heat,
\begin{equation}
\real s(T)=\int_0^T\frac{\dd T'}{T'}\,\real c_V(T') .
\label{eq:s-integral}
\end{equation}
If the parent theory had a tachyon at zero temperature, even one stabilized by the thermal mass above $T_c$ as in Section~\ref{subsec:type1}, the real part of the specific heat would oscillate in sign at low temperature, as in \eqref{eq:tachyon-osc-cv}. Then, the integral \eqref{eq:s-integral} would not necessarily be positive, and if the potential is made complex above $T_c$ by type-3 or type-4 tachyons, there would be no reason to expect a microscopic thermal ensemble either. When the parent tachyon is stabilized and the potential is real, the results of Part I apply directly. When the potential remains complex, however, we do not assume small-scale thermodynamics and therefore do not extend the bounds to the real part of the potential.

Given the assumption, the bounds naturally follow for the real part of the potential. The identities \eqref{eq:first-derivative-identity} and \eqref{eq:second-deriv-identity-boxed} are linear in the potential, so they hold separately for its real and imaginary parts, and $\real s$, $\real c_V$, and $\real \chi$ are related to $\real\cVSS$ exactly as $s$, $c_V$, and $\chi$ are related to a real $\cVSS$, with $\real c_V=T\partial_T\real s$ following from the definitions. The assumption therefore implies
\begin{equation}
\boxed{\ \real s(T)>0,\qquad\real c_V(T)>0, \qquad \real \chi\succ0\qquad\text{for}\quad T<T_{\rm H}\ } ,
\label{eq:main-result}
\end{equation}
and substituting \eqref{eq:main-result} into the identities gives the slope, curvature, and axion bounds for $\real\cVSS$,
\begin{equation}
\begin{gathered}
\partial_{\rho}\real\cVSS>-c_d\,\real\cVSS,\qquad
\partial_{\rho}^2\real\cVSS+\frac{d+2}{2}c_d\,\partial_{\rho}\real\cVSS+\frac d2c_d^2\,\real\cVSS<0, \\
\left. \frac{\partial^2 \real \cVSS} {\partial a^I\partial a^J} \right|_{a=0}\succ 0,
\label{eq:real-part-bounds}
\end{gathered}
\end{equation}
wherever the only tachyons are the radion and the massless scalars of the parent. By the axion bound for $\real \cVSS$, the Hessian of the real part of the potential in the axion directions at $a=0$ is positive definite, so a type-5 tachyon cannot arise at trivial holonomy.

Let $\rho=\rho_c$ be a critical point of the real part, $\partial_\rho\real\cVSS(\rho_c)=0$. Then
\begin{equation}
\begin{gathered}
\real\cVSS(\rho_c)=\frac{d-2}{2}\,\real\cs(\rho_c)>0,\\
\partial_\rho^2\real\cVSS(\rho_c)=-\frac{d-2}{d-1}\,\real\ccV(\rho_c)-\frac{d}{d-1}\,\real\cs(\rho_c)<0 ,
\end{gathered}
\label{eq:real-critical-point}
\end{equation}
and, under the assumption, the instability theorem of Part I extends verbatim: no critical point of the real part of a Scherk--Schwarz potential that is complex only through the radion and the massless scalars of the parent is perturbatively stable, and every such critical point has positive energy. As in Part I, the theorem applies to theories whose potential is defined around a Minkowski background, in the sense of Section~\ref{sec:allorders}. The conclusion is self-consistent: the theorem says that the radion is tachyonic at the critical point, which is what made the potential complex in the first place, and the assumption concerns only the gas on scales shorter than $\ell_{\rm grav}$, on which this tachyon, like a type-3 tachyon, is not felt.

\subsection{The motivation}
\label{subsec:motivation}

The canonical ensemble at temperature $T$ is the trace of $\ee^{-\beta H}$ over the spectrum of the parent theory, and we know of two reasons why such an ensemble cannot exist. One has to do with the ultraviolet spectrum of states: if the density of states grows exponentially, $\omega(E)\sim\ee^{\beta_{\rm H}E}$, the trace \eqref{eq:hagedorn-Z} diverges for $T>T_{\rm H}$, which is the type-1 instability. The other has to do with the infrared spectrum of states: if the parent vacuum has a local tachyonic instability, the Hamiltonian of the quadratic fluctuations around it is not bounded below already at microscopic scales, and as we saw in Section~\ref{subsec:type1}, the real parts of the entropy and the specific heat oscillate in sign at low temperature. Both are properties of the spectrum of the higher-dimensional theory, and both are excluded by the hypotheses of the assumption.

The radion tachyon is of neither kind because the radion is a purely lower-dimensional field. In the thermal channel, it is the component $g_{\tau\tau}$ of the metric along the Euclidean time circle, i.e., the local temperature, and not a state in the spectrum over which the trace is taken. Its tachyonic mass is a property of the thermal state in the presence of gravity, a long-wavelength instability at the scale $\ell_{\rm grav}$. The type-3 tachyons are of the same kind: the moduli of the parent are massless at zero temperature, so the spectrum of the parent contains no tachyon. Their tachyonic mass is generated by thermal corrections and signals an instability at the same scale $\ell_{\rm grav}$, as discussed in Section~\ref{subsec:type5}. On the scales \eqref{eq:small-scale-window}, neither instability is felt. The Newtonian potential generated by an energy density $\varepsilon$ over a region of size $\ell$ is of order $G_{d+1}\varepsilon\ell^2\sim(\ell/\ell_{\rm grav})^2$, which is small for $\ell\ll\ell_{\rm grav}$. On such scales, the thermal gas does not feel its own gravity, and its equilibrium and its fluctuations are those of the gas in flat space, with the local temperature set by the Tolman factor of the slowly varying background. This is the standard hierarchy behind local thermodynamic equilibrium in gravitational systems~\cite{Tolman1930,Padmanabhan:1989gm}.

The same reasoning distinguishes the radion from the Wilson-line axions. Both are components of higher-dimensional fields along the thermal circle, $g_{\tau\tau}$ and $A_\tau$, but their masses at trivial holonomy have different origins. The radion mass squared \eqref{eq:radion-mass} is the curvature of the Einstein-frame potential, which by \eqref{eq:second-deriv-identity-boxed} combines the specific heat, the entropy, and the potential itself with coefficients that come from the Weyl factor, i.e., from the gravitational response to a change of the local temperature. It can be negative while $\real s>0$ and $\real c_V>0$, and at a critical point, it must be. The axion mass matrix at $a=0$, on the other hand, is $g^2\chi$ by \eqref{eq:axion-identity}, with no gravitational contribution; it is the Debye mass of the local state. A tachyonic axion at $a=0$ would require a negative eigenvalue of the susceptibility, which is an instability of the local state itself. At fixed charge density $n$, the free-energy density is the Legendre transform of $f(T,\mu)=f(T,0)-\frac12\chi_{IJ}\mu^I\mu^J+\ldots$, i.e., $f(T,0)+\frac12n_I(\chi^{-1})^{IJ}n_J+\ldots$, so moving a charge density $\delta n$ from one half of a box of volume $v$ to the other changes the free energy by $\frac v2\,\delta n_I(\chi^{-1})^{IJ}\delta n_J$, which is negative for $\delta n$ along a negative eigenvector of $\chi$ for every $v$, including the small boxes of \eqref{eq:small-scale-window}. Such a charge instability would leave the gas without a microscopic thermal ensemble on any scale, so it is excluded by the assumption, whereas the type-3 and radion tachyons are compatible with it.

A secondary justification comes from following the formal expressions for the entropy and specific heat as functions of the temperature. At low temperature, the temperature-dependent part of the potential is dominated by the real one-loop Casimir term of the massless fields, $-\beta aT^{d+1}$, whose entropy and specific heat are positive,
\begin{equation}
\real s=(d+1)aT^d>0,\qquad\real c_V=d(d+1)aT^d>0 ,
\end{equation}
up to exponentially small and gravitationally suppressed corrections. The reduction of the parent vacuum energy, if any, carries neither entropy nor specific heat. Suppose that one of the formal expressions turned negative at some temperature, and let $T_*$ be the lowest temperature at which either vanishes. By \eqref{eq:s-integral}, $\real s(T_*)>0$ since the integrand is positive on $(0,T_*)$. Thus, the entropy cannot vanish while the specific heat remains positive, and the specific heat is the first to turn negative. Just above $T_*$,
\begin{equation}
\real c_V<0<\real s .
\label{eq:cv-first}
\end{equation}
This is the ordering found above the Hagedorn temperature in \eqref{eq:hagedorn-signs}.

Moreover, the ratio of the two is the sound speed squared of the gas. On the scales \eqref{eq:small-scale-window}, the gas in local equilibrium is a relativistic fluid~\cite{Kovtun:2012rj} with the stress tensor $T^{\mu\nu}=(\varepsilon+p)u^\mu u^\nu+p\,g^{\mu\nu}$, and at zero charge density, its local equilibrium states are labeled by the temperature alone. Writing the energy and momentum conservation equations $\partial_\mu T^{\mu\nu}=0$ to linear order around the uniform state at rest, with $u^\mu\simeq(1,v)$, gives $\partial_t\delta\varepsilon+(\varepsilon+p)\nabla\cdot v=0$ and $(\varepsilon+p)\partial_tv=-\nabla\delta p$. Since $\delta p$ and $\delta\varepsilon$ are both determined by $\delta T$, then $\delta p=(\partial_Tp/\partial_T\varepsilon)\,\delta\varepsilon$, and eliminating $v$ gives $\partial_t^2\delta\varepsilon=c_s^2\nabla^2\delta\varepsilon$ with
\begin{equation}
c_s^2=\frac{\partial p}{\partial\varepsilon}=\frac{\partial_Tp}{\partial_T\varepsilon}=\frac{\real s}{\real c_V} ,
\label{eq:sound-speed}
\end{equation}
where we used $p=-f$, $\varepsilon=f+Ts$, $\partial_Tp=s$ and $\partial_T\varepsilon=T\partial_Ts=c_V$ for the real parts, which are the thermodynamic functions of the local state. Since $\varepsilon+p=Ts$, the momentum equation is nondegenerate as long as $\real s>0$, which by \eqref{eq:cv-first} is the case just above $T_*$. The dispersion relation of the sound waves is $\omega^2=c_s^2k^2$. Including the self-gravity of the fluid, which matters on scales comparable to $\ell_{\rm grav}$, the Newtonian analysis in four dimensions gives the Jeans dispersion relation~\cite{Jeans1902,Gross:1982cv}
\begin{equation}
\omega^2=c_s^2k^2-4\pi G\rho_m ,
\label{eq:jeans}
\end{equation}
with $\rho_m$ the mass density; in $d+1$ dimensions, $4\pi G\rho_m$ is replaced by a positive multiple of $G_{d+1}\varepsilon$. 

A mode of wavenumber $k$ for which the right-hand side is negative does not oscillate but grows exponentially, $\delta\varepsilon\propto\ee^{\gamma t}$ with
\begin{equation}
\gamma=\sqrt{4\pi G\rho_m-c_s^2k^2} .
\label{eq:jeans-rate}
\end{equation}
For $c_s^2>0$, the unstable wavelengths are those longer than the Jeans length, $k<k_J=\sqrt{4\pi G\rho_m}/c_s\sim\ell_{\rm grav}^{-1}$, and their growth rate is bounded by $\sqrt{4\pi G\rho_m}\sim\ell_{\rm grav}^{-1}$. On shorter scales, the pressure wins; sound propagates, and the equations are hyperbolic. This is the gravitational instability of hot flat space, which is related to the instabilities associated with type-3 and radion tachyons. For $c_s^2<0$, on the contrary, $c_s^2k^2-4\pi G\rho_m$ is negative for every $k$, and the growth rate $\gamma=\sqrt{|c_s^2|k^2+4\pi G\rho_m}$ increases without bound at short wavelengths. A negative ratio $\real s/\real c_V$ therefore means a Jeans instability at all lengths, including the thermal scales themselves, and the instability survives even when gravity is switched off because $\gamma\to|c_s|k$ as $G\to0$. This is very strange, since we expect a gravitational instability to apply only at large length scales. The equations are then elliptic in the time direction rather than hyperbolic, so the initial-value problem is ill posed, and the gas has no stable local equilibrium on any scale. We call the instability associated with a negative sound speed squared, which happens when the specific heat is negative while the entropy is positive, the gravo-thermal instability.

The name gravo-thermal instability is used in a similar fashion in astrophysics for self-gravitating systems with negative specific heat~\cite{Antonov1962,LyndenBellWood1968,LyndenBell1977}: a gravitationally bound system that loses energy contracts and heats up, which drives a further outflow of energy, and the runaway is the gravo-thermal catastrophe. Here, as opposed to there, it is much more problematic because it is not about a gravitational bound state but about a microscopic fluid. In astrophysics, the negative specific heat is a property of the bound state as a whole, a consequence of the virial theorem on the scales on which the system is held together by its own gravity, while the gas of which it is made has a positive specific heat on small scales. In \eqref{eq:sound-speed}, on the contrary, $\real s$ and $\real c_V$ are the entropy and specific heat of the thermal gas on the scales \eqref{eq:small-scale-window}, on which gravity is negligible. An instability of the gas on scales of order the thermal wavelength, with a growth rate that increases without bound at short wavelengths, is what an unregulated tachyon of the parent theory or a Hagedorn tachyon produces, and indeed Appendix~\ref{app:hagedorn} finds $\real c_V<0$ with $\real s>0$ in a finite interval above the Hagedorn temperature. Such an instability would give an imaginary contribution from modes with $k\gg\ell_{\rm grav}^{-1}$, whereas the resummed radion and moduli determinants acquire imaginary parts only from modes with $k\lesssim\ell_{\rm grav}^{-1}$. The formal expressions for the entropy and specific heat can therefore fail below the Hagedorn temperature only by passing through a gravo-thermal instability of the microscopic gas, which we have no reason to expect in the absence of tachyons of types 1 and 2.

Two further remarks put the assumption in context. First, the assumption makes no use of the specific form of the long-wavelength instability, only of its scale, and it therefore covers the type-3 tachyons on the same footing as the radion, as well as the other large-scale instabilities of hot flat space, such as the nucleation of black holes~\cite{Gross:1982cv}, whose rate is non-perturbatively small in $M_{d+1}^{d-1}\beta^{d-1}$ and which is likewise a large-scale effect. Second, the range \eqref{eq:small-scale-window} closes when $\ell_{\rm grav}$ approaches the thermal wavelength, $G_{d+1}\varepsilon T^{-2}\sim1$, which occurs when the thermal energy density approaches the Planck density. This is the regime in which the potential is of order one in lower-dimensional Planck units and the perturbative expansion has broken down anyway; it is not a limitation of the assumption beyond that of perturbation theory itself.

The main motivation and the secondary justification above motivate the assumption, but they do not prove it. The first states that the only known obstructions to a canonical ensemble on small scales, the exponential density of states and the tachyons of the parent, are excluded by its hypotheses, and the second that a violation below the Hagedorn temperature would require a gravo-thermal instability of the microscopic gas, which is a Jeans instability at all lengths. Nonetheless, small-scale thermodynamics remains an assumption, and the bounds \eqref{eq:real-part-bounds} on the real part of the potential, together with their consequences, hold under it.

\section{Evidence from string theory}
\label{sec:evidence}

The arguments of Sections~\ref{sec:tachyons} and \ref{sec:complex} are general. In this section, we test them in perturbative string theory, where every ingredient can be computed explicitly. We first derive the one-loop Scherk--Schwarz potential of a closed string from the torus amplitude and show that, below the Hagedorn temperature, it is the canonical free energy of a gas of strings with manifestly positive entropy and specific heat, which is a direct verification of the inequalities at one loop. We then summarize the results of Appendix~\ref{app:hagedorn}, in which the potential is followed through the Hagedorn transition in the heterotic, type IIA, and type IIB strings, and these results show that the inequalities fail in the tachyonic region in exactly the way predicted. Finally, we review what is known about the masses of Wilson-line axions at trivial holonomy.

\subsection{The one-loop potential from the torus amplitude}
\label{subsec:torus}

Consider a closed oriented string theory compactified to $D$ noncompact spacetime dimensions, with a constant scalar background $\phi$ represented as a deformation of the internal worldsheet CFT. The genus-one vacuum amplitude is the integral over the modular fundamental domain
\begin{equation}
\F=\left\{\tau=\tau_1+\ii\tau_2\in\mathbb H \ \middle|\ |\tau|\geq 1,\ -\tfrac12\leq \tau_1\leq \tfrac12\right\},\qquad q=\ee^{2\pi\ii\tau},
\end{equation}
of the trace over the string Hilbert space. In the operator formalism, and before the noncompact momentum is integrated, it reads
\begin{equation}
\Gamma_1(\phi)=\frac{V_D}{2}\int_{\F}\frac{\dd^2\tau}{\tau_2}\int\frac{\dd^D p}{(2\pi)^D}\,\ee^{-\pi\alpha'\tau_2 p^2}\,\Zred(\tau,\bar\tau;\phi),\qquad \dd^2\tau=\dd\tau_1\dd\tau_2 ,
\label{eq:canonical-trace}
\end{equation}
where $V_D$ is the regulated spacetime volume and $\Zred$ denotes the dimensionless reduced oscillator, ghost, internal-CFT, and GSO-projected contribution, with the noncompact momentum Gaussian and the spacetime volume removed. The trace over the continuous momentum label produces $V_D\int\dd^Dp/(2\pi)^D$; the momentum enters $L_0$ and $\bar L_0$ as $L_0^p=\bar L_0^p=\alpha'p^2/4$ so that $q^{L_0^p}\bar q^{\bar L_0^p}=\ee^{2\pi\ii(\tau-\bar\tau)\alpha'p^2/4}=\ee^{-\pi\alpha'\tau_2p^2}$; and the measure $\dd^2\tau/\tau_2$ together with the factor $\frac12$ is the standard normalization of the torus amplitude. 

Performing the Gaussian momentum integral,
\begin{equation}
\int\frac{\dd^D p}{(2\pi)^D}\,\ee^{-\pi\alpha'\tau_2p^2}=\frac{1}{(4\pi^2\alpha'\tau_2)^{D/2}} ,
\label{eq:gaussian-momentum}
\end{equation}
and defining the potential density by $V^{(1)}=-\Gamma_1/V_D$, we obtain
\begin{equation}
\boxed{V^{(1)}(\phi)=-\frac{1}{2}\frac{1}{(4\pi^2\alpha')^{D/2}}\int_{\F}\frac{\dd^2\tau}{\tau_2^{1+D/2}}\,\Zred(\tau,\bar\tau;\phi)}\,.
\label{eq:final-potential}
\end{equation}
The power $1+D/2$ is the string analogue of the Schwinger proper-time measure in field theory. Indeed, in $D$-dimensional field theory,
\begin{equation}
\begin{aligned}
V_{\rm QFT}^{(1)}(\phi)&=\frac12\sum_s (-1)^{F_s}\int \frac{\dd^D p}{(2\pi)^D}\log\!\left[p^2+m_s^2(\phi)\right]
\\&=-\frac{1}{2(4\pi)^{D/2}}\sum_s (-1)^{F_s}\int_0^\infty\frac{\dd t}{t^{1+D/2}}\,\ee^{-t m_s^2(\phi)} ,
\end{aligned}
\label{eq:schwinger-qft}
\end{equation}
where we used $\log A=-\int_0^\infty(\dd t/t)\ee^{-tA}$ up to an irrelevant constant. 

Resolving the reduced string partition function into mass eigenstates, 
\begin{equation}
    \Zred \sim\sum_s(-1)^{F_s}\ee^{-\pi\alpha'\tau_2m_s^2}\ee^{2\pi\ii\tau_1(\Delta_s-\bar\Delta_s)},
\end{equation}
the $\tau_1$ integral imposes level matching, and \eqref{eq:final-potential} becomes \eqref{eq:schwinger-qft} with $t=\pi\alpha'\tau_2$, up to the replacement of the integration region. This identification fixes the relative normalization of \eqref{eq:canonical-trace}: for a single level-matched state, the two expressions agree exactly, including the factor $\frac12$, when the coefficient of $\ee^{-\pi\alpha'\tau_2m_s^2}$ in $\Zred$ is $(-1)^{F_s}$ times the number of physical degrees of freedom. The essential differences from field theory are that the sum over $s$ includes the entire infinite tower of string states; that the integration region is the modular fundamental domain so that the ultraviolet region $\tau_2\to0$ is absent; and that the GSO projection and spacetime statistics are implemented by a sum over spin structures,
\begin{equation}
\Zred(\tau,\bar\tau;\phi)=\sum_{a,b,\bar a,\bar b}C\!\begin{bmatrix}a\\ b\end{bmatrix}\bar C\!\begin{bmatrix}\bar a\\ \bar b\end{bmatrix}\,Z_{\rm osc,int,gh}\!\begin{bmatrix}a\\ b\end{bmatrix}\!\begin{bmatrix}\bar a\\ \bar b\end{bmatrix}(\tau,\bar\tau;\phi),
\label{eq:spin-sum}
\end{equation}
where $a,b\in\{0,1\}$ label the periodicity of the worldsheet fermions around the two cycles of the torus; the phases $C,\bar C$ implement the chosen GSO projection; and for the heterotic string, only one set of labels is present. In the Hamiltonian channel, $a$ distinguishes the NS ($a=0$) from the R ($a=1$) sector and hence measures the spacetime fermion number, $F_s\equiv a+\bar a\pmod 2$, while $b$ distinguishes the trace with and without the insertion of $(-1)^F$. For a supersymmetric background, the spin-structure sum vanishes by Jacobi's abstruse identity, $\vartheta_3^4-\vartheta_4^4-\vartheta_2^4=0$, and $V^{(1)}=0$.

\subsection{The Scherk--Schwarz lattice and its modular completion}
\label{subsec:ss-lattice}

We now compactify one direction on a circle of circumference $\beta$ with Scherk--Schwarz boundary conditions, or equivalently interpret it as the Euclidean time of the thermal ensemble. Let the parent theory have $d+1$ noncompact spacetime dimensions, so after compactification, $D=d$ directions remain noncompact, and $\Vol$ is their volume. The Scherk--Schwarz boundary condition, $\Phi(X^0_E+\beta)=(-1)^{F_s}\Phi(X^0_E)$, says that the momentum along the circle is integer for spacetime bosons and half-integer for spacetime fermions,
\begin{equation}
p_0=\frac{2\pi}{\beta}\Bigl(r+\frac{F_s}2\Bigr),\qquad r\in\mathbb Z ,
\label{eq:shifted-momentum}
\end{equation}
while the winding number $w\in\mathbb Z$ is unrestricted. For fixed spin structure, the compact direction contributes to the trace, in place of $\int\dd p_0/(2\pi)\,\ee^{-\pi\alpha'\tau_2p_0^2}$, the Hamiltonian lattice sum
\begin{equation}
\sum_{r,w\in\mathbb Z}q^{\frac{\alpha'}{4}p_L^2}\bar q^{\frac{\alpha'}{4}p_R^2},\qquad p_{L,R}=\frac{2\pi}{\beta}\Bigl(r+\frac{F_s}2\Bigr)\pm\frac{w\beta}{2\pi\alpha'} ,
\label{eq:hamiltonian-lattice}
\end{equation}
which, using $\frac{\alpha'}{4}(p_L^2-p_R^2)=w(r+\frac{F_s}2)$, reads
\begin{equation}
\sum_{r,w\in\mathbb Z}\exp\!\left[-\pi\tau_2\left(\frac{4\pi^2\alpha'}{\beta^2}\Bigl(r+\frac{F_s}2\Bigr)^2+\frac{w^2\beta^2}{4\pi^2\alpha'}\right)+2\pi \ii\tau_1w\Bigl(r+\frac{F_s}2\Bigr)\right].
\label{eq:hamiltonian-lattice-explicit}
\end{equation}
Poisson resummation over $r$, using $\sum_{r}\ee^{-\pi A(r+\delta)^2+2\pi \ii B(r+\delta)}=A^{-1/2}\sum_{m}\ee^{-\pi(m-B)^2/A}\ee^{2\pi \ii m\delta}$ with $A=4\pi^2\alpha'\tau_2/\beta^2$, $\delta=F_s/2$, and $B=w\tau_1$, turns \eqref{eq:hamiltonian-lattice-explicit} into the Lagrangian, or worldsheet-instanton, form
\begin{equation}
\frac{\beta}{\sqrt{4\pi^2\alpha'\tau_2}}\sum_{m,w\in\mathbb Z}(-1)^{mF_s}\exp\!\left[-\frac{\beta^2}{4\pi\alpha'\tau_2}|m-w\tau|^2\right],
\label{eq:lagrangian-lattice-w}
\end{equation}
where we combined $-\frac{\pi\beta^2}{4\pi^2\alpha'\tau_2}(m-w\tau_1)^2$ with the winding term into $-\frac{\beta^2}{4\pi\alpha'\tau_2}|m-w\tau|^2$. 

The factor $\ee^{2\pi\ii m\delta}=(-1)^{mF_s}$ is the origin of the Scherk--Schwarz sign: the half-integer shift of the fermionic momentum becomes, after Poisson resummation, the sign acquired by a spacetime fermion that winds $m$ times around the Euclidean circle. Relabelling $w=-n$, the compact direction is described by the lattice
\begin{equation}
\Lambda\!\begin{bmatrix}a\\ b\end{bmatrix}(\beta;\tau)\equiv\frac{\beta}{\sqrt{4\pi^2\alpha'\tau_2}}\sum_{m,n\in\mathbb Z}\epsilon\!\begin{bmatrix}a\\ b\end{bmatrix}(m,n)\exp\!\left[-\frac{\beta^2}{4\pi\alpha'\tau_2}|m+n\tau|^2\right],
\label{eq:ss-lattice-final}
\end{equation}
in which $m$ and $n$ are the wrapping numbers of the two worldsheet cycles around the Euclidean circle, and $\epsilon$ is a sign that reduces to $(-1)^{mF_s}$ at $n=0$. The torus path integral must be modular invariant, so this sign must be completed to a modular-covariant one for every worldsheet instanton sector $(m,n)$. 

Under $T:\tau\to\tau+1$, which acts on the spin structures as $(a,b)\mapsto(a,a+b+1)$ for each chirality and on the wrapping numbers as $(m,n)\mapsto(m+n,n)$, and under $S:\tau\to-1/\tau$, which acts as $(a,b)\mapsto(b,a)$ and $(m,n)\mapsto(n,-m)$, one finds the following. For the type II strings, with $F_s=a+\bar a$, the sign
\begin{equation}
\epsilon_{\rm II}=(-1)^{(a+\bar a)m+(b+\bar b)n}
\label{eq:cocycle-II}
\end{equation}
is invariant: under $T$, the exponent becomes $(a+\bar a)(m+n)+(a+\bar a+b+\bar b+2)n\equiv(a+\bar a)m+(b+\bar b)n$, and under $S$, it becomes $(b+\bar b)n-(a+\bar a)m$, which is the same modulo $2$ \cite{Atick:1988si}. For the heterotic string, only one set of labels is present, $F_s=a$, and the same computation shows that $(-1)^{am+bn}$ is not $T$-invariant, its image being $(-1)^{am+bn+n}$; the unique bilinear completion is
\begin{equation}
\epsilon_{\rm het}=(-1)^{am+bn+mn} ,
\label{eq:cocycle-het}
\end{equation}
whose $T$ image differs by $(-1)^{n(n+1)}=1$, and which is $S$-invariant since $bn+am+nm$ is symmetric. Thus the Scherk--Schwarz prescription multiplies each spin-structure sector of the reduced partition function by the lattice \eqref{eq:ss-lattice-final}, and the $d$ remaining noncompact directions give $(4\pi^2\alpha'\tau_2)^{-d/2}$. The total power of $\tau_2$ is again $\tau_2^{-1-(d+1)/2}$. 

We therefore find that the one-loop free-energy density, i.e., the vacuum energy per unit full Euclidean volume $\beta\Vol$, is
\begin{align}
f^{(1)}(\beta,\phi)=&-\frac{1}{2}\frac{1}{(4\pi^2\alpha')^{(d+1)/2}}\int_{\F}\frac{\dd^2\tau}{\tau_2^{1+(d+1)/2}}\sum_{m,n\in\mathbb Z}\sum_{a,b,\bar a,\bar b}C\!\begin{bmatrix}a\\ b\end{bmatrix}\bar C\!\begin{bmatrix}\bar a\\ \bar b\end{bmatrix}\,\epsilon\!\begin{bmatrix}a\\ b\end{bmatrix}(m,n)
\nonumber\\ &\qquad\times\exp\!\left[-\frac{\beta^2}{4\pi\alpha'\tau_2}|m+n\tau|^2\right]Z_{\rm osc,int,gh}\!\begin{bmatrix}a\\ b\end{bmatrix}\!\begin{bmatrix}\bar a\\ \bar b\end{bmatrix}(\tau,\bar\tau;\phi).
\label{eq:SS-free-energy-before-unfolding}
\end{align}
The Scherk--Schwarz potential is $\VSS^{(1)}=\beta f^{(1)}$: this is the string-theoretic form of the correspondence \eqref{eq:review-Vbetaf} at one loop, and it is a tautology once the Euclidean amplitude is written down. The $(m,n)=(0,0)$ sector, for which the sign is $1$ and the exponential is $1$, is the zero-temperature one-loop free energy of the parent theory; it contains no dependence on $\beta$ in the full-volume density convention, and it vanishes for a supersymmetric parent by the GSO spin-structure sum. The nonzero Scherk--Schwarz potential is generated by the sectors with nontrivial wrapping of the Euclidean circle, for which the sign prevents the Bose--Fermi cancellation.

Poisson resumming \eqref{eq:ss-lattice-final} back to the Hamiltonian form for each spin structure shows what the sign does in the spectrum. The sectors with even $n$, i.e., even winding, produce the unshifted and half-shifted momentum lattices with the standard GSO signs: bosons with integer and fermions with half-integer momentum, which is \eqref{eq:shifted-momentum}. The sectors with odd winding produce them with the NS GSO projection reversed, $\vartheta_3^4+\vartheta_4^4$ in place of $\vartheta_3^4-\vartheta_4^4$, so the NS ground state survives. This is the origin of the winding tachyon of Section~\ref{subsec:type2}: the explicit spectra are worked out in Appendix~\ref{app:hagedorn}, with the results \eqref{eq:winding-masses}.

\subsection{Unfolding and the canonical free energy of the string gas}
\label{subsec:unfolding}

Let the thermal part of the free energy be denoted by $\Delta f^{(1)}\equiv f^{(1)}-f^{(1)}_{(0,0)}$. The remaining lattice sum decomposes into orbits of the modular group. Every nonzero pair $(m,n)$ with $\gcd(m,n)=N$ is the image of $(N,0)$ under an element of $SL(2,\mathbb Z)$, and the pairs $\pm(N,0)$ are fixed by the subgroup $\Gamma_\infty=\{T^k\}$ generated by $T$. Since the full integrand of \eqref{eq:SS-free-energy-before-unfolding}, including the measure $\dd^2\tau/\tau_2^2$ and the sign $\epsilon$, is modular invariant, the contribution of an orbit can be written as a sum over $\gamma\in\Gamma_\infty\backslash PSL(2,\mathbb Z)$ of the representative term evaluated at $\gamma\tau$, and the sum over images can be traded for a sum over the images $\gamma\F$ of the fundamental domain, which tile the strip $\{-\frac12\le\tau_1\le\frac12,\ \tau_2>0\}$ exactly once. 

On the representative orbit $n=0$, both signs \eqref{eq:cocycle-II} and \eqref{eq:cocycle-het} reduce to $(-1)^{mF_s}$, and one obtains
\begin{empheq}[box=\fbox]{align}
\Delta f^{(1)}(\beta,\phi)=&-\frac{1}{2}\frac{1}{(4\pi^2\alpha')^{(d+1)/2}}\sum_{m\neq0}\int_{-1/2}^{1/2}\dd\tau_1\int_0^\infty\frac{\dd\tau_2}{\tau_2^{1+(d+1)/2}}\,\ee^{-\frac{\beta^2 m^2}{4\pi\alpha'\tau_2}}
\nonumber\\
&\times\sum_{a,b,\bar a,\bar b}C\!\begin{bmatrix}a\\ b\end{bmatrix}\bar C\!\begin{bmatrix}\bar a\\ \bar b\end{bmatrix}(-1)^{mF_s}Z_{\rm osc,int,gh}\!\begin{bmatrix}a\\ b\end{bmatrix}\!\begin{bmatrix}\bar a\\ \bar b\end{bmatrix}(\tau,\bar\tau;\phi).
\label{eq:unfolded-SS-potential}
\end{empheq}
The unfolding requires the unfolded integral to converge absolutely. The exponential $\ee^{-\beta^2m^2/(4\pi\alpha'\tau_2)}$ regulates the ultraviolet region $\tau_2\to0$ of the strip. In the infrared region $\tau_2\to\infty$, only level-matched states survive the $\tau_1$ integral, the lightest of which are massless, so the integral converges for each state; convergence of the sum over states is the Hagedorn condition, $\beta>\beta_{\rm H}$. Below the Hagedorn temperature, the unfolded strip representation and the fundamental-domain representation agree; above it, the strip representation diverges while the fundamental-domain integral is divergent at the cusp and must be continued as in Appendix~\ref{app:hagedorn}.

Positivity is not a pointwise property of the modular integrand; it appears when the unfolded expression is read in the Hamiltonian channel. The GSO-summed reduced partition function with the insertion $(-1)^{mF_s}$ is the supertrace over the GSO-projected Hilbert space with $(-1)^{mF_s}$ inserted, so a state with spacetime fermion number $F_s$ carries the coefficient $(-1)^{F_s}(-1)^{mF_s}=(-1)^{(m+1)F_s}$: bosons carry $1$ and fermions $(-1)^{m+1}$. The strip integral over $\tau_1$ projects onto level-matched physical states, and for a state of mass $M_s(\phi)$, the remaining integral is an ordinary Schwinger proper-time integral. Restoring the spatial momentum integral by reversing \eqref{eq:gaussian-momentum}, and using
\begin{equation}
\frac{1}{2\sqrt{\pi}}\int_0^\infty\frac{\dd t}{t^{3/2}}\exp\!\left[-tE^2-\frac{c^2}{4t}\right]=\frac{1}{c}\,\ee^{-cE},\qquad c>0,
\label{eq:schwinger-boltzmann}
\end{equation}
with $t=\pi\alpha'\tau_2$, $c=|m|\beta$, and $E_s(p,\phi)=\sqrt{p^2+M_s^2(\phi)}$, one finds
\begin{equation}
\Delta f^{(1)}(\beta,\phi)=-\frac{1}{\beta}\sum_{s\in\HH_{\rm phys}}\sum_{m=1}^{\infty}\frac{(-1)^{(m+1)F_s}}{m}\int\frac{\dd^{d}p}{(2\pi)^{d}}\,\ee^{-m\beta E_s(p,\phi)},
\label{eq:thermal-image-sum}
\end{equation}
where the evenness of the summand under $m\to-m$ replaced $\sum_{m\neq0}$ by $2\sum_{m\geq1}$ and cancelled the factor $\frac12$. This is the image sum of the thermal circle: the $m$-th term is the contribution of a worldline winding $m$ times around the Euclidean circle. Finally, using $\log(1-x)=-\sum_{m\ge1}x^m/m$ for bosons and $\log(1+x)=\sum_{m\ge1}(-1)^{m+1}x^m/m$ for fermions,
\begin{empheq}[box=\fbox]{align}
\Delta f^{(1)}(\beta,\phi)=&\frac{1}{\beta}\sum_{\text{bosons }s}\int\frac{\dd^{d}p}{(2\pi)^{d}}\log\!\left(1-\ee^{-\beta E_s(p,\phi)}\right)
\nonumber\\
&-\frac{1}{\beta}\sum_{\text{fermions }s}\int\frac{\dd^{d}p}{(2\pi)^{d}}\log\!\left(1+\ee^{-\beta E_s(p,\phi)}\right).
\label{eq:canonical-string-thermal-free-energy}
\end{empheq}

Below the Hagedorn temperature, the one-loop Scherk--Schwarz potential of a supersymmetric parent, $\VSS^{(1)}=\beta\Delta f^{(1)}$, is the free energy of an ideal gas of strings \cite{Polchinski:1998rq,Atick:1988si}. The exponentially growing degeneracy of string states makes the sum over $s$ converge only for $\beta>\beta_{\rm H}$, which is the Hagedorn condition already encountered in the unfolding \cite{Hagedorn:1965st,Kutasov:1990sv}. For a parent that is not supersymmetric, the zero orbit $f^{(1)}_{(0,0)}$ is nonzero and $\beta$-independent; it is the one-loop contribution to the zero-temperature free-energy density $f_0$ of Part I, and it reduces to the marginal exponential $\ee^{-c_d\rho}$ that saturates the slope bound.

\subsection{Positivity of the entropy and of the specific heat at one loop}
\label{subsec:positivity}

Equation \eqref{eq:canonical-string-thermal-free-energy} proves the positivity input used in Part I, at one loop and below the Hagedorn temperature, directly from the modular-invariant torus amplitude. The entropy density at fixed background moduli is $s^{(1)}=-\partial_T\Delta f^{(1)}=\beta^2\partial_\beta\Delta f^{(1)}$. For a bosonic mode, with $x=\beta E>0$,
\begin{equation}
\beta^2\frac{\partial}{\partial\beta}\left[\frac{1}{\beta}\log(1-\ee^{-\beta E})\right]=-\log(1-\ee^{-x})+\frac{x}{\ee^x-1}\equiv\Sigma_B(x)>0,
\end{equation}
since both terms are positive for $x>0$, and for a fermionic mode,
\begin{equation}
\beta^2\frac{\partial}{\partial\beta}\left[-\frac{1}{\beta}\log(1+\ee^{-\beta E})\right]=\log(1+\ee^{-x})+\frac{x}{\ee^x+1}\equiv\Sigma_F(x)>0.
\end{equation}
Thus
\begin{equation}
\boxed{s^{(1)}(\beta,\phi)=\sum_{\text{bosons }s}\int\frac{\dd^{d}p}{(2\pi)^{d}}\,\Sigma_B\!\left(\beta E_s\right)+\sum_{\text{fermions }s}\int\frac{\dd^{d}p}{(2\pi)^{d}}\,\Sigma_F\!\left(\beta E_s\right)>0 }\, .
\label{eq:string-entropy-positive}
\end{equation}
Likewise, the thermal energy density is $u^{(1)}=\Delta f^{(1)}+Ts^{(1)}=\sum_{\rm bosons}\int E_s/(\ee^{\beta E_s}-1)+\sum_{\rm fermions}\int E_s/(\ee^{\beta E_s}+1)$, and with $c_V=\partial_Tu=-\beta^2\partial_\beta u$,
\begin{equation}
\boxed{c_{V}^{(1)}=\sum_{\text{bosons }s}\int\frac{\dd^d p}{(2\pi)^d}\frac{x^2 \ee^x}{(\ee^x-1)^2}+\sum_{\text{fermions }s}\int\frac{\dd^d p}{(2\pi)^d}\frac{x^2 \ee^x}{(\ee^x+1)^2}>0,\qquad x=\beta E_s }\,.
\label{eq:string-cv-positive}
\end{equation}

Both inequalities hold below the Hagedorn temperature, where the potential is real, the spectral expansion converges, and the interchange of sums and integrals is well defined. The Weyl and Planck rescalings that convert $s$ and $c_V$ into the checked variables of Section~\ref{sec:review} multiply them by positive powers of $\that$ and do not change the signs. Substituting into \eqref{eq:first-derivative-identity} and \eqref{eq:second-deriv-identity-boxed} gives the slope and curvature bounds for the one-loop string potential, and at a radion critical point $\rho_c$, $\partial_\rho\cVSS(\rho_c)=0$, one has $\cVSS(\rho_c)=\frac{d-2}{2}\cs(\rho_c)>0$ and $\partial_{\rho}^2\cVSS(\rho_c)=-\frac{d-2}{d-1}\ccV(\rho_c)-\frac{d}{d-1}\cs(\rho_c)<0$. In the same representation, the charge susceptibility at trivial holonomy is the sum \eqref{eq:chi-string}, obtained by inserting $\ee^{\ii a\cdot Q}$ into the trace and differentiating twice at $a=0$, which is manifestly positive.

As a quantitative check, consider the large-radius limit. For $\beta\gg\sqrt{\alpha'}$, only the massless states contribute, with Boltzmann-suppressed corrections from the massive tower. In the ten-dimensional heterotic string, there are $n_B=n_F=4032$ massless bosonic and fermionic physical degrees of freedom ($8\times8$ from the metric, $B$-field and dilaton, and $8\times496$ from the gauge bosons, with their superpartners), and in the type II strings, $n_B=n_F=128$; the standard Bose and Fermi integrals in $d+1=10$ dimensions give
\begin{equation}
\Delta f^{(1)}=-\frac{\Gamma(5)\zeta(10)}{\pi^5}\Bigl[n_B+\bigl(1-2^{-9}\bigr)n_F\Bigr]T^{10}
=\begin{cases}-\dfrac{31\pi^5}{15}\,T^{10}&\text{(heterotic)},\\[8pt]-\dfrac{62\pi^5}{945}\,T^{10}&\text{(type II)},\end{cases}
\label{eq:large-b-check}
\end{equation}
where we used $\zeta(10)=\pi^{10}/93555$. The numerical evaluation of the full modular integrals described in Appendix~\ref{app:hagedorn} reproduces these coefficients with relative accuracy $1.6\times10^{-6}$ and $1.7\times10^{-7}$, respectively, at $x=\log(\beta/\sqrt{\alpha'})=2.75$, the residual being the first massive correction.

\subsection{Through the Hagedorn transition}
\label{subsec:evidence-hagedorn}

In Appendix~\ref{app:hagedorn}, we evaluate the one-loop potentials of the ten-dimensional heterotic, type IIA, and type IIB strings on a Scherk--Schwarz circle, with $d=9$, at all radii. Inside the tachyonic region, the modular integral is defined by the string $\ii\epsilon$ prescription \cite{Witten:2013pra,Baccianti:2025gll,Manschot:2024wtn}. We compute the real and imaginary parts of the potential and of its first two derivatives with respect to $x=\log(\beta/\ls)$, where $\ls=\sqrt{\alpha'}$. The corresponding real and imaginary parts of the entropy and specific heat then follow through $s=v_x-v$ and $c_V=v_x-v_{xx}$ in string units. Here, we summarize the results and compare them with Sections~\ref{sec:tachyons} and \ref{sec:complex}.

\topic{Heterotic string}
The Scherk--Schwarz circle of the supersymmetric heterotic string has a winding scalar of mass $m_{\rm T}^2$ given in \eqref{eq:winding-masses}, which is tachyonic between the two Hagedorn radii $R_{\rm H}^\pm=(1\pm1/\sqrt2)\sqrt{\alpha'}$, or equivalently for $x_{\rm H}^-=0.6099<x<x_{\rm H}^+=2.3727$. The potential is invariant under the thermal duality $\beta\to2\pi^2\alpha'/\beta$, which is the reflection $x\to2x_{\rm sd}-x$ about $x_{\rm sd}=\log(\sqrt2\pi)=1.4913$. Its imaginary part is exactly
\begin{equation}
\ls^9\imag V_{9,s}=-\frac{[u(x)]_+^{9/2}}{15120\pi^4},\qquad u(x)=-\alpha'm_{\rm T}^2=3-\cosh[2(x-x_{\rm sd})] ,
\label{eq:imag-het-summary}
\end{equation}
which vanishes outside the window and switches on as $(-m_{\rm T}^2)^{9/2}$ at the two thresholds; the imaginary parts of the entropy and specific heat follow by differentiation and switch on as $(-m_{\rm T}^2)^{7/2}$ and $(-m_{\rm T}^2)^{5/2}$. The real parts are analytic between, but not at, the thresholds. 

\begin{figure}[tbp]
\centering
\includeorplaceholder{0.8}{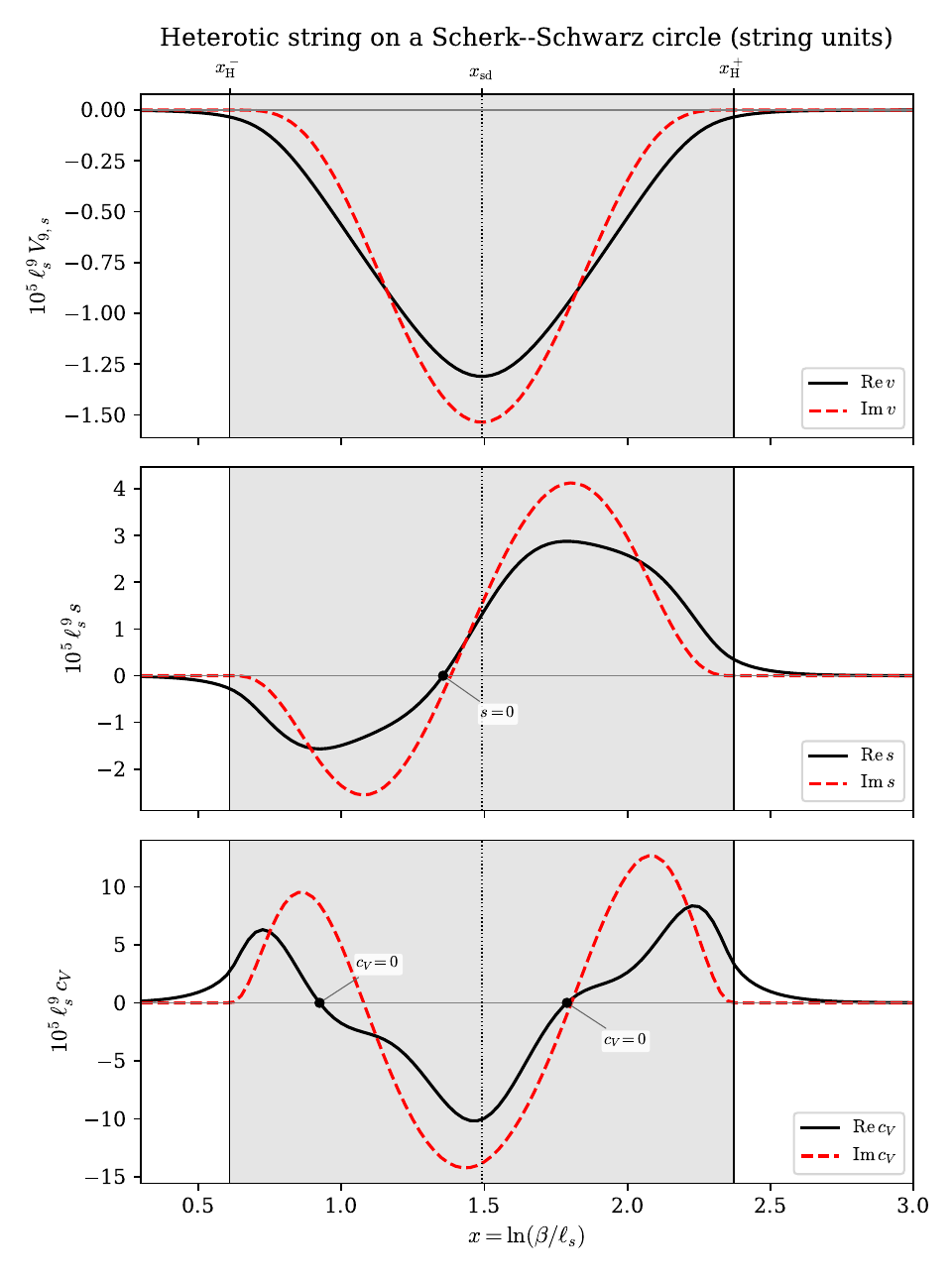}
\caption{Real and imaginary parts of the heterotic Scherk--Schwarz potential $v=\ls^9V_{9,s}$ (top), of the entropy $s=v_x-v$ (middle) and of the specific heat $c_V=v_x-v_{xx}$ (bottom) in string units, as functions of $x=\log(\beta/\ls)$; $x\to+\infty$ is decompactification. The shaded region is the tachyonic window between the Hagedorn radii $x_{\rm H}^\pm$; the dotted line is the self-dual point $x_{\rm sd}$, and the dots mark the zeros of $\real s$ and $\real c_V$ listed in Table~\ref{tab:landmarks}. The real parts are computed from the principal-value modular integral of Appendix~\ref{app:hagedorn}; the imaginary parts are the closed forms \eqref{eq:imag-het-summary}, \eqref{eq:ims-het}, and \eqref{eq:imcv-het}.}
\label{fig:heterotic-string-units}
\end{figure}

Figure~\ref{fig:heterotic-string-units} shows the potential, entropy, and specific heat in string units, with the landmarks marked; the conversion to nine-dimensional Planck units, which multiplies all three by a positive function of $x$ and does not move their zeros, is given in Appendix~\ref{app:numerics}. As $x$ decreases from $+\infty$, i.e., as the circle shrinks:
\begin{enumerate}[leftmargin=2em]
\item For $x>x_{\rm H}^+$, the potential is real and negative, approaching the Casimir form \eqref{eq:large-b-check} at large $x$, and both the entropy and the specific heat are positive, as they must be by \eqref{eq:string-entropy-positive} and \eqref{eq:string-cv-positive}. The bounds hold throughout this region, and the potential has no critical point.
\item At $x=x_{\rm H}^+$, the winding scalar becomes tachyonic. The potential acquires an imaginary part that grows continuously from zero, while the real parts of the potential, entropy, and specific heat are continuous and initially keep their signs.
\item The specific heat is the first to change sign, at $x=1.7885$, and reaches its minimum near the self-dual point. Only afterwards does the entropy change sign, at $x=1.3557$, just below the self-dual point. This is precisely the order predicted in Sections~\ref{subsec:type2} and \ref{subsec:motivation} from $c_V=T\partial_Ts$. In the interval $1.3557<x<1.7885$, one has $\real c_V<0$ with $\real s>0$, corresponding to a negative sound speed squared. This is the gravo-thermal instability produced by type-1 and type-2 tachyons, and in the absence of type-2 tachyons, it is excluded by small-scale thermodynamics below the Hagedorn temperature.
\item The specific heat turns positive again at $x=0.9239$, while the entropy remains negative, and the potential becomes real again at $x=x_{\rm H}^-$.
\item For $x<x_{\rm H}^-$, the potential is real again; the specific heat is positive, and the entropy with respect to $\beta$ is negative. This is the thermal-dual region: by duality $v(x)=v(2x_{\rm sd}-x)$, and with $\tilde x=2x_{\rm sd}-x>x_{\rm H}^+$ in the region below the Hagedorn temperature, the chain rule gives
\begin{equation}
s(x)=-\tilde s(\tilde x)-2v ,\qquad c_V(x)=\tilde c_V(\tilde x)-2\tilde s(\tilde x)-2v ,
\label{eq:dual-entropy-cv}
\end{equation}
where $\tilde s>0$ and $\tilde c_V>0$ are the entropy and specific heat of the dual description. Since $v<0$ and $\tilde s>2|v|$, these explain the signs in the dual region, which is a second copy of the large-radius region with momentum and winding exchanged and not the analytic continuation of the canonical trace through the window.
\end{enumerate}
The only critical point of the real part of the potential in string units is the minimum at the self-dual point, inside the tachyonic window where $\real s=-v>0$ but $\real c_V<0$; in Planck units at fixed ten-dimensional coupling, the minimum shifts slightly to $x=1.3127$, where $\real s<0$. Either way, the critical point violates the conclusion $\cVSS(\rho_c)=\frac{d-2}2\cs(\rho_c)>0$, which is not a contradiction but the expected failure of the theorem inside the tachyonic window.

\begin{figure}[tbp]
\centering
\includeorplaceholder{0.8}{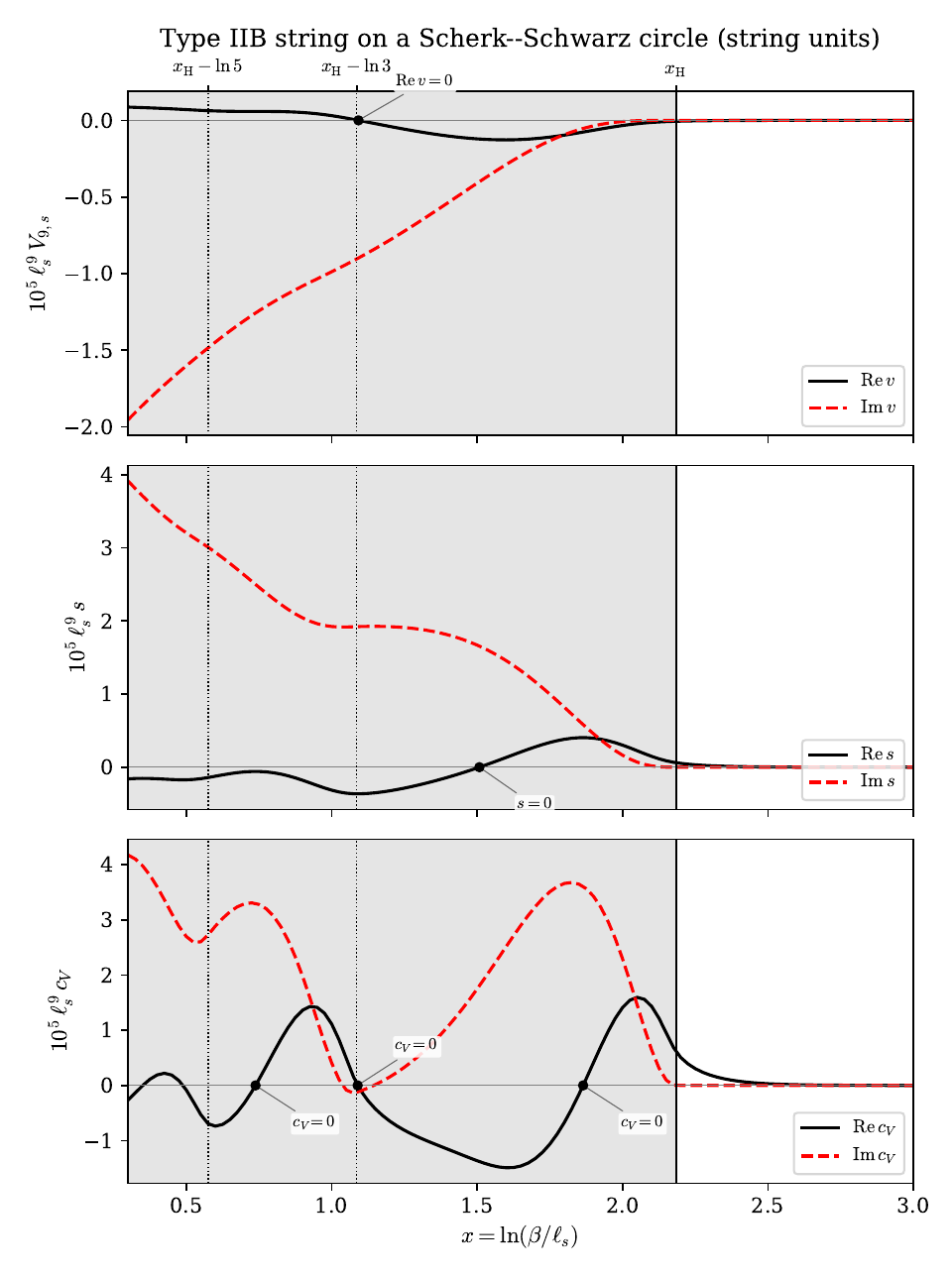}
\caption{The same quantities as in Figure~\ref{fig:heterotic-string-units} for the type IIB string, which are identical for the type IIA string. The shaded region $x<x_{\rm H}=2.1845$ is tachyonic; the dotted lines mark the thresholds $x_{\rm H}-\log3$ and $x_{\rm H}-\log5$ of the $w=3$ and $w=5$ winding tachyons, and the dots mark the zeros of $\real v$, $\real s$ and $\real c_V$, where the zero of $\real s$ and first two zeros of $\real c_V$ are listed in Table~\ref{tab:landmarks}. The imaginary parts are the closed forms \eqref{eq:imag-IIB}, \eqref{eq:ims-IIB}, and \eqref{eq:imcv-IIB}.}
\label{fig:typeIIB-string-units}
\end{figure}

\topic{Type IIB string}
The type IIB string on a Scherk--Schwarz circle has winding tachyons $(n,w)=(0,\pm w)$ with $w$ odd and $m_w^2=w^2R^2/\alpha'^2-2/\alpha'$, so the $w=1$ mode becomes tachyonic at $R_{\rm H}=\sqrt{2\alpha'}$, or equivalently $x_{\rm H}=\log(2\sqrt2\pi)=2.1845$, the $w=3$ mode at $x=x_{\rm H}-\log3$, and so on; there is no second Hagedorn radius, the small-radius limit being T-dual to the tachyonic type 0A string~\cite{David:2001vm}. The imaginary part of the potential is the sum over the tachyonic windings of $-[2-w^2r^2]_+^{9/2}/(15120\pi^4)$ with $r=R/\ls$. Figure~\ref{fig:typeIIB-string-units} shows the results. The sequence is the same as in the heterotic string: for $x>x_{\rm H}$, the potential is real and negative with positive entropy and specific heat; for $x<x_{\rm H}$, the specific heat changes sign first, at $x=1.8643$ ($r=1.027$), then the entropy at $x=1.5077$ ($r=0.719$); the specific heat returns to positive values at $x=1.0891$, near the threshold of the $w=3$ tachyon, and changes sign again each time a new winding tachyon enters; the real part of the potential becomes positive for $x<1.0920$. In the interval $1.5077<x<1.8643$, $\real c_V<0$ with $\real s>0$, as in the heterotic case.

\topic{Type IIA string}
The type IIA string on a Scherk--Schwarz circle has the same one-loop potential as the type IIB string. The two theories differ only in the chirality of the right-moving Ramond sector, $\bar C_8$ in place of $\bar S_8$, and since $S_8=C_8$ as $q$-series, their reduced partition functions are identical, as shown in Appendix~\ref{app:typeII}. The two spectra are different since the massless fermions of type IIA have both chiralities and its Ramond--Ramond potentials are odd rather than even forms. However, the degeneracies of bosonic and fermionic states are the same at every mass level and in every momentum and winding sector, and the one-loop potential depends only on these degeneracies. The winding tachyons, the closed-form imaginary parts, the curves of Figure~\ref{fig:typeIIB-string-units}, and the landmark values of Table~\ref{tab:landmarks} therefore hold verbatim for the type IIA string, and so does the sequence of sign changes: the specific heat changes sign first, at $x=1.8643$, and the entropy afterwards, at $x=1.5077$, with $\real c_V<0$ and $\real s>0$ in between. The only difference is in the small-radius limit, which is T-dual to the type 0B string rather than to the type 0A string~\cite{David:2001vm}, since T-duality exchanges the type IIA and type IIB theories.

\begin{table}[tbp]
\centering
\small
\setlength{\tabcolsep}{4pt}
\begin{tabular}{llrrrrrrr}
\toprule
 & point & $x$ & $\real v$ & $\imag v$ & $\real s$ & $\real c_V$ & $\imag s$ & $\imag c_V$\\
\midrule
het & $x_{\rm H}^-$ & 0.6099 & $-0.0339$ & $0$ & $-0.278$ & $2.693$ & $0$ & $0$\\
het & first zero of $\real c_V$ & 0.9239 & $-0.411$ & $-0.209$ & $-1.567$ & $0$ & $-1.835$ & $8.466$\\
het & zero of $\real s$ & 1.3557 & $-1.223$ & $-1.413$ & $0$ & $-8.379$ & $-0.365$ & $-13.469$\\
het & $x_{\rm sd}$ & 1.4913 & $-1.311$ & $-1.536$ & $1.311$ & $-10.053$ & $1.536$ & $-13.827$\\
het & second zero of $\real c_V$ & 1.7885 & $-0.958$ & $-1.000$ & $2.878$ & $0$ & $4.120$ & $-1.016$\\
het & $x_{\rm H}^+$ & 2.3727 & $-0.0339$ & $0$ & $0.345$ & $3.316$ & $0$ & $0$\\
\midrule
IIB & $w=3$ threshold & 1.0858 & $0.002$ & $-0.904$ & $-0.364$ & $0.032$ & $1.922$ & $-0.127$\\
IIB & zero of $\real c_V$ & 1.0891 & $0.001$ & $-0.901$ & $-0.364$ & $0$ & $1.922$ & $-0.121$\\
IIB & zero of $\real s$ & 1.5077 & $-0.122$ & $-0.400$ & $0$ & $-1.380$ & $1.655$ & $1.805$\\
IIB & minimum of $\real c_V$ & 1.6072 & $-0.127$ & $-0.280$ & $0.144$ & $-1.493$ & $1.438$ & $2.573$\\
IIB & zero of $\real c_V$ & 1.8643 & $-0.076$ & $-0.053$ & $0.404$ & $0$ & $0.583$ & $3.605$\\
IIB & $x_{\rm H}$ & 2.1845 & $-0.0059$ & $0$ & $0.061$ & $0.605$ & $0$ & $0$\\
\bottomrule
\end{tabular}
\caption{Landmark values of the Scherk--Schwarz potentials of the heterotic and type IIB strings in string units, $v=\ls^9V_{9,s}$, with $s=v_x-v$ and $c_V=v_x-v_{xx}$; all entries are in units of $10^{-5}$. Inside the tachyonic regions, the real parts are derivatives of the principal value and not response functions of a stable ensemble. The locations of the zeros are converged to better than $10^{-9}$ in $x$; the type IIB values at the $w=3$ threshold and at the zero of $c_V$ differ only in the fourth digit of $x$, and the near coincidence of the two is accidental. The type IIA values are identical to the type IIB ones.}
\label{tab:landmarks}
\end{table}

\topic{Comparison with the general arguments}
The two computations, the second of which covers both type II strings, confirm every statement of Sections~\ref{sec:tachyons} and \ref{sec:complex} about type-1 tachyons. The bounds hold in the region connected to decompactification where the potential is real, which is exactly the region without winding tachyons; they fail inside the tachyonic region, where the potential is complex; the specific heat fails before the entropy, and in the interval between the two failures, the real part of the sound speed squared is negative, which is the gravo-thermal instability. The failure is quantitatively significant. Above the Hagedorn temperature, the negative values of $\real s$ and $\real c_V$ are of the same order as their positive values below it, and at the self-dual point of the heterotic string, the imaginary part of the potential exceeds its real part in magnitude. 

The computations also illustrate the difference between a type-1 tachyon and the type-3 and type-4 tachyons of Section~\ref{sec:complex}: the imaginary part generated by the winding tachyon is of the same order as the one-loop potential itself, $\imag v\sim\real v$, because the instability is at the string scale, whereas the imaginary parts generated by the radion and the dilaton are suppressed by powers of the Hubble rate in Planck units. Both of the latter are present in all three examples, whose parents are supersymmetric: at large radius, the radion is tachyonic, and the dilaton is tachyonic at one loop, as explained in Section~\ref{subsec:type5}. They do not affect the one-loop tests since the potential is real below the Hagedorn temperature, and at higher loops, they are covered by the small-scale thermodynamics assumption of Section~\ref{subsec:assumption}. Finally, the heterotic potential provides an explicit instance of the statement of Part I that a negative-energy critical point of a real potential is impossible: the only critical point is a negative-energy minimum inside the window, where the potential is complex.

\subsection{Axion masses at trivial holonomy}
\label{subsec:evidence-axions}

The third inequality states that the Wilson-line axions of the Scherk--Schwarz circle are not tachyonic at trivial holonomy, with mass matrix $M_a^2=g^2\chi$. At one loop and below the Hagedorn temperature, this is verified by the string formula \eqref{eq:chi-string}, but it is useful to have explicit examples.

\topic{Massless charged fields}
At large radius, the susceptibility is dominated by the massless charged fields of the parent. For each real degree of freedom of a massless complex boson of charge $q$, the image sum \eqref{eq:thermal-image-sum} with the holonomy inserted, $\ee^{-m\beta E}\to\ee^{-m\beta E}\ee^{\pm\ii mqa}$ for the two real components, gives
\begin{equation}
\delta f(a)=-\frac{\Gamma(\frac{d+1}2)}{\pi^{(d+1)/2}}\,T^{d+1}\sum_{m=1}^\infty\frac{\cos(mqa)}{m^{d+1}} ,
\label{eq:twisted-casimir}
\end{equation}
where we used $\int\frac{\dd^dp}{(2\pi)^d}\ee^{-m\beta p}=\Gamma(d)\Omega_{d-1}/[(2\pi)^d(m\beta)^d]$ and the duplication formula, which gives $\Gamma(d)\Omega_{d-1}/(2\pi)^d=\Gamma(\frac{d+1}2)/\pi^{(d+1)/2}$; for a massless fermion, the sum carries the alternating sign $(-1)^{m+1}$. Differentiating twice at $a=0$ and using \eqref{eq:axion-identity},
\begin{align}
\chi=\beta\,\partial_a^2\VSS\big|_{a=0}&=\beta^2\partial_a^2\delta f\big|_{a=0}\nonumber\\&=q^2\,\frac{\Gamma(\frac{d+1}2)}{\pi^{(d+1)/2}}\,T^{d-1}\times\begin{cases}\zeta(d-1)&\text{(boson)},\\ (1-2^{2-d})\,\zeta(d-1)&\text{(fermion)},\end{cases}
\label{eq:chi-massless}
\end{align}
per real degree of freedom, which is positive and scales as $T^{d-1}$, the familiar Debye behavior~\cite{LaineVuorinen}. For $d=3$ and a complex scalar or a Dirac fermion of unit charge, this gives $\chi=T^2/3$, i.e., the standard Debye mass $m_D^2=e^2T^2/3$ of scalar or spinor electrodynamics. The potential \eqref{eq:twisted-casimir} is also an explicit instance of the global statement of Part I: since $\cos(mqa)\leq1$, $\delta f(a)\geq\delta f(0)$ for every $a$, and the Wilson line can only raise the Casimir energy of a boson; for a fermion, the sign $(-1)^{m+1}$ makes \begin{align}
    \delta f(a)-\delta f(0)&=\frac{\Gamma(\frac{d+1}2)}{\pi^{(d+1)/2}}T^{d+1}\left[\sum_{\text{odd} \,m} \frac{1-\cos(mqa)}{m^{d+1}}-\sum_{\text{even}\,m} \frac{1-\cos(mqa)}{m^{d+1}}\right]\nonumber\\
    &=\frac{\Gamma(\frac{d+1}2)}{\pi^{(d+1)/2}}T^{d+1}\left[\sum_m \frac{1-\cos(mqa)}{m^{d+1}}-2^{-d}\sum_{m}\frac{[1-\cos(2mqa)]}{m^{d+1}}\right]\nonumber\\
    &=\frac{\Gamma(\frac{d+1}2)}{\pi^{(d+1)/2}}T^{d+1}\left[\sum_m \frac{[1-\cos(mqa)][1-2^{1-d}(1+\cos{(mqa)})]}{m^{d+1}}\right] \geq0
\end{align} 
as well.

\topic{The heterotic string with a Wilson line}
In the ten-dimensional heterotic string on a Scherk--Schwarz circle, a Wilson line $a^I$ in the Cartan subalgebra of $E_8\times E_8$ or $\mathrm{Spin}(32)/\mathbb Z_2$ couples to the charged gauge bosons and gauginos with charges given by the roots $\alpha$ of the gauge algebra. At large radius, the mass matrix of the sixteen Wilson-line axions at $a=0$ follows from \eqref{eq:chi-massless} with $d=9$. Summing over the $8$ physical polarizations of each charged gauge boson and gaugino and over the roots, we find
\begin{align}
\chi_{IJ}&=8\,\frac{\Gamma(5)}{\pi^5}\,\zeta(8)\,\bigl(2-2^{-7}\bigr)\,T^8\sum_{\alpha\in\Delta}\alpha_I\alpha_J
\nonumber\\&=16h^\vee\,\frac{24}{\pi^5}\,\frac{\pi^8}{9450}\,\frac{255}{128}\,T^8\,\delta_{IJ}
\simeq75.3\,T^8\,\delta_{IJ} ,
\label{eq:chi-heterotic}
\end{align}
where $\sum_{\alpha\in\Delta}\alpha_I\alpha_J=2h^\vee\delta_{IJ}$ for roots normalized to $\alpha^2=2$, and the dual Coxeter number is $h^\vee=30$ for both $E_8$ and $\mathrm{Spin}(32)$. The Wilson-line axions therefore have a positive, degenerate mass matrix $M_a^2=g_{10}^2\chi$ at trivial holonomy, of order $g_{10}^2T^8$: this is the Debye mass of the ten-dimensional gauge plasma at temperature $T=1/2\pi R$, read as a Hosotani mass \cite{Hosotani:1983xw}. 

The Wilson-line potentials of the heterotic string on a circle, with and without the Scherk--Schwarz twist, have been mapped in detail in the literature~\cite{Itoyama:1986et,Itoyama:2020bua,Fraiman:2023cpa}, and the Narain moduli space in which the radius and the Wilson lines live is described in~\cite{Narain:1985jj,Narain:1986am,Ginsparg:1986wr}. The full one-loop potential as a function of the Wilson lines is invariant under the Weyl group and periodic, so it has maxima and saddles at nontrivial holonomies, where the identity \eqref{eq:axion-identity} does not apply because the ensemble is at a nonzero imaginary chemical potential; these are type-5 tachyons in the sense of Section~\ref{subsec:type4}, and the bound only asserts that none of them is at $a=0$.

\topic{Examples with unstable Wilson lines}
Known string constructions with tachyonic Wilson-line directions are useful tests of the scope of the statement, and all of them fall outside its hypotheses in one of two ways. In the heterotic super no-scale models of Kounnas and Partouche, Wilson lines associated with non-asymptotically-free gauge factors are unstable and condense \cite{Kounnas:2016ybb}; the unstable variables are holonomies around cycles of the internal manifold other than the Scherk--Schwarz circle, or they are evaluated at backgrounds that are not the trivial holonomy of the thermal circle, and the sign of their mass is set by beta-function coefficients rather than by a covariance. In the nine-dimensional heterotic interpolating models, the one-loop potential has extrema at special points of the Wilson-line moduli space with enhanced gauge symmetry, generally at nontrivial holonomy and at string-scale radii \cite{Itoyama:2020bua}. 

In the circle compactification of the non-supersymmetric $O(16)\times O(16)$ string, only a small subset of the enhanced-symmetry loci are tachyon-free, and all maximal enhancement points are unstable \cite{Fraiman:2023cpa}. Here, the parent is not supersymmetric, and the circle is not a thermal circle of a supersymmetric parent. The relation to the Scherk--Schwarz circle of the supersymmetric heterotic string is a T-duality that mixes the radius with the Wilson lines \cite{Ginsparg:1986wr,Itoyama:1986et}, so the trivial holonomy of one frame is a nontrivial one of the other. Freely acting type II constructions with additional internal twists, such as the tachyon-free model of \cite{Antoniadis:2025ads} with a negative-energy minimum at the self-dual point, are twisted traces of the type discussed in Section~\ref{subsec:spin-twist}, for which positivity is not guaranteed, and their critical points sit at radii beyond the Hagedorn radius of the thermal interpretation. The very existence of a negative-energy critical point shows, by the theorem of Part I, that the potential of such a model is not a real Scherk--Schwarz potential at that point. None of these examples produces a negative variance in a unitary trace at trivial holonomy, which is what a counterexample would require.

\section{Generalizations: spin structures, twists, and internal geometries}
\label{sec:twists}

The inequalities of Part I were derived from a small number of structural facts about the Euclidean path integral on $\RR^d\times S^1_\beta$. Cutting the circle at a point, the path integral on an interval of Euclidean length $\beta$ is a kernel $K_\beta$ that propagates the fields from one end of the interval to the other; reflection positivity makes $K_\beta$ a positive operator, $K_\beta=\ee^{-\beta H}$ with $H$ Hermitian and bounded below; gluing two intervals end to end produces a longer interval,
\begin{equation}
K_{\beta_1}K_{\beta_2}=K_{\beta_1+\beta_2},
\label{eq:gluing-recalled}
\end{equation}
so the modulus $\beta$ is additive; and closing an interval into a circle with antiperiodic fermions produces the ordinary trace, $Z(\beta)=\Tr K_\beta$. These facts give the replica inequality $Z(n\beta)< Z(\beta)^n$ for $n\geq 2$, the log-convexity $Z(\beta)^2< Z(\beta-\delta)Z(\beta+\delta)$, and the positivity of the charge-sector decomposition, from which the slope, curvature, and axion bounds \eqref{eq:review-bounds} follow, and the infinite volume of the noncompact directions turns them into statements about densities. 

It is natural to ask which of these facts can be relaxed, and in this section, we consider the two generalizations that change the compactification itself. The first changes the boundary condition around the circle, from the antiperiodic one to the periodic one or to a twist by another symmetry of the parent (Section~\ref{subsec:spin-twist}). It does not produce bounds on an individual compactification because the twisted path integral is not a positive trace, but positivity survives in a weaker form, as a set of inequalities that relate the potentials of different twists. The second replaces the circle by a more general internal geometry, a generic compact manifold or a circle fibration (Section~\ref{subsec:manifolds-fibrations}). It fails almost entirely, and the way in which it fails is instructive because it shows that the bounds are a property of Scherk--Schwarz circles rather than of the moduli of internal geometries at large. 

Two further questions, whether positivity yields inequalities on the higher derivatives of the potential and whether the curvature inequality holds for scalar potentials in string theory more generally, were answered in the negative in Part I: in infinite volume, the hierarchy of finite-volume moment inequalities collapses to the three bounds, with no constraint on the third or higher derivatives, and the one-loop dilaton potentials of the non-supersymmetric strings violate the curvature inequality.

\subsection{Changing the spin structure and twist}
\label{subsec:spin-twist}

The antiperiodic boundary condition entered the derivation of Part I at one specific point, the closure of the interval into a circle. With antiperiodic fermions, the closure is the ordinary trace, $Z_{\rm AP}(\beta)=\Tr\,\ee^{-\beta H}$; with periodic fermions, it is the graded trace,
\begin{equation}
Z_{\rm P}(\beta)=\Tr\bigl[(-1)^F\ee^{-\beta H}\bigr]=A(\beta)-B(\beta),
\qquad
Z_{\rm AP}(\beta)=A(\beta)+B(\beta),
\label{eq:P-vs-AP}
\end{equation}
where $A$ and $B$ are the traces over the bosonic and fermionic subspaces, both positive. In terms of the transfer kernel, the periodic path integral is $\Tr[(-1)^FK_\beta]$, and $(-1)^FK_\beta$ is not a positive operator. Every step of the derivation that used positivity then fails: the replica inequality, because $\Tr[(-1)^FK^n]$ has no definite relation to $(\Tr[(-1)^FK])^n$; log-convexity, because the Cauchy--Schwarz inequality requires a positive-semidefinite inner product; and the Hilbert-space argument of Part I, because the ``Gibbs measure'' $(-1)^F\ee^{-\beta E_n}$ is not a probability measure. Thermodynamically, $-T\log Z_{\rm P}$ is not a free energy, and there is no reason for its ``entropy'' or ``specific heat'' to be positive.

Two examples show that the inequalities are indeed violated, not merely unproven. If the parent theory is supersymmetric, $Z_{\rm P}$ is the Witten index~\cite{Witten:1982df}, which is independent of $\beta$: the graded trace receives no contribution from the states of nonzero energy, which come in boson--fermion pairs, and $\log Z_{\rm P}$ is not extensive, so the free-energy density extracted from it vanishes. Supersymmetry is unbroken; the potential along the radion vanishes identically, and both radion inequalities are saturated rather than strictly satisfied, in agreement with the fact that a supersymmetric circle compactification has an exactly flat radion direction. 

If the parent is not supersymmetric, the leading dependence on $\beta$ at large radius comes from the massless fields. The thermal free-energy density of the massless fields is $-a_0[n_B+(1-2^{-d})n_F]T^{d+1}$ with $a_0=\Gamma(\frac{d+1}2)\zeta(d+1)/\pi^{(d+1)/2}$, so $a=a_0[n_B+(1-2^{-d})n_F]$ is the Casimir coefficient of Part I. For antiperiodic fermions, both statistics contribute with the same negative sign. A massless fermion with periodic boundary conditions instead contributes the opposite of a boson: for a single fermionic mode of frequency $\omega$, $\Tr[(-1)^F\ee^{-\beta H}]=1-\ee^{-\beta\omega}$, whose logarithm is minus the logarithm of the bosonic $(1-\ee^{-\beta\omega})^{-1}$, so the fermion contributes $+a_0T^{d+1}$ per degree of freedom. The Casimir term of a periodic circle is therefore
\begin{equation}
\delta V_{\rm P}=-\beta\,(n_B-n_F)\,a_0\,T^{d+1},
\label{eq:periodic-casimir}
\end{equation}
with $n_B$ and $n_F$ the numbers of massless bosonic and fermionic degrees of freedom. For $n_F>n_B$, this term is positive, given by $\delta \check{V}_{\rm P}=a_0(n_F-n_B)\ee^{-\lambda_{\rm C}\rho}>0$ with $\lambda_{\rm C}=d\sqrt{(d-1)/(d-2)}>\frac d2c_d$ in the $d$-dimensional Einstein frame. This potential violates the asymptotic constraints of Part I, according to which the leading correction to the reduced vacuum energy at large radius must be a negative exponential of slope larger than $\frac d2c_d$. If the bounds applied to the periodic circle, both the slope inequality, which requires $s>0$, and the curvature inequality, which requires $c_V>0$, would fail at large radius. 

A concrete case is the $O(16)\times O(16)$ heterotic string, whose massless spectrum contains $n_B=8\times(8+2\times120)=1984$ bosonic and $n_F=8\times(256+128+128)=4096$ fermionic degrees of freedom, so $n_F-n_B=2112>0$. Compactified on a circle with periodic fermions, its potential at large radius is a positive, steep exponential in the radion, and the circle is driven towards smaller radius, a behavior that has been mapped in detail in the literature~\cite{Fraiman:2023cpa}. The sign of the Casimir term, which is the sign of $n_F-n_B$, and the sign of the parent cosmological constant, which is set by the same difference at leading order, are correlated in the periodic case, but the point relevant here is that positivity of the Euclidean evolution kernel is what fixes the signs in the antiperiodic case, and there is no such principle with a $(-1)^F$ insertion.

More general boundary conditions, in which the fermion-number twist $(-1)^F$ is combined with or replaced by another symmetry of the parent, lead to twisted traces. Let $h$ be any symmetry of the parent theory that commutes with the Hamiltonian, and let the fields return to themselves up to the action of $h$ after going around the circle, in addition to the sign $(-1)^{F}$. Freely acting orbifolds, Wilson lines, and the interpolating models that connect a supersymmetric string to a non-supersymmetric one are all of this type. The Euclidean path integral on such a twisted circle is the twisted thermal trace
\begin{equation}
Z_h(\beta,\phi)=\Tr_{\mathcal H}\!\left(h\,\ee^{-\beta H(\phi)}\right),\qquad
V_h(\beta,\phi)=-\frac1\Vol\log Z_h(\beta,\phi) ,
\label{eq:twisted-Z-def}
\end{equation}
where $h$ is a unitary operator on the Hilbert space of the parent on $\RR^{1,d}$. 

The $h=1$ case is the plain Scherk--Schwarz circle, $V_1=\VSS$. For $h=\ee^{\ii a\cdot Q}$, one recovers the Wilson lines, and for $h=(-1)^F$ the periodic circle just discussed. Since the eigenvalues of $h$ are phases rather than positive numbers, $Z_h$ is not a positive thermal partition function: it can be negative, complex, or vanish. The radion identities \eqref{eq:first-derivative-identity} and \eqref{eq:second-deriv-identity-boxed} are linear and hold wherever $V_h$ is differentiable, with $s_h$ and $c_{V,h}$ defined by the same derivatives, but they are identities rather than inequalities because $h\,\ee^{-\beta H}$ is not a positive operator. What positivity does provide is a set of inequalities that relate the potentials of different twists, which we now derive. We call them mixing inequalities because they mix different compactifications rather than constrain one. Throughout, $h$ and $g$ denote commuting unitaries that commute with $H$, and $K_\beta=\ee^{-\beta H}$.

\topic{The untwisted circle is the global minimum over twists}
Since $h$ is unitary and $K_\beta$ is positive, the Cauchy--Schwarz inequality for the Hilbert--Schmidt inner product $\langle A,B\rangle=\Tr(A^\dagger B)$, applied to $A=K_{\beta/2}$ and $B=hK_{\beta/2}$, gives
\begin{equation}
|Z_h(\beta)|^2=\bigl|\Tr\bigl(K_{\beta/2}\,h\,K_{\beta/2}\bigr)\bigr|^2\leq\Tr\bigl(K_\beta\bigr)\Tr\bigl(K_{\beta/2}h^\dagger hK_{\beta/2}\bigr)=Z(\beta)^2 ,
\label{eq:Zh-bound}
\end{equation}
i.e., $|Z_h(\beta)|\leq Z(\beta)$, which is also evident from $|\sum_nh_n\ee^{-\beta E_n}|\leq\sum_n\ee^{-\beta E_n}$ with $|h_n|=1$. In terms of potentials,
\begin{equation}
\boxed{\ \real \, V_h(\beta,\phi)\ \geq\ \VSS(\beta,\phi)\ }
\label{eq:twist-ordering}
\end{equation}
for every twist $h$, at every radius and every value of the moduli, wherever the twisted path integral is the trace \eqref{eq:twisted-Z-def}. The plain Scherk--Schwarz circle has the lowest potential among all twisted circles of the same circumference. The equality holds only if all the states that contribute have the same eigenvalue of $h$.

Three special cases are worth stating. For $h=\ee^{\ii a\cdot Q}$, \eqref{eq:twist-ordering} is the statement of Part I that trivial holonomy is the global minimum of the Wilson-line potential, the compactification counterpart of the statement that the free energy at imaginary chemical potential is minimal at vanishing chemical potential~\cite{Roberge:1986mm}. For $h=(-1)^F$, the twisted circle is the periodic one. For a supersymmetric parent with a Minkowski vacuum, the periodic compactification will protect the supersymmetry, leading to a vanishing scalar potential $V_{(-1)^F}=0$, and \eqref{eq:twist-ordering} says that
\begin{equation}
\VSS(\beta,\phi)\leq0\qquad\text{(supersymmetric parent, wherever real)}.
\label{eq:VSS-negative}
\end{equation}
Therefore, the Scherk--Schwarz potential of a supersymmetric parent is nonpositive wherever it is real. This is of course the statement that the free energy of a theory with a supersymmetric ground state is nonpositive, $Z\geq1$, but it is worth recording as a constraint on the potential: in the Scherk--Schwarz corner of a supersymmetric theory, there is no positive real potential, and the positive-energy critical points of Part I can only be reached when the parent vacuum energy is positive, i.e., when the parent itself is not supersymmetric, or where the potential is complex. 

The string examples of Section~\ref{subsec:evidence-hagedorn} obey \eqref{eq:VSS-negative} wherever their potentials are real, and the type IIA and type IIB potentials violate it only in the tachyonic region, where they are complex. For a non-supersymmetric parent, the ordering is illustrated by the Casimir terms: the periodic one \eqref{eq:periodic-casimir} is $-(n_B-n_F)a_0\beta T^{d+1}$, and the antiperiodic one is $-[n_B+(1-2^{-d})n_F]a_0\beta T^{d+1}$. The first is never below the second, whatever the signs of $n_B-n_F$ and of the parent cosmological constant. Finally, for a freely acting orbifold twist $h$ combined with the Scherk--Schwarz sign, \eqref{eq:twist-ordering} states that adding the orbifold twist can only raise the potential at fixed radius; in the interpolating models between a supersymmetric and a non-supersymmetric string, in which the two ends of the interpolation are the untwisted and a twisted circle, the untwisted end is always the lower one at equal circumference.

\topic{Projected sectors and character sums}
Positivity gives a second family of inequalities through the projected partition functions. Let $G$ be a finite symmetry group of the parent, $R$ an irreducible representation with character $\chi_R$ and dimension $d_R$, and $P_R=\frac{d_R}{|G|}\sum_{h\in G}\chi_R^*(h)\,h$ the projector onto the $R$-isotypic component of the Hilbert space. Then
\begin{equation}
Z_R^{\rm proj}(\beta,\phi)=\Tr\bigl(P_R\ee^{-\beta H}\bigr)=\frac{d_R}{|G|}\sum_{h\in G}\chi_R^*(h)\,Z_h(\beta,\phi)\ \geq0 ,
\label{eq:projected-partition-character-sum}
\end{equation}
because $P_R\ee^{-\beta H}$ is a positive operator, being the trace over a subspace. Moreover, $Z_R^{\rm proj}$ is an ordinary trace over the subspace of states transforming in $R$, so it satisfies the replica inequality and the log-convexity in $\beta$ of Part I. The potential of the compactification in which the twist is a genuine projection onto states of type $R$,
\begin{equation}
V_R^{\rm proj}=-\frac{1}{\Vol}\log\left[\frac{d_R}{|G|}\sum_{h\in G}\chi_R^*(h)\,\ee^{-\Vol V_h}\right]
\label{eq:projected-potential-log-sum}
\end{equation}
such as the untwisted sector of an orbifold, obeys all three inequalities of Part I without modification. 

For a compact Lie group, the finite average is replaced by the normalized Haar integral. For the Cartan torus, the characters are the phases $\ee^{\ii a\cdot q}$, the projection onto charge $q$ is the Fourier transform in $a$, and \eqref{eq:projected-partition-character-sum} is the positivity of the charge-sector decomposition used in Part I. Equation \eqref{eq:projected-potential-log-sum} shows, however, that a projection is a character sum of partition functions and not of potentials: in infinite volume, the sum is dominated by the twist with the smallest $\real V_h$, which by \eqref{eq:twist-ordering} is the untwisted one whenever $\chi_R(1)=d_R\neq0$, so
\begin{equation}
V_R^{\rm proj}=\VSS+\mathcal O\bigl(\Vol^{-1}\bigr) ,
\label{eq:projected-equals-untwisted}
\end{equation}
and the inequalities for $V_R^{\rm proj}$ reduce to those for $\VSS$. The projection onto invariant states does not change the free-energy density because it removes a fraction of the states that is not exponential in the volume. The character-weighted linear combination of potentials, $V_{\chi_R}\equiv\frac{d_R}{|G|}\sum_h\chi_R^*(h)V_h$, is a different object: it obeys the radion identities by linearity, with $s_{\chi_R}$ and $c_{V,\chi_R}$ the corresponding combinations, but not the inequalities, since the characters can be negative or complex.

\topic{Projection at the level of the one-loop potential}
The situation is different if one is interested specifically in the one-loop potential, and the difference matters in practice because the one-loop potential is what is computed in most string constructions. The reason is that the one-loop potential is a single-particle quantity. As in Section~\ref{subsec:unfolding}, the thermal part of the one-loop free energy is a sum over single-particle states, or equivalently over worldlines winding $m$ times around the circle, and a projection of the single-particle spectrum therefore acts linearly on it. 

Let $P_R=\frac{d_R}{|G|}\sum_h\chi_R^*(h)\,h$ be the projector onto the $R$-isotypic component of the single-particle Hilbert space $\HH_1$ of the parent, and consider the theory whose single-particle states are $P_R\HH_1$, for instance, for $R$ the trivial representation, the parent orbifolded by $G$ without its twisted sectors. Its one-loop Scherk--Schwarz potential is
\begin{align}
V^{(1)}_{R}&=-\frac1\Vol\sum_{m=1}^\infty\frac1m\Bigl[\Tr_{\HH_1^B}\bigl(P_R\,\ee^{-m\beta H_1}\bigr)+(-1)^{m+1}\Tr_{\HH_1^F}\bigl(P_R\,\ee^{-m\beta H_1}\bigr)\Bigr]
\nonumber\\&=\frac{d_R}{|G|}\sum_{h\in G}\chi_R^*(h)\,\hat V^{(1)}_h 
\label{eq:one-loop-projected}
\end{align}
with
\begin{equation}
    \hat V^{(1)}_h\equiv-\frac1\Vol\sum_{m=1}^\infty\frac1m\Bigl[\Tr_{\HH_1^B}\bigl(h\,\ee^{-m\beta H_1}\bigr)+(-1)^{m+1}\Tr_{\HH_1^F}\bigl(h\,\ee^{-m\beta H_1}\bigr)\Bigr] ,
\end{equation}
where $\HH_1^{B,F}$ are the bosonic and fermionic one-particle spaces and $H_1$ the one-particle Hamiltonian. The quantities $\hat V^{(1)}_h$ are the one-loop amplitudes with a single insertion of $h$ in the single-particle trace, the ``$(1,h)$ sectors'' of the orbifold; they are not the twisted-circle potentials $V_h^{(1)}$, in which a worldline winding $m$ times picks up $h^m$, but they are computable from the same data, $\hat V^{(1)}_h=\sum_r\chi_r(h)V^{(1)}_{r}$. Here, the sum runs over the $G$-multiplets $r$ of the parent spectrum, and $V^{(1)}_r$ is the untwisted Scherk--Schwarz potential of the multiplet. 

Thus, at one loop, the projection can be done at the level of the potential: the one-loop potential of the projected theory is the character-weighted average of the one-loop amplitudes with group insertions, exactly as the genus-one amplitude of an orbifold in string theory is the group average of the amplitudes with twisted boundary conditions. Since $V^{(1)}_R$ is the one-loop free energy of the gas of the projected particles, with the thermal boundary condition for its fermions, it is the free energy of a positive ensemble and obeys all three inequalities of Part I on its own, for every $R$. The untwisted potential $\VSS^{(1)}=\sum_RV^{(1)}_R$ is the sum of the potentials of its isotypic components.

The twisted-circle potentials themselves are of this form when the twisted circle is viewed as a freely acting orbifold of its $N$-fold cover. For $h$ of order $N$, the circle of circumference $\beta$ with twist $h$ is the quotient of the circle of circumference $N\beta$ by the group generated by $g=T_\beta h$, the translation by $\beta$ combined with $h$. At one loop,
\begin{equation}
V^{(1)}_h[S^1_\beta]=\frac1N\sum_{k=0}^{N-1}\hat V^{(1)}_{g^k}[S^1_{N\beta}] ,
\label{eq:cover-projection}
\end{equation}
where the insertion of $g^k$ in the single-particle trace on the covering circle multiplies the Kaluza--Klein mode of momentum $p$ by $\ee^{\ii pk\beta}h^k$. After Poisson resummation, the $k$-th term collects precisely the worldlines winding the small circle $m\equiv k$ mod $N$ times, with the phase $h^k=h^m$, and the sum over $k$ reproduces \eqref{eq:one-loop-twisted-recalled} below. Equation \eqref{eq:cover-projection} is the orbifold formula for a freely acting orbifold at genus one, and it shows that the projection onto $g$-invariant states of the covering circle is done at the level of the potential. 

Beyond one loop, this is no longer possible: the exact partition function of the quotient is the twisted trace $Z_h(\beta)$; the exact projection \eqref{eq:projected-partition-character-sum} acts on the Fock space of the parent rather than on its single-particle space, keeping all multi-particle states of trivial total $G$-charge including those built from non-invariant particles, and the character sum of potentials has no direct meaning. The two projections describe different systems: the Fock space of the projected particles, whose free-energy density is $V^{(1)}_R$ and differs from $\VSS$, and the projected Fock space of the parent, whose free-energy density coincides with the untwisted one in infinite volume by \eqref{eq:projected-equals-untwisted}. For reference, the plethystic form of the twisted-circle potential, which follows from \eqref{eq:canonical-string-thermal-free-energy} with $h^m$ inserted in the $m$-th image, is
\begin{equation}
V_h^{(1)}=-\frac1\Vol\sum_{m=1}^\infty\frac1m\Bigl[\Tr_{\HH_{1}^{B}}\bigl(h^m\ee^{-m\beta H_1}\bigr)+(-1)^{m+1}\Tr_{\HH_{1}^{F}}\bigl(h^m\ee^{-m\beta H_1}\bigr)\Bigr] .
\label{eq:one-loop-twisted-recalled}
\end{equation}
For $h=(-1)^F$, the insertion $h^m=(-1)^{mF}$ cancels the alternating sign of the fermionic images, and \eqref{eq:one-loop-twisted-recalled} reduces to the one-loop potential of the periodic circle, whose Casimir term is \eqref{eq:periodic-casimir}.

\topic{What survives in infinite volume}
The content of positivity for twisted compactifications in infinite volume is therefore the ordering \eqref{eq:twist-ordering}, together with the fact that any compactification whose twist is a projection is on the same footing as the untwisted circle. A single twisted sector by itself is not constrained beyond the ordering: for a generic $h$, the twisted entropy and specific heat can have either sign, as the periodic circle of a parent with $n_F>n_B$ and the free-boson example of Section~\ref{subsec:type4} show. In string theory, the twisted trace \eqref{eq:twisted-Z-def} is only part of the story because modular invariance adds the sectors of strings that wind the twisted circle, the analogues of the odd-winding sectors of Section~\ref{subsec:ss-lattice}. These are not states of the parent on $\RR^d$ and are not constrained by the Hilbert-space argument, and it is through them that twisted string compactifications acquire tachyons at small radius. The freely acting models with negative-energy minima at string-scale radii discussed in Section~\ref{subsec:evidence-axions} live in this regime, and the ordering \eqref{eq:twist-ordering} applies to them only where the twisted trace exists. A systematic study of the winding sectors of twisted circles, and of the inequalities that modular invariance might add to \eqref{eq:twist-ordering}, is left for future work.

\subsection{Generic internal manifolds and circle fibrations}
\label{subsec:manifolds-fibrations}

Consider next a compactification of the parent theory on a compact internal manifold $M$ with a chosen spin structure, and let $\mathcal V$ denote the volume modulus of $M$, or any other modulus of its metric. One might hope that positivity of the Euclidean path integral on $M\times\RR^d$ constrains the dependence of the lower-dimensional potential on $\mathcal V$ in the same way that it constrains the dependence on the circumference of a Scherk--Schwarz circle. It does not, and it is worth being precise about why.

\topic{The modulus must be additive under gluing}
Both radion inequalities were derived in Part I from two properties of the Euclidean path integral on a circle: positivity of the kernel $K_\beta$ that propagates the fields across an interval of Euclidean length $\beta$, and the composition law \eqref{eq:gluing-recalled}, which is the statement that cutting a circle of circumference $\beta_1+\beta_2$ along a slice and gluing two open intervals of lengths $\beta_1$ and $\beta_2$ produces a circle of the total circumference. The second property is what turns positivity into statements about the dependence on the modulus: the replica inequality, $Z(n\beta)< Z(\beta)^n$ for $n\geq2$, relates the path integral at one value of the modulus to the path integral at another, and log-convexity, $Z(\beta)^2< Z(\beta-\delta)Z(\beta+\delta)$, relates three neighboring values. Both are consequences of the fact that the modulus $\beta$ is \emph{additive under gluing}.

For a generic manifold $M$, there is no additive modulus. Cutting $M$ along a codimension-one hypersurface $\Sigma$ produces a manifold with boundary $\Sigma\sqcup\bar\Sigma$; gluing two such pieces produces another manifold, but its moduli are not sums of the moduli of the pieces, and the operation does not reproduce a one-parameter family $M_{\mathcal V}$ labeled by the volume. Equivalently, the Euclidean path integral on $M\times\RR^d$ is a single vacuum amplitude, not the trace of an operator that depends on $\mathcal V$ through a power $K^{\mathcal V}$. Without such a representation, neither the Rényi argument nor the Cauchy--Schwarz argument of Part I can be run. The only additional structure that positivity provides in general is the positivity of the partition function itself, $Z(M\times\RR^d)>0$ for a reflection-symmetric $M$, which is a statement about the sign of $\ee^{-\beta\Vol V}$ and carries no information about derivatives of $V$.

\topic{Products and tori}
The situation is different when $M$ has a free $U(1)$ isometry, which is the case discussed below, and it is different again when $M$ is a product $S^1\times B$. In the latter case, the theory compactified on $B$ is a perfectly good unitary parent theory in $d+1$ dimensions; its moduli become part of the moduli $\phi^i$ that Part I held fixed, and all three inequalities hold along the circumference of the $S^1$ factor and along its Wilson lines, provided the fermions are antiperiodic around it. This applies in particular to tori: for $T^n$ with antiperiodic fermions around $k$ of the circles, the bounds hold separately along each of the $k$ radii, with the remaining circles, periodic or antiperiodic, treated as part of the parent. Along the overall volume of the torus, which is the sum of the $k$ radion directions, one obtains the sum of the individual inequalities, which is again an inequality of the same form with $c_d$ and $\alpha_d$ replaced by the corresponding constants of the multi-circle reduction. The bounds therefore constrain each Scherk--Schwarz radius but say nothing about the moduli of the internal geometry that are not circumferences of antiperiodic circles.

\topic{An interval instead of a circle}
It is also instructive to see which of the two inequalities survives when the trace structure is lost but positivity is retained. Suppose that the internal space is an interval of length $\beta$ rather than a circle, with the same boundary condition $B$ at both ends. The Euclidean path integral is then a matrix element rather than a trace,
\begin{equation}
Z_{\rm int}(\beta)=\langle B|\ee^{-\beta H}|B\rangle=\sum_n|\langle n|B\rangle|^2\,\ee^{-\beta E_n},
\label{eq:interval-Z}
\end{equation}
where $H$ generates translations along the interval and the sum runs over its eigenstates. This is a Laplace transform of a positive measure, so $\log Z_{\rm int}$ is convex in $\beta$; its second derivative is the variance of the energy in the normalized positive measure $|\langle n|B\rangle|^2\ee^{-\beta E_n}/Z_{\rm int}$, and the analogue of $c_V>0$ holds. The analogue of the replica inequality does not. With a single state of weight $w=|\langle n|B\rangle|^2<1$, one has $Z_{\rm int}(n\beta)=w\ee^{-n\beta E}>w^n\ee^{-n\beta E}=Z_{\rm int}(\beta)^n$. The slope inequality thus relies on the fact that a trace counts every state with weight one, which is the content of the positivity of the Rényi entropies used in Part I, while the curvature inequality only requires a positive spectral measure. For a circle, both hold; for an interval, only the second; for a generic manifold, neither.

\topic{Circle fibrations}
The remaining candidate is an internal manifold $M$ that is not a product but still contains a circle in a distinguished way: a $U(1)$ action on $M$ whose orbits play the role of the Scherk--Schwarz circle. Two requirements must be met for the arguments of Part I to apply. First, translation along the orbits must be an isometry, so it is generated by a well-defined Hamiltonian $H$ and $\ee^{-\beta H}$ is a positive operator; this is the statement that the $U(1)$ acts by isometries, i.e., that it is generated by a Killing vector $\xi$. Second, the length of the orbits must be a modulus that can be dialed independently of the rest of the geometry, and the fermion boundary condition around the orbits must be a free choice, so the antiperiodic one can be selected.

\topic{Fixed points are excluded}
Suppose that the $U(1)$ action has a fixed point $p$, i.e., a zero of $\xi$. The standard example is the rotation of a two-sphere about its axis, whose orbits are circles of latitude shrinking to zero size at the poles; the Euclidean cigar and the Euclidean black hole are the non-compact analogues, with the thermal circle shrinking at the tip of the cigar or at the horizon. Near a fixed point the metric takes the form
\begin{equation}
\dd s^2\simeq\dd r^2+r^2\dd\theta^2+\cdots,
\qquad\theta\sim\theta+2\pi ,
\label{eq:conical}
\end{equation}
in polar coordinates centered at $p$, and regularity of the geometry requires the period of $\theta$ to be exactly $2\pi$. Any other period produces a conical singularity at $p$, with a deficit or excess angle, at which the curvature has a delta function and the Einstein equations are not satisfied. The circumference of an orbit at distance $r$ from the fixed point is then $2\pi r$, fixed by the geometry, and it is not a modulus of the compactification. 

Moreover, an orbit that can be shrunk to a fixed point is contractible, and the spin structure around a contractible circle is not a free choice: it is determined by the requirement that the spinor bundle extend smoothly over the disc that the circle bounds~\cite{Witten:1981gj}. In the frame that rotates with $\theta$, this is the condition that fermions be antiperiodic around the circle; it is the reason why a Euclidean black hole is only consistent with the thermal, and not with the supersymmetric, spin structure at infinity~\cite{Gibbons:1976ue}. Neither the modulus nor the boundary condition of a contractible circle can therefore be dialed, and a Killing vector with zeros does not define a Scherk--Schwarz circle. The dependence of the path integral on the circumference at infinity in such geometries is of course meaningful and is the free energy of the corresponding black hole or cigar, but it is not the object studied in Part I and here.

\topic{Principal bundles}
The $U(1)$ action must therefore be free, in which case $M$ is a principal $U(1)$ bundle over the quotient $B=M/U(1)$, which is a smooth compact manifold of dimension $\dim M-1$. The most general $U(1)$-invariant metric on $M$ can be written as
\begin{equation}
\dd s^2_M=g_B+R^2(x)\,(\dd\theta+\mathcal A)^2 ,
\qquad\theta\sim\theta+2\pi ,
\label{eq:bundle-metric}
\end{equation}
where $g_B$ is a metric on $B$; $R(x)$ is the radius of the fibre over the point $x\in B$; and $\mathcal A$ is a connection on the bundle, with curvature $\mathcal F=\dd\mathcal A$ whose cohomology class $[\mathcal F/2\pi]=c_1\in H^2(B;\mathbb Z)$ is the first Chern class that labels the bundle topologically. When $c_1\neq0$, the bundle admits no global section: there is no way to choose a ``spatial slice'' $\theta=\theta_0(x)$ over all of $B$, which is the geometric statement that $M$ is not $B\times S^1$. The Kaluza--Klein reduction along the fibre gives a theory on $B$ in the presence of a quantized background magnetic flux $\mathcal F$ of the Kaluza--Klein gauge field. The flux is not a continuous modulus; it breaks the reflection $\theta\to-\theta$ that reflection positivity uses unless it is compensated by an orientation-reversing isometry of $B$ that reverses $c_1$, and it changes the spectrum of the parent theory on $B$, whose charged Kaluza--Klein modes organize into Landau levels. The trace interpretation of the path integral along the fibre, which requires a global slice, is lost.

\topic{Ricci-flat total spaces force a trivial fibration}
Whether such flux backgrounds could be analysed by other means is a question we leave open. There is, however, a particularly interesting case in which the question does not arise and which covers a large family of parent theories: the case in which the total space $M$ is a compact Ricci-flat manifold. This is the situation of the supersymmetric parents obtained by compactifying string theory on a Calabi--Yau manifold, a $K3$ surface, a $G_2$ manifold or a torus, which are the most common starting points for Scherk--Schwarz constructions; the bounds themselves do not require the parent to be supersymmetric, but these parents form the family in which the circle is most often embedded in a larger internal geometry, and for them, the fibration is forced to be trivial. 

Suppose then that $M$ is compact and Ricci-flat, at leading order, and the Scherk--Schwarz circle is the orbit of a Killing vector $\xi$ on $M$. Bochner's theorem~\cite{Bochner1946} states that, on a compact Ricci-flat manifold, every Killing vector is parallel. The proof is short. For any Killing vector, $\nabla_a\nabla_b\xi_c=R_{cbad}\,\xi^d$, so $\nabla^a\nabla_a\xi_b=-R_{bd}\xi^d$, and therefore
\begin{equation}
\frac12\,\nabla^a\nabla_a\bigl(|\xi|^2\bigr)
=\nabla^a\bigl(\xi^b\nabla_a\xi_b\bigr)
=|\nabla\xi|^2+\xi^b\nabla^a\nabla_a\xi_b
=|\nabla\xi|^2-R_{bd}\,\xi^b\xi^d .
\label{eq:bochner}
\end{equation}
Integrating over the compact manifold $M$ without boundary, the left-hand side integrates to zero, so $\int_M|\nabla\xi|^2=\int_M R_{bd}\xi^b\xi^d=0$ when $R_{bd}=0$, and hence $\nabla\xi=0$ everywhere. A parallel Killing vector has constant norm, so the fibre radius $R(x)$ in \eqref{eq:bundle-metric} is a constant, as a modulus should be. Its orbits are geodesics, and the one-form $\xi^\flat$ dual to it is closed, so the connection $\mathcal A=\xi^\flat/R^2-\dd\theta$ is flat, $\mathcal F=0$. A principal $U(1)$ bundle with a flat connection has vanishing first Chern class in real cohomology. By the de~Rham decomposition theorem~\cite{deRham1952}, the universal cover of $M$ is isometric to a product $\RR\times\tilde B$. In other words, $M$ is a quotient $(S^1\times\tilde B)/\Gamma$ by a finite group $\Gamma$ acting freely, i.e., a trivial fibration up to a discrete, freely acting twist. The holonomies of the flat connection are precisely such twists, and the Scherk--Schwarz boundary condition itself is one of them. 

Twisted compactifications of this type, in which the circle is combined with a freely acting symmetry of the parent, are exactly the twisted circles of Section~\ref{subsec:spin-twist}, whose potentials are related to the untwisted one by the ordering \eqref{eq:twist-ordering} and, when the twist is a projection, obey all the bounds. Nontrivial circle fibrations, with $c_1\neq0$, are not compatible with a Ricci-flat total space and an isometric circle, and for this family, they are therefore outside the Scherk--Schwarz corner altogether: the Kaluza--Klein flux is an additional background whose potential is not the free energy of a parent on the base, and the analysis of Part I and this paper do not apply to it.

\section{Conclusions and future directions}
\label{sec:conclusions}

Part I established that a Scherk--Schwarz potential corresponds to the free-energy density of the parent thermal theory, and this correspondence, or equivalently unitarity, constrains the potential wherever the potential is real and Wilson-line axions are set to zero. This paper has been about what happens when the potential is complex. The answer depends on what type of tachyon generated the imaginary part, and the correspondence between the Scherk--Schwarz compactification and the thermal ensemble explains exactly why.

A Scherk--Schwarz compactification can develop a tachyon in five ways, each with a distinct thermodynamic meaning. First, a winding tachyon appears below the Hagedorn radius, where the negative winding mass squared at sufficiently small radius in one channel is equivalent to the exponential density of states in the other. Above the Hagedorn temperature, the real parts of the specific heat and entropy become negative, in that order, as we have verified explicitly in the heterotic, type IIA, and type IIB strings. Second, a tachyon inherited from the parent is an instability of the parent vacuum. At intermediate temperatures, it may be stabilized by the thermal mass, in which case the bounds hold there. At sufficiently low temperature, however, it makes the potential complex. The real parts of the entropy and specific heat oscillate in sign, so there is no region connected to decompactification in which the potential is real. Third, a scalar field that is massless in the parent can become tachyonic in the Scherk--Schwarz compactification because the loop corrections, or equivalently the free energy of the thermal gas, can generate a negative thermal mass. Such tachyons are typical when the parent theory is supersymmetric. In the Scherk--Schwarz compactifications of the supersymmetric strings, including all the string-theory tests of this paper, the one-loop potential is negative and exponential in the dilaton at weak coupling and large radius, making the dilaton tachyonic already at one loop. This tachyon is a positive-temperature thermodynamic instability. Fourth, the radion tachyon is a gravitational instability of the thermal state: a variation of the metric along the thermal circle is a variation of the local temperature, and the radion is tachyonic when such a variation lowers the free energy, which Part I showed occurs at every critical point. Like the massless scalars of the parent, the radion is made tachyonic by the loop corrections, but unlike them, it is not a field of the higher-dimensional theory. Both tachyons are long-wavelength instabilities that make the potential complex at higher loops. Finally, an axionic tachyon is a charge instability of the grand-canonical ensemble, and we showed that it never occurs at trivial holonomy.

The main result follows from this classification, under an assumption we called small-scale thermodynamics. If the parent theory has no tachyon at zero temperature, then at every temperature below the Hagedorn instability, we assumed that its thermal state is described, on scales between the thermal wavelength and the gravitational scale set by the Hubble radius, by a microscopic thermal ensemble. This assumption entails the positivity of the entropy, specific heat, and charge susceptibility on these scales, and these quantities are the real parts of the corresponding thermodynamic functions computed from the complex potential because the imaginary part of the potential is generated only at long wavelengths. Thus, the slope, curvature, and axion bounds of Part I hold for the real part of the potential, and the axion bound in particular excludes a Wilson-line axion tachyon at trivial holonomy.

We motivated the assumption in two ways. First, the only known obstructions to a canonical ensemble come from the ultraviolet and infrared spectrum of states of the higher-dimensional theory, i.e., from tachyons of the first two types. The radion is a purely lower-dimensional field, and the massless scalars of the parent are destabilized only by the thermal gas. Second, the entropy is the integral of the specific heat and therefore cannot change sign first. A fluid whose specific heat became negative while its entropy remained positive would have an imaginary sound speed, i.e., a gravo-thermal instability at every wavelength. Unlike its astrophysical namesake, this instability would concern the microscopic fluid rather than a gravitationally bound state, making it much more catastrophic than the tachyonic radion and massless scalars of the parent, which are long-wavelength instabilities and are allowed. These arguments motivate small-scale thermodynamics, but it remains an assumption.

The heterotic, type IIA, and type IIB string computations confirm the picture in detail. The one-loop Scherk--Schwarz potential of a closed string, obtained from the modular-invariant torus amplitude by unfolding the nonzero orbits after removing the zero-temperature one, is the canonical free energy of a gas of strings below the Hagedorn temperature, with entropy and specific heat that are manifestly positive sums over the physical spectrum. Above the Hagedorn transition, the imaginary parts of the potential, entropy, and specific heat are known in closed form, while the real parts are analytic. The specific heat is the first real part to change sign and the entropy the second. The heterotic potential becomes real again beyond the second Hagedorn radius in a thermal-dual region in which the formal entropy with respect to $\beta$ is negative, exactly as the duality relations require. 

The failure of the bounds above the Hagedorn temperature is quantitatively large, the negative values being of the same order as the positive ones below the Hagedorn temperature, and it occurs precisely in the configuration that small-scale thermodynamics excludes below the Hagedorn temperature: a negative real part of the specific heat with a positive real part of the entropy, i.e., a gravo-thermal instability. Wilson-line axions at trivial holonomy have positive masses that correspond to the Debye masses of the string gas, and the known string models with unstable Wilson lines are all at nontrivial holonomy, at string-scale radii beyond the Hagedorn point, or in twisted constructions whose partition functions are not positive traces. 

For twisted circles, positivity gives inequalities that mix compactifications rather than constrain one. The untwisted Scherk--Schwarz circle has the lowest potential among all twisted circles of the same circumference, and in particular, the potential of a supersymmetric parent is nonpositive wherever it is real. Compactifications whose twist is a projection obey all the bounds; at one loop, the projection can be performed at the level of the potential itself, and the projected one-loop potential obeys the bounds even though the individual twisted potentials do not.

The bounds are specific to the Scherk--Schwarz circle, and Section~\ref{sec:twists} explained why. The periodic spin structure turns the trace into a graded trace and destroys positivity; for a supersymmetric parent, the partition function is the Witten index and the potential vanishes, and for a parent with more massless fermions than bosons, such as the $O(16)\times O(16)$ string, the periodic Casimir term is a positive, steep exponential that violates both radion bounds. A generic internal manifold has no modulus that is additive under cutting and gluing, which is what the replica and convexity arguments need, so positivity says nothing about its volume modulus. An interval retains the curvature bound but loses the slope bound, and a circle fibration provides an additive modulus only if the circle action is free. In this case, for a Ricci-flat total space such as a Calabi--Yau, Bochner's theorem forces the fibration to be trivial up to a discrete freely acting twist, i.e., one of the twisted circles just discussed. Together with the results of Part I on higher derivatives and on the dilaton potentials of the non-supersymmetric strings, this delimits the corner of the landscape in which the thermodynamic bounds hold.

One direction seems particularly worth pursuing: the reverse use of the correspondence advocated in Part I. The results of this paper show that the thermodynamic quantities of a quantum-gravitational theory continue to be meaningful, as the real parts of an analytically continued free energy and its derivatives, in regimes where the naive ensemble does not exist, and under the small-scale thermodynamics assumption, they obey positivity constraints there as long as the only instabilities are long-wavelength ones. Swampland constraints on the potential, applied through the correspondence to the real part of the free energy, would then constrain the thermodynamics of the parent theory in the same regime, including the behavior of the entropy and specific heat as the Hagedorn temperature is approached from below. The Scherk--Schwarz/thermodynamic correspondence, which Part I used to turn thermodynamics into constraints on potentials, may in this way become a tool for using what is known about potentials to learn about the thermodynamics of quantum gravity.

\section*{Acknowledgements}
This work is supported in part by the U.S. Department of Energy under grant number DE-FG02-91ER40671, by the Simons Foundation under grant number 654561,  and the support of Grant 63749 from the John Templeton Foundation. NP is also supported by the National Science Foundation Graduate Research Fellowship Program under Grant No. DGE-2444107. The opinions expressed in this publication are those of the author(s) and do not necessarily reflect the views of the John Templeton Foundation or the National Science Foundation.

LLMs have been used extensively as editorial assistants to improve the cohesion and presentation of the results and ensure correctness in part I and part II given their long combined lengths. LLMs were also used to carry out some of the concrete guided calculations. However, we can confidently state that the ideas, definitions, bounds on the potentials, exceptions to those bounds, generalizations and all conceptual points and novelties come from the authors.

\appendix
\section{Tachyons and complex potentials}
\label{app:complex}

This appendix collects the facts about complex effective potentials that are used in the main text: why a loop with a tachyonic resummed propagator gives the potential an imaginary part, how the imaginary part is computed and where it comes from in momentum space, and why the real and imaginary parts of the continued potential are two aspects of a single analytic function rather than two different potentials. The last point is illustrated in a toy model, the Mexican-hat potential, in which the perturbative expansion around the stable minimum, continued analytically, reconstructs the complex potential of the unstable region including its imaginary part.

\subsection{Tachyonic propagators and the imaginary part of the resummed potential}
\label{app:tachyon-to-complex}

Let $\varphi$ be a real scalar field in $d$ dimensions. At a constant background, let $G_{[n]}$ be its propagator obtained by summing arbitrary chains of 1PI two-point insertions of up to $n$ loops each. Suppose that in the soft region, after canonical normalization, $G_{[n]}^{-1}(k)\simeq k^2+m^2$ with $m^2=-\mu^2<0$. The contribution of a single closed loop with this resummed propagator is described, up to subtractions for terms already counted in the strict expansion, by the fluctuation determinant
\begin{equation}
V^{(1)}_\varphi=\frac12\int\frac{\dd^dk}{(2\pi)^d}\log\bigl(k^2+m^2-\ii\epsilon\bigr)
\label{eq:one-loop-log}
\end{equation}
in Euclidean momentum space, with the Feynman prescription $m^2\to m^2-\ii\epsilon$ inherited from the Lorentzian propagator. For $m^2>0$, the argument of the logarithm is positive, and the integral, suitably renormalized, is real. For $m^2=-\mu^2$, the argument is negative for $k^2<\mu^2$, where $\log(k^2-\mu^2-\ii\epsilon)=\log|k^2-\mu^2|-\ii\pi$, and the integral acquires the imaginary part
\begin{equation}
\imag V^{(1)}_\varphi=-\frac{\pi}{2}\int_{k^2<\mu^2}\frac{\dd^dk}{(2\pi)^d}=-\frac\pi2\,\frac{\pi^{d/2}\mu^d}{\Gamma(\frac d2+1)(2\pi)^d}
=-\frac{\pi}{2}\,\frac{\mu^{d}}{(4\pi)^{d/2}\,\Gamma(\frac d2+1)} .
\label{eq:tachyon-imaginary-part}
\end{equation}
For $d=4$, this is $-\mu^4/64\pi$, and for a complex scalar in $d=9$, it is $-\mu^9/15120\pi^4$, the values used in Appendix~\ref{app:hagedorn}. The sign is the one for which the vacuum persistence amplitude $\ee^{-\ii V\Vol t}$ decays: $-2\imag V$ is the decay rate per unit volume of the homogeneous background \cite{Weinberg:1987vp}. 

Two features of \eqref{eq:tachyon-imaginary-part} are important. First, the imaginary part is generated entirely by the modes with $k^2<\mu^2$: the modes of wavelength shorter than $1/\mu$ have a positive Euclidean fluctuation operator and contribute only to the real part. For a tachyon whose mass is set by a large length scale, such as for the radion with $|m_\rho|\sim\ell_{\rm grav}^{-1}$ and for type-3 tachyons of the same mass scale, the imaginary part is therefore a long-wavelength effect, which is what Section~\ref{sec:complex} uses. Second, the imaginary part is of order $\mu^d$, which is parametrically small compared to the lower-order potential when $\mu$ is small compared to the other scales of the problem.

The loop in \eqref{eq:one-loop-log} sums diagrams of many different loop orders when the mass is generated radiatively. In the strict expansion, the propagators carry tree-level masses. A ring with $p$ self-energy insertions of loop orders $\ell_1,\ldots,\ell_p$ has $1+\sum_{i=1}^p\ell_i$ loops. One insertion of an $n$-loop self-energy thus gives an $(n+1)$-loop diagram, while the resummed determinant includes arbitrarily many insertions. For a tree-level massless scalar, $p$ insertions of a soft mass $\delta m^2$ give terms proportional to $(\delta m^2)^p\int\dd^dk\,k^{-2p}$, which are infrared divergent for $2p\geq d$. Resumming the insertions before integrating over soft momenta gives \eqref{eq:tachyon-imaginary-part} when the resummed mass squared is negative. For the radion, the mass $m_\rho^2=M_d^2\partial_\rho^2\cVSS^{(1)}$ in the soft propagator $1/(k^2+m_\rho^2-\ii\epsilon)$ gives \eqref{eq:radion-imaginary}. The same resummation can be performed on both sides of the Scherk--Schwarz/thermodynamic correspondence.

\subsection{Analytic continuation in a toy model}
\label{app:mexican-hat}

The independence of the analytic branch from the expansion point can be demonstrated explicitly without ever using a tachyonic propagator in the original calculation~\cite{Weinberg:1987vp}. Consider, in four dimensions,
\begin{equation}
V^{(0)}(\phi)=-\frac{\mu^2}{2}\phi^2+\frac{\lambda}{4}\phi^4,
\qquad v^2=\frac{\mu^2}{\lambda},
\label{eq:mexican-hat-tree-potential}
\end{equation}
and expand about the stable minimum $\phi_0=v$. Writing $\phi=v+\delta$, the mass and interaction vertices used in every diagram are
\begin{equation}
m^2=V^{(0)}{}''(v)=2\lambda v^2>0,
\qquad g=V^{(0)}{}'''(v)=6\lambda v,
\qquad \lambda_4=V^{(0)}{}''''(v)=6\lambda.
\label{eq:mexican-hat-local-vertices}
\end{equation}
A constant displacement enters the fluctuation operator only through the zero-momentum insertion
\begin{equation}
\sigma(\delta)=g\delta+\frac{\lambda_4}{2}\delta^2,
\qquad M^2(v+\delta)=m^2+\sigma(\delta).
\label{eq:mexican-hat-insertion}
\end{equation}

Expanding the one-loop determinant about $m^2>0$ gives
\begin{equation}
V^{(1)}(v+\delta)=V^{(1)}(v)+\frac{1}{2}\sum_{p=1}^{\infty}\frac{(-1)^{p+1}}{p}\sigma(\delta)^p I_p,
\qquad I_p=\int\frac{\dd^4k}{(2\pi)^4}\frac{1}{(k^2+m^2)^p},
\label{eq:mexican-hat-ring-series}
\end{equation}
which follows from $\frac12\int\frac{\dd^4k}{(2\pi)^4}\log(k^2+m^2+\sigma)=\frac12\int\frac{\dd^4k}{(2\pi)^4}\log(k^2+m^2)+\frac12\int\frac{\dd^4k}{(2\pi)^4}\log\bigl(1+\frac{\sigma}{k^2+m^2}\bigr)$ and the Taylor series of the logarithm. Let $V^{(1)}(v+\delta)=\sum_{n\geq0}c_n\delta^n$, so the zero-momentum $n$-point vertex is $n!c_n$. A term containing $p$ insertions contributes to $\delta^n$ when it contains $j=2p-n$ factors of $g\delta$ and $l=n-p$ factors of $\lambda_4\delta^2/2$. The binomial coefficient chooses the positions of the $l$ quadratic insertions around the ring, while the expansion of the logarithm supplies the cyclic factor $1/(2p)$. The complete coefficient is therefore
\begin{align}
&c_n=\frac{1}{2}\sum_{p=\lceil n/2\rceil}^{n}\frac{(-1)^{p+1}}{p}\binom{p}{n-p}g^{2p-n}\left(\frac{\lambda_4}{2}\right)^{n-p}I_p,\nonumber\\
&I_p=\frac{(m^2)^{2-p}}{16\pi^2(p-1)(p-2)},\qquad p\geq3 .
\label{eq:mexican-hat-ring-coefficients}
\end{align}
For every $n\geq5$, all terms in the sum have $p\geq3$. These Taylor coefficients are consequently finite and real, and they are constructed exclusively from the positive mass $m^2$ at the expansion point. The constant and the terms through quartic order contain the usual ultraviolet counterterm dependence; changing the renormalization scheme changes only a real polynomial of degree at most four.

Nevertheless, the instability away from $v$ is already encoded in these coefficients. Define $u=-\sigma/m^2$. The part of the one-loop potential determined by the finite coefficients is
\begin{equation}
V^{(1)}(v+\delta)=-\frac{m^4}{32\pi^2}\sum_{p\geq3}\frac{u^p}{p(p-1)(p-2)}+P_4(\delta),
\label{eq:mexican-hat-u-series}
\end{equation}
where $P_4$ is a real scheme-dependent polynomial. Using
\begin{equation}
\sum_{p\geq3}\frac{u^p}{p(p-1)(p-2)}
=\frac{1}{2}\left[-(1-u)^2\log(1-u)+\frac{3}{2}u^2-u\right]
\label{eq:mexican-hat-series-identity}
\end{equation}
and $1-u=M^2(v+\delta)/m^2$, one obtains
\begin{equation}
V^{(1)}(v+\delta)=\frac{M^4(v+\delta)}{64\pi^2}\log\frac{M^2(v+\delta)}{m^2}+\widetilde P_4(\delta).
\label{eq:mexican-hat-resummed-potential}
\end{equation}
Thus the mass at the displaced point is not inserted by hand. It is manufactured by the sum over zero-momentum vertex insertions on propagators whose mass is everywhere $m^2>0$ in the original diagrams.

The only nonanalyticity in \eqref{eq:mexican-hat-resummed-potential} is the logarithmic cut beginning where
\begin{equation}
M^2(v+\delta)=3\lambda(\delta-\delta_+)(\delta-\delta_-)=0,
\qquad
\delta_\pm=v\left(-1\pm\frac{1}{\sqrt3}\right).
\label{eq:mexican-hat-branch-points}
\end{equation}
The nearest branch point to the expansion point is $\delta_+$, which corresponds to the displaced field value $\phi_t=v/\sqrt3$; the second branch point corresponds to $\phi=-v/\sqrt3$. Therefore, the Taylor series about $v$ has radius of convergence
\begin{equation}
r_{\rm conv}=|\delta_+|=v\left(1-\frac{1}{\sqrt3}\right).
\label{eq:mexican-hat-convergence-radius}
\end{equation}
At fixed loop momentum, \eqref{eq:mexican-hat-ring-series} is a geometric-type series in $\sigma/(k^2+m^2)$. It fails first at $k=0$, precisely when $m^2+\sigma=0$. Equivalently, $I_p\propto(m^2)^{2-p}$ grows geometrically with the number of insertions because of the infrared end of the loop integral. The finite radius of convergence is therefore the local diagrammatic signature of the soft mode that becomes tachyonic at the displaced point.

The point $\phi=0$ corresponds to $\delta=-v$ and lies between the two branch points. It cannot be reached by the original Taylor series, but it can be reached by re-expansion in overlapping discs in complexified $\delta$ and a detour around $\delta_+$. Near that point, $M^2\simeq A(\delta-\delta_+)$. The Feynman prescription $M^2\rightarrow M^2-\ii\epsilon$ selects the path below the branch point, for which $\log(M^2-\ii\epsilon)=\log|M^2|-\ii\pi$ for $M^2<0$. It follows that on the physical sheet
\begin{equation}
V^{(1)}(M^2<0)=\frac{|M^2|^2}{64\pi^2}\left[\log\frac{|M^2|}{\bar\mu^2}-\frac32\right]-\ii\frac{|M^2|^2}{64\pi},
\label{eq:mexican-hat-continued-potential}
\end{equation}
up to a real renormalized quartic polynomial. The path above the branch point gives the complex-conjugate sheet, and $V^{(1)}_{\rm below}-V^{(1)}_{\rm above}=-\ii|M^2|^2/32\pi$. The same result is obtained by starting directly at a point in the tachyonic region and defining the determinant with the same $\ii\epsilon$ prescription, and it is reproduced by counting the unstable modes,
\begin{equation}
-\imag V^{(1)}
=\frac12\int_{|\mathbf k|<\sqrt{|M^2|}}\frac{\dd^3k}{(2\pi)^3}\sqrt{|M^2|-\mathbf k^2}
=\frac{|M^2|^2}{64\pi},
\label{eq:mexican-hat-mode-counting}
\end{equation}
which is the $d=4$ case of \eqref{eq:tachyon-imaginary-part}. At the origin, $M^2(0)=-\lambda v^2$, and therefore $\imag V^{(1)}(0)=-\lambda^2v^4/(64\pi)$. The continuation from the stable minimum and the calculation performed directly in the tachyonic region thus give the same complex function, including its normalization~\cite{Weinberg:1987vp}. This is the precise sense in which the ``physical'' real potential in the unstable region and its imaginary part are not different potentials: both are determined by the same real Taylor coefficients at the stable point, and the imaginary part is what analyticity forces once the branch point is crossed.

Two qualifications are useful. First, the radius in \eqref{eq:mexican-hat-convergence-radius} is the radius of a disc in complex field space. It also limits the original Taylor series in the positive-$\delta$ direction, even though the potential is analytic there; continuation in that direction is achieved simply by re-expanding about successive real points. What obstructs continuation along the negative real axis is the actual branch point at $\delta_+$. Second, at any fixed unresummed loop order, the singular functions are built from the lower-order mass and become increasingly infrared sensitive at $M^2=0$. For example, with $\mathcal A(M)=\frac{M^2}{16\pi^2}(\log\frac{M^2}{\bar\mu^2}-1)$, the two-loop scalar potential contains
\begin{equation}
V^{(2)}=\frac{\lambda_4}{8}\mathcal A(M)^2-\frac{g^2}{12}\mathcal S(M),
\qquad \mathcal S(M)=M^2\left[a_2\log^2\frac{M^2}{\bar\mu^2}+a_1\log\frac{M^2}{\bar\mu^2}+a_0\right],
\label{eq:mexican-hat-two-loop-singularity}
\end{equation}
the specialization of the standard scalar two-loop effective potential~\cite{Jackiw:1974cv,Martin:2001vx}, with constants $a_i$ whose values are not needed. Its leading nonanalyticity near the branch point is of the form $M^2\log^2M^2$; maximally cubic $L$-loop vacuum graphs scale as $g^{2L-2}(M^2)^{3-L}$ up to logarithms, so three loops are logarithmic and inverse powers begin at four loops. This worsening infrared behavior is the fixed-order signal that the soft quadratic kernel must be resummed~\cite{Martin:2014bca,Elias-Miro:2014pca}, as discussed in Appendix~\ref{app:tachyon-to-complex}: the invariant statement is that the tachyonic boundary of the real perturbative sheet occurs when an eigenvalue of the fully dressed $\Gamma^{(2)}(0)$ vanishes.

The exact equilibrium potential of the same Mexican-hat theory, the convex Legendre--Fenchel transform discussed in Appendix~A of Part I, behaves differently. In infinite volume, it convexifies the interval between the two vacua and is flat there, up to the quantum shift of their locations. That flat segment is invisible to the analytic continuation above because it is produced by minimizing over phases rather than by following the homogeneous saddle selected at $\phi_0=v$. The complex continuation is the perturbative potential of the unstable homogeneous configurations, not the exact convex Legendre--Fenchel potential~\cite{Fujimoto:1983ep,ORaifeartaigh:1986cep,Weinberg:1987vp}; the relation between the two is discussed in Appendix~A of Part I.

\subsection{The thermal potential of a parent tachyon}
\label{app:thermal-tachyon}

The oscillatory contributions of a type-2 tachyon to the real parts of the entropy and specific heat were derived in Section~\ref{subsec:type1} from the free thermal free energy \eqref{eq:tachyon-thermal-f}. Here we note how the same result arises from the Matsubara representation, which makes the origin of the Matsubara resonances transparent, and we record the exact expression that was compared with the asymptotic formula \eqref{eq:tachyon-osc-s}. The Euclidean one-loop free energy of the mode is
\begin{equation}
f_\varphi(T)=\frac T2\sum_{n\in\mathbb Z}\int\frac{\dd^dp}{(2\pi)^d}\log\bigl(\omega_n^2+p^2-\mu^2-\ii\epsilon\bigr),\qquad\omega_n=2\pi nT .
\label{eq:matsubara-tachyon}
\end{equation}
For a given $n$, the argument is negative for $p^2<\mu^2-\omega_n^2$, which is possible only for $|\omega_n|<\mu$, i.e., for the finitely many Matsubara modes with $|n|<\mu/2\pi T$. Each of these contributes an imaginary part $-\frac\pi2T\,\mathrm{vol}_d(\sqrt{\mu^2-\omega_n^2})/(2\pi)^d$, which is the finite-temperature version of \eqref{eq:tachyon-imaginary-part} and tends to the zero-temperature decay rate as $T\to0$, and a real part with a non-analyticity at $\omega_n=\mu$, where the mode with $p=0$ becomes a zero mode of the Euclidean operator. These are the Matsubara resonances $T_k=\mu/2\pi k$ of Section~\ref{subsec:type1}.

The standard evaluation of the Matsubara sum by contour integration turns \eqref{eq:matsubara-tachyon} into the zero-temperature part plus \eqref{eq:tachyon-thermal-f}, in which the resonances appear as the logarithmic singularities of $\log|2\sin(\beta\omega_p/2)|$. The exact real thermal part, per real degree of freedom, is
\begin{align}
\real\delta f_{\rm th}(T)=&\,\,T\int_{p>\mu}\frac{\dd^dp}{(2\pi)^d}\log\Bigl(1-\ee^{-\beta\sqrt{p^2-\mu^2}}\Bigr)\nonumber\\&+T\int_{p<\mu}\frac{\dd^dp}{(2\pi)^d}\log\Bigl|2\sin\frac{\beta\sqrt{\mu^2-p^2}}{2}\Bigr| ,
\label{eq:exact-thermal-tachyon}
\end{align}
whose first term is the contribution of the modes with real energy and whose second term is the oscillating one. Differentiating the second term with respect to $T$ under the integral, after expanding the logarithm in the Fourier series \eqref{eq:log-sin-fourier} and integrating each harmonic exactly, gives an expression that we evaluated numerically for $d=3$ and compared with the leading harmonics of \eqref{eq:tachyon-osc-s}: the agreement is at the level expected from the neglected endpoint corrections of relative order $T/\mu$.

\section{The heterotic and type II strings at high temperature}
\label{app:hagedorn}

This appendix contains the string computations summarized in Section~\ref{subsec:evidence-hagedorn}: the one-loop Scherk--Schwarz potentials of the ten-dimensional heterotic, type IIA, and type IIB strings at all radii, the contour prescription that defines them inside the tachyonic regions, the closed forms of the imaginary parts of the potential, of the entropy and of the specific heat, their analytic behavior near the Hagedorn temperature, and the numerical evaluation of the real parts. Throughout, $d=9$, $\ls=\sqrt{\alpha'}$, $R$ is the radius of the circle, $\beta=2\pi R$, and
\begin{equation}
r=\frac{R}{\ls},\quad b=\frac{\beta}{\ls}=2\pi r,\quad x=\log b ,
\label{eq:app-variables}
\end{equation}
and
\begin{equation}
    v(x)\equiv\ls^9\,\real V_{9,s},\quad s=v_x-v,\quad c_V=v_x-v_{xx}
\label{eq:app-thermo}
\end{equation}
where $V_{9,s}$ is the nine-dimensional string-frame potential, $V_{9,s}=\beta f_{10,s}$, and the last two relations are the string-unit forms of $s=-\partial_Tf$ and $c_V=T\partial_Ts$: with $f=v/b$ in string units, $s=b^2\partial_b(v/b)=v_x-v$ and $c_V=-b\partial_b(v_x-v)=v_x-v_{xx}$. The same relations hold for the imaginary parts. We write $\tau=\tau_1+\ii\tau_2$ and use the real measure $\dd^2\tau=\dd\tau_1\dd\tau_2$, related to the two-form used in part of the literature by $\ii\,\dd\tau\wedge\dd\bar\tau=2\,\dd^2\tau$.

\subsection{The heterotic string on a Scherk--Schwarz circle}
\label{app:heterotic}

Following ref.~\cite{SchulginTroost}, the torus amplitude of the supersymmetric heterotic string on a Scherk--Schwarz circle is
\begin{equation}
Z_{T^2}(R)=V_9\int_{\Fi}\frac{\dd^2\tau}{8\tau_2(4\pi^2\alpha'\tau_2)^{9/2}}\frac{\Gamma_{16}}{\eta^{24}\bar\eta^{12}}\,\ass ,
\label{eq:ZT2-main}
\end{equation}
where $\Fi$ denotes the fundamental domain with the contour prescription at the cusp discussed below, and the factor $1/8$ in the real-area convention corresponds to $1/16$ in the two-form convention. The spin-structure and lattice sum is
\begin{align}
\ass =&\sum_{n,w\in\mathbb Z} \Bigl[(1+(-1)^w)q^{\frac{\alpha'}{4}p_L^2}\bar q^{\frac{\alpha'}{4}p_R^2} +(1-(-1)^w)q^{\frac{\alpha'}{4}\tilde p_L^2}\bar q^{\frac{\alpha'}{4}\tilde p_R^2}\Bigr]\bar\vartheta_3^4 \nonumber\\
&-\sum_{n,w\in\mathbb Z} \Bigl[(1+(-1)^w)q^{\frac{\alpha'}{4}p_L^2}\bar q^{\frac{\alpha'}{4}p_R^2} +(-1+(-1)^w)q^{\frac{\alpha'}{4}\tilde p_L^2}\bar q^{\frac{\alpha'}{4}\tilde p_R^2}\Bigr]\bar\vartheta_4^4 \nonumber\\
&-\sum_{n,w\in\mathbb Z} \Bigl[(1-(-1)^w)q^{\frac{\alpha'}{4}p_L^2}\bar q^{\frac{\alpha'}{4}p_R^2} +(1+(-1)^w)q^{\frac{\alpha'}{4}\tilde p_L^2}\bar q^{\frac{\alpha'}{4}\tilde p_R^2}\Bigr]\bar\vartheta_2^4,
\label{eq:ASS-main}
\end{align}
where
\begin{equation}
q=\ee^{2\pi\ii\tau}, \qquad p_{L,R}=\frac{n}{R}\pm\frac{wR}{\alpha'}, \qquad \tilde p_{L,R}=\frac{n-\frac12}{R}\pm\frac{wR}{\alpha'} ,
\label{eq:momenta-main}
\end{equation}
and $\Gamma_{16}(\tau)=\sum_{P\in\Lambda_{16}}q^{P^2/2}$ is the theta series of the rank-16 gauge lattice. At zero Wilson line, both supersymmetric ten-dimensional heterotic lattices give the same function, $\Gamma_{16}^{E_8\times E_8}=\Gamma_{16}^{\mathrm{Spin}(32)/\mathbb Z_2}=E_4(\tau)^2=1+480q+\cdots$, so the potential is identical for the two parents. The expression \eqref{eq:ASS-main} is the Hamiltonian form of the general construction of Section~\ref{subsec:ss-lattice} with the heterotic sign \eqref{eq:cocycle-het}: the Scherk--Schwarz orbifold is the freely acting $\mathbb Z_2$ generated by $(-1)^{F_s}$ combined with the half-shift $X^9\to X^9+\pi R$, and the Poisson resummation over $m$ produces the unshifted and half-shifted momentum lattices with the spin-structure-dependent weights displayed. Regrouping by the parity of the winding number and using Jacobi's identity $\vartheta_3^4-\vartheta_4^4=\vartheta_2^4$,
\begin{align}
\ass&=2\,\bar\vartheta_2^4\Bigl[\Lambda^{\rm even}_{\rm std}-\Lambda^{\rm even}_{\rm sh}\Bigr]
+2\Bigl[(\bar\vartheta_3^4+\bar\vartheta_4^4)\,\Lambda^{\rm odd}_{\rm sh}-\bar\vartheta_2^4\,\Lambda^{\rm odd}_{\rm std}\Bigr] ,
\label{eq:ASS-regrouped}
\end{align}
where $\Lambda^{\rm even/odd}_{\rm std/sh}$ denote the sums of $q^{\alpha'p_L^2/4}\bar q^{\alpha'p_R^2/4}$ over even or odd $w$ with the standard ($p$) or shifted ($\tilde p$) momenta. 

In the even-winding sectors, the spacetime bosons ($\bar\vartheta_3^4-\bar\vartheta_4^4$, the NS sector with the GSO projection) carry integer momentum, and the spacetime fermions ($\bar\vartheta_2^4$) carry half-integer momentum, which is the Scherk--Schwarz boundary condition. In the odd-winding sectors, the roles are exchanged, and the NS GSO projection is reversed, so the right-moving NS ground state survives. The one-loop vacuum energy density in the nine-dimensional string frame is
\begin{equation}
\boxed{V_{9,s}(R)=-\frac{1}{8(4\pi^2\alpha')^{9/2}}\int_{\Fi}\dd^2\tau\,\tau_2^{-11/2}\frac{\Gamma_{16}}{\eta^{24}\bar\eta^{12}}\ass(R;\tau,\bar\tau)}\, .
\label{eq:V1-main}
\end{equation}
The normalization can be checked against \eqref{eq:final-potential}: the massless level of the even-winding, $(n,w)=(0,0)$ sector of \eqref{eq:ASS-regrouped} is $2\times504\times16=16128$, where $504$ is the constant term of $E_4^2/\eta^{24}=q^{-1}+504+\cdots$ and $16$ the constant term of $\bar\vartheta_2^4/\bar\eta^{12}=16+\cdots$, and $16128/8=2016=4032/2$ is the Schwinger coefficient $\frac12n_B$ for the $4032$ massless bosons; the massless fermions, with half-integer momenta, cancel them as $R\to\infty$ up to the Casimir term \eqref{eq:large-b-check}.

\topic{The winding tachyon}
In the odd-winding sector, the right-moving NS GSO projection is reversed, so the left- and right-moving ground states are retained. With $k=n-\tfrac12$, their mass-shell conditions are
\begin{equation}
M_L^2=-\frac4{\alpha'}+\left(\frac{k}{R}+\frac{wR}{\alpha'}\right)^2,
\qquad
M_R^2=-\frac2{\alpha'}+\left(\frac{k}{R}-\frac{wR}{\alpha'}\right)^2,
\label{eq:tachyon-mass-shell}
\end{equation}
where $-4/\alpha'$ and $-2/\alpha'$ are the zero-point energies of the bosonic and NS ground states. Level matching requires $M_L^2-M_R^2=-\frac2{\alpha'}+\frac{4kw}{\alpha'}=0$, i.e., $kw=\frac12$, whose solutions with $k\in\mathbb Z+\frac12$ and $w\in\mathbb Z$ are $(k,w)=(\tfrac12,1)$ and $(-\tfrac12,-1)$, i.e., $(n,w)=(1,1)$ and $(0,-1)$. They are charge conjugates and comprise one complex scalar, and either mass-shell condition gives
\begin{equation}
\boxed{m_{\rm T}^2(R)=\frac{1}{4R^2}+\frac{R^2}{\alpha'^2}-\frac{3}{\alpha'}} \, ,
\label{eq:tachyon-mass}
\end{equation}
which is the heterotic entry of \eqref{eq:winding-masses}. 

The two zeros define the Hagedorn radii,
\begin{equation}
R_{\rm H}^{\pm}=\left(1\pm\frac{1}{\sqrt2}\right)\sqrt{\alpha'} ,\qquad
\beta_{\rm H}^\pm=\pi\bigl(2\pm\sqrt2\bigr)\sqrt{\alpha'},\qquad x_{\rm H}^\pm=\log\bigl[\pi(2\pm\sqrt2)\bigr],
\label{eq:Hagedorn-radii}
\end{equation}
the upper one being the familiar inverse Hagedorn temperature of the heterotic string. The self-dual radius $R_{\rm sd}=\sqrt{\alpha'/2}$, or equivalently $x_{\rm sd}=\log(\sqrt2\pi)=1.4913$, lies inside the window, with $m_{\rm T}^2(R_{\rm sd})=-2/\alpha'$. The word ``self-dual'' refers to the shifted thermal duality
\begin{equation}
R\longmapsto\frac{\alpha'}{2R},\qquad\beta\longmapsto\frac{2\pi^2\alpha'}{\beta},\qquad x\longmapsto2x_{\rm sd}-x ,
\label{eq:thermal-duality}
\end{equation}
under which $m_{\rm T}^2$ and the full integrand of \eqref{eq:V1-main} are invariant, as one checks by Poisson resummation of the lattice sums, which exchanges momentum and winding and the sectors with and without the half-shift \cite{OBrien:1987pn,Atick:1988si,Partouche:2019pgv}; we have verified the invariance numerically to machine precision. The small-radius region $R<R_{\rm H}^-$ is therefore a second copy of the large-radius region with momentum and winding exchanged; it is not the analytic continuation of the canonical trace through the tachyonic window. In terms of $x$,
\begin{equation}
u(x)\equiv-\alpha'm_{\rm T}^2=3-\frac{\pi^2}{b^2}-\frac{b^2}{4\pi^2}=3-\cosh\!\left[2(x-x_{\rm sd})\right] ,
\label{eq:ux}
\end{equation}
which is positive precisely inside the tachyonic interval, with $u_x=-2\sinh[2(x-x_{\rm sd})]$.

\subsection{The type II strings on a Scherk--Schwarz circle}
\label{app:typeII}

For the type II strings, the Scherk--Schwarz sign is \eqref{eq:cocycle-II}, and the Poisson resummation of Section~\ref{subsec:ss-lattice} gives the Hamiltonian form directly. Write the light-cone characters as
\begin{equation}
O_8=\frac{\vartheta_3^4+\vartheta_4^4}{2\eta^4},\qquad V_8=\frac{\vartheta_3^4-\vartheta_4^4}{2\eta^4},\qquad S_8=C_8=\frac{\vartheta_2^4}{2\eta^4},
\label{eq:so8-characters}
\end{equation}
so the supersymmetric type IIB partition function is proportional to $(V_8-S_8)(\bar V_8-\bar S_8)=0$. The sign $(-1)^{(a+\bar a)m}$ shifts the momenta of the spacetime fermions, $V_8\bar S_8$ and $S_8\bar V_8$, by one half, and the sign $(-1)^{(b+\bar b)n}$ reverses the NS GSO projections in the odd-winding sectors, replacing $V_8$ by $O_8$ on each side. The resulting reduced partition function is
\begin{equation}
\begin{aligned}
\Zred^{\rm IIB}=\frac{1}{|\eta|^{16}}\Bigl[&(V_8\bar V_8+S_8\bar S_8)\Lambda_0^{\rm even}-(V_8\bar S_8+S_8\bar V_8)\Lambda_1^{\rm even}
\\&+(O_8\bar O_8+S_8\bar S_8)\Lambda_0^{\rm odd}-(O_8\bar S_8+S_8\bar O_8)\Lambda_1^{\rm odd}\Bigr],
\end{aligned}
\label{eq:ZIIB}
\end{equation}
where $\Lambda_{0,1}^{\rm even/odd}$ are the lattice sums over even or odd winding with integer ($0$) or half-integer ($1$) momentum; $|\eta|^{-16}$ accounts for the eight transverse bosons; and the four terms are the Lagrangian classes $(m,n)$ even-even, odd-even, even-odd and odd-odd of \cite{Atick:1988si}, i.e., $(V_8-S_8)(\bar V_8-\bar S_8)$, $(V_8+S_8)(\bar V_8+\bar S_8)$, $(O_8-S_8)(\bar O_8-\bar S_8)$ and $(O_8+S_8)(\bar O_8+\bar S_8)$ weighted by the lattice. By Jacobi's identity, $V_8=S_8$ as $q$-series, so the even-winding part is $2V_8\bar V_8(\Lambda_0^{\rm even}-\Lambda_1^{\rm even})$. With \eqref{eq:final-potential}, the potential is
\begin{equation}
\boxed{V_{9,s}^{\rm IIB}(R)=-\frac{1}{2(4\pi^2\alpha')^{9/2}}\int_{\Fi}\dd^2\tau\,\tau_2^{-11/2}\,\Zred^{\rm IIB}(R;\tau,\bar\tau) ,}
\label{eq:V-IIB}
\end{equation}
whose normalization is checked by the massless level: $V_8\bar V_8/|\eta|^{16}=64+\cdots$ and $S_8\bar S_8/|\eta|^{16}=64+\cdots$ give the coefficient $128$ of the $128$ massless bosons in the $(n,w)=(0,0)$ sector, as required by the Schwinger comparison, and the fermions, with half-integer momenta, cancel them at large radius up to the Casimir term \eqref{eq:large-b-check}.

\topic{The winding tachyons}
In the odd-winding sector, the NS-NS ground state $O_8\bar O_8$ survives, with $N=\bar N=0$ and integer momentum. The mass formula $\frac{\alpha'}{2}M^2=\frac{\alpha'}{4}(p_L^2+p_R^2)+N+\bar N-1$ and the level-matching condition $nw=\bar N-N=0$ leave, for odd $w$, only $n=0$, and
\begin{equation}
\boxed{m_w^2=\frac{w^2R^2}{\alpha'^2}-\frac{2}{\alpha'},\qquad w\ \text{odd}}\,,
\label{eq:IIB-tachyon-mass}
\end{equation}
which is the type II entry of \eqref{eq:winding-masses}. The state with $w=\pm1$ is tachyonic for $R<R_{\rm H}=\sqrt{2\alpha'}$, i.e., $x<x_{\rm H}=\log(2\sqrt2\pi)=2.1845$, which is the type II Hagedorn temperature $T_{\rm H}=1/(2\sqrt2\pi\sqrt{\alpha'})$; the state with $|w|=3$ becomes tachyonic at $x_{\rm H}-\log3=1.0858$, with $|w|=5$ at $x_{\rm H}-\log5=0.5750$, and so on. There is no second Hagedorn radius: as $R\to0$, ever more winding modes become tachyonic, in accordance with the fact that the small-radius limit of the type II string on a Scherk--Schwarz circle is T-dual to the type 0 string, which has a tachyon in ten dimensions. Each pair $(0,\pm w)$ is one complex scalar. In terms of $x$, the tachyon variables are
\begin{equation}
u_w(x)\equiv-\alpha'm_w^2=2-w^2r^2=2-\frac{w^2\ee^{2x}}{4\pi^2}
\label{eq:uw}
\end{equation}
and
\begin{equation}
    \partial_xu_w=2(u_w-2),\qquad\partial_x^2u_w=4(u_w-2) .
\end{equation}

\topic{The type IIA string}
The type IIA string differs from the type IIB string only in the GSO projection of the right-moving Ramond sector, which keeps $\bar C_8$ instead of $\bar S_8$. In the spin-structure sum \eqref{eq:spin-sum}, the two projections differ by the sign of the right-moving odd spin structure $(\bar a,\bar b)=(1,1)$, whose contribution is proportional to $\bar\vartheta_1^4=0$, and the Scherk--Schwarz sign \eqref{eq:cocycle-II}, which depends only on $a+\bar a$ and $b+\bar b$, is the same for both theories. The type IIA reduced partition function is therefore obtained from \eqref{eq:ZIIB} by replacing $\bar S_8$ by $\bar C_8$, and since $S_8=C_8$ as $q$-series by \eqref{eq:so8-characters},
\begin{equation}
\Zred^{\rm IIA}=\Zred^{\rm IIB} .
\label{eq:ZIIA}
\end{equation}
The one-loop potential of the type IIA string is therefore \eqref{eq:V-IIB}, with the same normalization check, since $S_8\bar C_8/|\eta|^{16}=64+\cdots$; its winding tachyons are \eqref{eq:IIB-tachyon-mass}; its imaginary parts are \eqref{eq:imag-IIB}--\eqref{eq:imcv-IIB}, and its real parts are those of the type IIB string at every radius. What differs is the identity of the states, not their degeneracies: the massless fermions of type IIA have both chiralities; its Ramond--Ramond potentials are odd rather than even forms, and the small-radius limit of the type IIA string on a Scherk--Schwarz circle is T-dual to the type 0B string, whereas that of the type IIB string is T-dual to the type 0A string~\cite{David:2001vm}.

\subsection{Contour prescription and imaginary parts}
\label{app:contour}

Near the cusp $\tau_2\to\infty$, the integral over $\tau_1\in[-\frac12,\frac12]$ projects onto level-matched terms, each of which contributes an integral of the form
\begin{equation}
J_\sigma(E)\equiv\int_1^\infty\dd\tau_2\,\tau_2^{-\sigma}\,\ee^{-4\pi E\tau_2},\qquad \sigma=\frac{11}{2},\ \frac92,\ \frac72 ,
\label{eq:J-def}
\end{equation}
where $E$ is the total level-matched energy of the term, $q^E\bar q^E=\ee^{-4\pi E\tau_2}$, and the three values of $\sigma$ arise for the potential and its first two derivatives with respect to $x$. For $E>0$, substituting $t=4\pi E\tau_2$, $J_\sigma(E)=(4\pi E)^{\sigma-1}\Gamma(1-\sigma,4\pi E)$, and as a function of $c=4\pi E$, the function $F(c)\equiv c^{\sigma-1}\Gamma(1-\sigma,c)$ decomposes as
\begin{equation}
F(c)=\Gamma(1-\sigma)\,c^{\sigma-1}-\sum_{n=0}^\infty\frac{(-c)^n}{n!\,(n+1-\sigma)} ,
\label{eq:F-c-decomposition}
\end{equation}
in which the second term is entire in $c$ and all the non-analyticity resides in $c^{\sigma-1}$. For $E<0$, the integral diverges and must be defined by a contour prescription. The string $\ii\epsilon$ prescription \cite{Witten:2013pra}, implemented for modular integrals in \cite{Baccianti:2025gll,Manschot:2024wtn}, integrates the cusp along $\tau_2=\tau_2^*+\ii t$, $t\in[0,\infty)$, for some $\tau_2^*\ge1$; the choice of $\tau_2^*$ is immaterial because the difference between two choices is a convergent real integral. Along this contour, $\ee^{-4\pi E\tau_2}=\ee^{-4\pi E\tau_2^*}\ee^{-4\pi\ii Et}$ converges for $\imag c<0$, i.e., the rotated contour computes the boundary value $F(-|c|-\ii0)$, and with $c^{\sigma-1}=|c|^{\sigma-1}\ee^{-\ii\pi(\sigma-1)}$ and the reflection formula,
\begin{equation}
\begin{gathered}
\imag F(-|c|-\ii0)=\Gamma(1-\sigma)\sin(\pi\sigma)\,|c|^{\sigma-1}=\frac{\pi\,|c|^{\sigma-1}}{\Gamma(\sigma)} ,\\
\real F(-|c|\mp\ii0)=-\sum_{n=0}^\infty\frac{|c|^n}{n!\,(n+1-\sigma)} ,
\end{gathered}
\label{eq:mw}
\end{equation}
the second for half-integer $\sigma$, where the real part is the principal value, the average of the two rotations, and the cosine $\cos[\pi(\sigma-1)]$ that would multiply $|c|^{\sigma-1}$ vanishes. 

Two consequences follow. The real part of every polar term is an entire function of $|c|\propto u$, so the real parts of $v$, $v_x$ and $v_{xx}$, and hence of $s$ and $c_V$, are analytic everywhere besides the Hagedorn thresholds; the non-analyticity is entirely in the imaginary parts, which are proportional to $u^{\sigma-1}$ and vanish identically for $u<0$. Which rotation is physical is fixed by the target-space Feynman prescription, $m^2\to m^2-\ii0$, and the check against the field-theory formula \eqref{eq:tachyon-imaginary-part} confirms that the rotation $\tau_2=\tau_2^*+\ii t$ with the overall signs of \eqref{eq:V1-main} and \eqref{eq:V-IIB} reproduces the field-theory answer for a complex scalar, including its sign.

\topic{Heterotic string}
In the odd-winding, shifted-momentum sector of \eqref{eq:ASS-regrouped}, the two tachyon orientations $(n,w)=(1,1)$ and $(0,-1)$, for which $\frac{\alpha'}{4}\tilde p_L^2=1+\frac{\alpha'}{4}m_{\rm T}^2$ and $\frac{\alpha'}{4}\tilde p_R^2=\frac12+\frac{\alpha'}{4}m_{\rm T}^2$ by \eqref{eq:tachyon-mass-shell}, combine with the leading terms $\eta^{-24}=q^{-1}+\cdots$, $\Gamma_{16}=1+\cdots$ and $(\bar\vartheta_3^4+\bar\vartheta_4^4)/\bar\eta^{12}=2\bar q^{-1/2}+\cdots$ into
\begin{equation}
\frac{\Gamma_{16}}{\eta^{24}\bar\eta^{12}}\ass=8\,q^{\alpha'm_{\rm T}^2/4}\bar q^{\alpha'm_{\rm T}^2/4}+\cdots=8\,\ee^{\pi u\tau_2}+\cdots ,
\label{eq:polar}
\end{equation}
the coefficient $8=2\times2\times2$ being the overall factor of the odd-winding sector, the coefficient of $\bar q^{-1/2}$, and the two states; combined with the prefactor $1/8$, it is the worldsheet encoding of one complex scalar. This is the only polar level-matched term. With $\sigma=11/2$, $|c|=\pi u$ and $\Gamma(11/2)=\frac{945}{32}\sqrt\pi$,
\begin{equation}
\boxed{\ls^9\imag V_{9,s}(x)=-\frac{[u(x)]_+^{9/2}}{15120\,\pi^4} }\,,
\qquad
\ls^9\imag V_{9,s}(x_{\rm sd})=-\frac{\sqrt2}{945\,\pi^4},
\label{eq:imag-general}
\end{equation}
where $[\,\cdot\,]_+$ vanishes for negative argument. 

Since $s$ and $c_V$ are linear in $v$, their imaginary parts follow by differentiating with $u_x=-2\sinh2\delta$, $\delta=x-x_{\rm sd}$, and $\cosh2\delta=3-u$, $\sinh^22\delta=u^2-6u+8$:
\begin{align}
\ls^9\imag s&=\kappa\,u^{7/2}\bigl[u+9\sinh2\delta\bigr],
\label{eq:ims-het}\\
\ls^9\imag c_V&=\kappa\,u^{5/2}\bigl[9u\sinh2\delta+81u^2-432u+504\bigr],\qquad\kappa\equiv\frac{1}{15120\pi^4} ,
\label{eq:imcv-het}
\end{align}
for $u>0$ and zero otherwise; at the self-dual point, $\imag s=\kappa\,2^{9/2}=-\imag v$ and $\imag c_V=\kappa\,2^{5/2}(324-864+504)=-36\kappa\,2^{5/2}$. Near the upper threshold, $u\simeq4\sqrt2\,(x_{\rm H}^+-x)$ and $\sinh2\delta\simeq2\sqrt2$, so that
\begin{equation}
\begin{gathered}
\imag v\propto-(x_{\rm H}^+-x)^{9/2},\qquad
\imag s\simeq18\sqrt2\,\kappa\,u^{7/2}\propto+(x_{\rm H}^+-x)^{7/2},\\
\imag c_V\simeq504\,\kappa\,u^{5/2}\propto+(x_{\rm H}^+-x)^{5/2} ,
\end{gathered}
\label{eq:threshold-het}
\end{equation}
while near the lower threshold $\sinh2\delta\simeq-2\sqrt2$, and $\imag s$ switches on with the opposite sign. Since $x_{\rm H}^+-x=\log(T/T_{\rm H})\simeq(T-T_{\rm H})/T_{\rm H}$, the potential, entropy, and specific heat acquire imaginary parts that vanish as $(T-T_{\rm H})^{9/2}$, $(T-T_{\rm H})^{7/2}$ and $(T-T_{\rm H})^{5/2}$ above the Hagedorn temperature, while their real parts are smooth there: the Hagedorn transition of the ten-dimensional heterotic string is continuous with continuous entropy and specific heat, and the singular behavior is confined to the imaginary parts.

\topic{Type IIB string}
In \eqref{eq:ZIIB}, the polar level-matched terms are the $O_8\bar O_8$ ground states with $(n,w)=(0,\pm w)$, $w$ odd, for which $O_8\bar O_8/|\eta|^{16}=q^{-1/2}\bar q^{-1/2}+\cdots$ combines with the lattice into $\ee^{\pi u_w\tau_2}$ with coefficient $1$ per orientation. Each tachyonic pair contributes the same imaginary part as the heterotic complex scalar, and
\begin{equation}
\boxed{\ls^9\imag V^{\rm IIB}_{9,s}(x)=-\kappa\sum_{w\ \rm odd>0}[u_w(x)]_+^{9/2} }\, ,
\label{eq:imag-IIB}
\end{equation}
with the derivatives, using \eqref{eq:uw},
\begin{align}
\ls^9\imag s^{\rm IIB}&=\kappa\sum_{w}[u_w]_+^{7/2}\,\bigl(18-8u_w\bigr),
\label{eq:ims-IIB}\\
\ls^9\imag c_V^{\rm IIB}&=72\,\kappa\sum_{w}[u_w]_+^{5/2}\,\bigl(u_w-2\bigr)\Bigl(u_w-\frac74\Bigr) .
\label{eq:imcv-IIB}
\end{align}
Near each threshold, $u_w\simeq4(x_w-x)$, so $\imag s$ and $\imag c_V$ switch on with the exponents $7/2$ and $5/2$ and with positive coefficients $18\kappa$ and $252\kappa$. The $w$-th contribution to $\imag c_V$ is negative for $\frac74<u_w<2$, i.e., for $wr<\frac12$, which is why $\imag c_V$ dips below zero just before each new threshold in Figure~\ref{fig:typeIIB-string-units}. By \eqref{eq:ZIIA}, the same expressions hold for the type IIA string.

\subsection{Evaluation of the real parts}
\label{app:numerics}

The real parts of $v$, $v_x$ and $v_{xx}$ are obtained by direct numerical integration of \eqref{eq:V1-main} and \eqref{eq:V-IIB}, with $\alpha'=1$ internally. The fundamental domain is split into the compact ``bowl'' $\sqrt{1-\tau_1^2}\le\tau_2<1$, $|\tau_1|\le\frac12$, and the rectangular tail $\tau_2\ge1$. In the tail, the $\tau_1$ integral is performed exactly and projects onto level-matched terms, $\int_{-1/2}^{1/2}\dd\tau_1\,\ee^{2\pi\ii\tau_1\Delta}=\delta_{\Delta,0}$ for $\Delta\in\mathbb Z$, the integrality being guaranteed by $T$ invariance; each surviving term is a function $J_\sigma(E)$ of \eqref{eq:J-def}, evaluated through \eqref{eq:F-c-decomposition} for $E>0$ and through the principal-value series \eqref{eq:mw} for the polar terms. In the bowl, the circular boundary $|\tau|=1$ removes the central interval $|\tau_1|<\sqrt{1-\tau_2^2}$; the $\tau_1$ integral over the two remaining wings does not project onto level-matched terms, and the bowl is integrated directly in two dimensions with tensor Gauss--Legendre quadrature of order $20$--$32$ in the coordinates $-\frac12\le\tau_1\le\frac12$, $\sqrt{1-\tau_1^2}\le\tau_2\le1$; it is compact, contains no divergence, and contributes only to the real part. The holomorphic and antiholomorphic factors are generated as exact integer $q$-series, and the lattice sums are truncated once the neglected terms fall below $10^{-16}$. The derivatives are computed by differentiating the integrand analytically: for a lattice summand with $A=(k/r)^2$ and $B=(wr)^2$, the operator $\dd/\dd x=r\,\dd/\dd r$ acts as multiplication by $2\pi\tau_2(A-B)$, and its square as $[2\pi\tau_2(A-B)]^2-4\pi\tau_2(A+B)$, since $\dd A/\dd x=-2A$ and $\dd B/\dd x=2B$; in the tail, these reduce to $J_{9/2}$ and $J_{7/2}$ through $\partial_xJ_{11/2}=-4\pi E_xJ_{9/2}$ and $\partial_x^2J_{11/2}=(4\pi E_x)^2J_{7/2}-4\pi E_{xx}J_{9/2}$.

The checks are the following. The heterotic integrand satisfies the duality \eqref{eq:thermal-duality} pointwise to relative accuracy $10^{-13}$, and the integrated values at the two Hagedorn radii, which are dual to each other, agree to $10^{-20}$; random-point modular $S$ and $T$ covariance residuals are at the level of the lattice truncation. The large-radius asymptotics \eqref{eq:large-b-check} are reproduced as quoted in Section~\ref{subsec:positivity}. A five-point finite difference of $v$ agrees with the analytic derivatives to $3\times10^{-17}$ in $v_x$ and $3\times10^{-13}$ in $v_{xx}$. Two independent implementations of the heterotic integral, sharing neither the parametrization of the bowl nor the organization of the tail sum, agree at the self-dual point, at the Hagedorn radii, and at the three zeros of $s$ and $c_V$ to all displayed digits, and the zeros are stable to $10^{-11}$ in $x$ under changes of the quadrature order, the oscillator level, and the energy cutoff. The type IIB implementation uses the same routines with the reduced partition function \eqref{eq:ZIIB}, which by \eqref{eq:ZIIA} also gives the type IIA results, and the closed-form imaginary parts \eqref{eq:imag-IIB} agree with the contour-rotated tail integral to machine precision. The values in Table~\ref{tab:landmarks} and the curves in Figures~\ref{fig:heterotic-string-units} and \ref{fig:typeIIB-string-units} come from these evaluations.

\topic{Planck units}
To convert the potential to nine-dimensional Planck units, which is the form in which the identities of Part I are stated, we use the tree-level relation $2\kappa_{10}^2=(2\pi)^7g_s^2\ls^8$ and hold the ten-dimensional coupling $g_s=\ee^{\Phi_{10}}$, and hence $M_{10}$, fixed while varying $R$, which is the convention of the Einstein-frame dictionary of Part I with fixed parent Planck mass. Then $M_9^7=M_{10}^8\beta=2b\,\ls^{-7}/[(2\pi)^7g_s^2]$ and
\begin{equation}
U(x)\equiv\frac{\real V_{9,E}}{M_9^9}=v(x)\left(\frac{64\pi^7g_s^2}{b}\right)^{9/7}\equiv F(x)\,v(x) ,
\label{eq:Planck-conversion}
\end{equation}
with $F>0$; for $g_s=0.1$, the Planck-unit ordinates are those of Table~\ref{tab:landmarks} multiplied by $F(x)$, and they rescale as $(g_s/0.1)^{18/7}$ for another coupling. For $d=9$, the identities \eqref{eq:first-derivative-identity} and \eqref{eq:second-deriv-identity-boxed}, with $\partial_\rho=\alpha_9\partial_x$, $\alpha_9=\sqrt{7/8}$ and $c_9=1/\sqrt{14}$, become $\real s/M_9^9=U_x+\frac27U=F(v_x-v)$ and $\real c_V/M_9^9=-U_{xx}-\frac{11}7U_x-\frac{18}{49}U=F(v_x-v_{xx})$, using $F_x=-\frac97F$, in agreement with \eqref{eq:app-thermo}: the signs and zeros of $s$ and $c_V$ are the same in string and Planck units. In Planck units at fixed $g_s$, the minimum of $U$ is at $x=1.3127$ rather than at $x_{\rm sd}$ because $F$ is not duality invariant; along a slice of fixed nine-dimensional dilaton, the minimum is exactly at $x_{\rm sd}$, and at the minimum, the identity $\real s=\frac27U$ holds numerically with both sides negative.

\subsection{The thermal-dual region}
\label{app:dual}

For the heterotic string, the region $x<x_{\rm H}^-$ is related to the region $x>x_{\rm H}^+$ below the Hagedorn temperature by the duality \eqref{eq:thermal-duality}, $v(x)=v(\tilde x)$ with $\tilde x=2x_{\rm sd}-x$. Since $\partial_x=-\partial_{\tilde x}$ and $\partial_x^2=\partial_{\tilde x}^2$, the entropy and specific heat with respect to $\beta$ in the thermal-dual region are
\begin{equation}
s(x)=v_x-v=-v_{\tilde x}-v=-\tilde s(\tilde x)-2v 
\label{eq:dual-relations}
\end{equation}
and
\begin{equation}
    c_V(x)=v_x-v_{xx}=-v_{\tilde x}-v_{\tilde x\tilde x}=\tilde c_V(\tilde x)-2\tilde s(\tilde x)-2v ,
\end{equation}
where $\tilde s=v_{\tilde x}-v>0$ and $\tilde c_V=v_{\tilde x}-v_{\tilde x\tilde x}>0$ are the entropy and specific heat of the dual description, computed with respect to $\tilde\beta$, and the second equality of the last line uses $v_{\tilde x\tilde x}=\tilde s+v-\tilde c_V$. Deep in the dual region, where $v\simeq-K\tilde b^{-9}$ with $K=\frac{31\pi^5}{15}$ is the Casimir energy of the dual description, $\tilde s=v_{\tilde x}-v\simeq10K\tilde b^{-9}$ and $\tilde c_V=v_{\tilde x}-v_{\tilde x\tilde x}\simeq90K\tilde b^{-9}$, which are the massless-gas values $(d+1)a\tilde T^d$ and $d(d+1)a\tilde T^d$ for $d=9$, so
\begin{equation}
s\simeq-8K\tilde b^{-9}<0,\qquad c_V\simeq 72K\tilde b^{-9}>0 ,
\label{eq:dual-asymptotics}
\end{equation}
i.e., $s\simeq-(d-1)a\tilde T^d$ and $c_V\simeq d(d-1)a\tilde T^d$, which explains the signs in the dual region in Figure~\ref{fig:heterotic-string-units}: the formal entropy with respect to $\beta$ is negative while the specific heat is positive. In the dual region, the potential is real and modularly well defined, but it is the thermodynamics of the dual description read in the wrong variable, and the region is not connected to the decompactification limit through real values of the potential. The type IIA and type IIB strings have no such region since their small-radius limits are the tachyonic type 0 theories~\cite{Bergman:1999km,David:2001vm}.

\renewcommand{\bibfont}{\small}
\bibliographystyle{unsrtnat}
\bibliography{references}

\end{document}